\documentclass[sigconf,screen, nonacm]{acmart}
\usepackage{algorithmic}
\usepackage{graphicx}
\usepackage{textcomp}
\usepackage{xcolor}

\usepackage{subcaption}
\usepackage{fancyhdr}
\usepackage{color}
\usepackage{array}
\usepackage{mdwtab}
\usepackage{graphicx}
\usepackage{listings}
\usepackage{etoolbox}
\usepackage{booktabs}
\usepackage{latexsym}
\usepackage{url}
\usepackage{paralist}
\usepackage{bibentry}
\usepackage[htt]{hyphenat}
\usepackage{lscape}
\usepackage{longtable}
\usepackage{makecell}
\usepackage{textcomp}
\usepackage{url}
\usepackage{verbatim}
\usepackage{balance}
\usepackage[bottom]{footmisc}

\usepackage{tcolorbox}
\usepackage{stmaryrd}

\usepackage{capt-of}
\usepackage{cuted}

\usepackage{mathtools}

\DeclarePairedDelimiter\ket{\lvert}{\rangle}
\DeclarePairedDelimiterX\braket[2]{\langle}{\rangle}{#1 \delimsize\vert #2}

\usepackage{braket}
\usepackage{cleveref}

\crefname{chapter}{chapter}{chapters}
\Crefname{chapter}{Chapter}{Chapters}
\crefname{figure}{figure}{figures}
\Crefname{figure}{Figure}{Figures}
\crefname{postulate}{postulate}{postulates}
\Crefname{postulate}{Postulate}{Postulates}
\crefname{table}{table}{tables}
\Crefname{table}{Table}{Tables}
\crefname{section}{section}{sections}
\Crefname{section}{Section}{Sections}
\usepackage{xcolor}
\usepackage{tikz}
\usepackage{xspace}
\usepackage{circledsteps}

\usepackage{pgfplots}
\pgfplotsset{compat=1.18}
\usepackage{dblfloatfix}
\usepackage{pgf,tikz,pgfplots}
\usepackage{tikzscale}

\usepackage{mathtools}
\usetikzlibrary{backgrounds,fit,decorations.pathreplacing,calc} 
\usepackage{flushend}
\usepackage[mode=buildnew]{standalone}
\usepackage{tabularray}
\usepackage{adjustbox}
\usepackage{multirow}
\usepackage{multicol}
\usepackage{hhline}
\usepackage{tabularx}
\usepackage{setspace}
\usepackage[inline]{enumitem}
\usepackage{glossaries}
\glsdisablehyper
\makeglossaries

\usepackage{siunitx}

\usepackage{breakurl}

\usepackage{ulem}
\hypersetup{pdftitle={Title}, pdfauthor={Author}}

\pgfplotsset{compat=1.16}
\makeatletter

\RequirePackage{xargs,ifthen,xstring,xparse,etoolbox,mathtools,pgfmath}
\RequirePackage{environ} 
\usetikzlibrary{cd,decorations.pathreplacing,calc,positioning,fit,shapes.symbols,decorations.pathmorphing,shapes.misc,decorations.markings,math}
\pgfdeclarelayer{background}
\pgfdeclarelayer{quantback}
\ExplSyntaxOn
\NewDocumentEnvironment{quantikz}{O{}+b}{
\gdef\toslice@qtkz{0}\def\vert@qtkz{0}%
  \begin{tikzpicture}[/tikz/commutative~diagrams/.cd, every~diagram,baseline={([yshift=-axis_height]\tikzcdmatrixname)}, #1]
  \pgfsetlayers{background,quantback,main}
    \tl_set:Nn \l_tmpa_tl { #2 }
    \tl_replace_all:Nnn \l_tmpa_tl { & } { \pgfmatrixnextcell }
    \begingroup
      \def\tikzpicture[##1]{}
      \let\endtikzpicture\relax
      \tikzcd[#1]
        \l_tmpa_tl
      \endtikzcd
    \endgroup
  \end{tikzpicture}
}{}
\ExplSyntaxOff

\patchcmd\tikzcd@
    {\global\let\tikzcd@savedpaths\pgfutil@empty}
    {\global\let\tikzcd@savedpaths\pgfutil@empty
    \pgfutil@g@addto@macro\tikzcd@savedpaths{\begin{scope}[/tikz/commutative diagrams/.cd,#1]}
    \pgfsetlayers{background,quantback,main}
    \global\let\tikzcd@atendsavedpaths\pgfutil@empty
    \global\let\tikzcd@atendlabels\pgfutil@empty
    \global\let\tikzcd@atendslices\pgfutil@empty
    \pgfutil@g@addto@macro\tikzcd@savedpaths\DivideRowsCols
    \def\tikz@lib@matrix@empty@cell{
      \iftikz@lib@matrix@empty\node[name=\tikzmatrixname-\the\pgfmatrixcurrentrow-\the\pgfmatrixcurrentcolumn,
      minimum width=\ifcsundef{cell@width@\the\pgfmatrixcurrentrow-\the\pgfmatrixcurrentcolumn}{0}{\csname cell@width@\the\pgfmatrixcurrentrow-\the\pgfmatrixcurrentcolumn\endcsname},
      minimum height=\ifcsundef{cell@height@\the\pgfmatrixcurrentrow-\the\pgfmatrixcurrentcolumn}{0}{\csname cell@height@\the\pgfmatrixcurrentrow-\the\pgfmatrixcurrentcolumn\endcsname}
      ]{};\wire{a}\fi
      \csgundef{cell@width@\the\pgfmatrixcurrentrow-\the\pgfmatrixcurrentcolumn}
      \csgundef{cell@height@\the\pgfmatrixcurrentrow-\the\pgfmatrixcurrentcolumn}}
    \ifcsstring{toslice@qtkz}{1}{\ifcsstring{vert@qtkz}{0}{\pgfutil@g@addto@macro\tikzcd@atendslices\sliceallr}{\pgfutil@g@addto@macro\tikzcd@atendslices\sliceallvr}}{}
    }{}{}

\def\endtikzcd{%
  \pgfmatrixendrow\egroup%
  \pgfextra{\global\let\tikzcdmatrixname\tikzlastnode};%
  \tikzcdset{\the\pgfmatrixcurrentrow-row diagram/.try}%
  \begingroup%
    \pgfkeys{
      /handlers/first char syntax/the character "/.initial=\tikzcd@forward@quotes,%
      /tikz/edge quotes mean={%
        edge node={node [execute at begin node=\iftikzcd@mathmode$\fi,
                         execute at end node=\iftikzcd@mathmode$\fi,
                         /tikz/commutative diagrams/.cd,every label,##2]{##1}}}}%
    \let\tikzcd@errmessage\errmessage
    \def\errmessage##1{\tikzcd@errmessage{##1^^J...^^Jl.\tikzcd@lineno\space%
        I think the culprit is a tikzcd arrow in cell \tikzcd@currentrow-\tikzcd@currentcolumn}}%
    \tikzcd@before@paths@hook%
    \begin{pgfonlayer}{quantback}
    \begingroup
    \tikzcdset{wire types/.code={}}
      \tikzcd@savedpaths
    \end{scope}
    \endgroup
    \end{pgfonlayer}
    \tikzcd@atendsavedpaths\tikzcd@atendlabels\tikzcd@atendslices
    \resetwiretypes
    \def\tikz@lib@matrix@empty@cell{\iftikz@lib@matrix@empty\node[name=\tikzmatrixname-\the\pgfmatrixcurrentrow-\the\pgfmatrixcurrentcolumn]{};\fi}%
  \endgroup%
  \endtikzpicture%
  \ifnum0=`{}\fi}

\ExplSyntaxOn
\NewExpandableDocumentCommand{\myrepeat}{O{}mm}
 {
  \int_compare:nT { #2 > 0 }
   {
    #3 \prg_replicate:nn { #2 - 1 } { #1#3 }
   }
 }
\ExplSyntaxOff

\NewDocumentCommand{\wire}{O{l}O{1}O{}m}{
\ifstrequal{#2}{0}{%
\PackageWarning{quantikz}{You seem to have a wire of zero length. I believe the problem is in cell \the\pgfmatrixcurrentrow-\the\pgfmatrixcurrentcolumn}.
}{%
  \edef\length{\myrepeat{#2}{#1}}
\ifthenelse{\the\pgfmatrixcurrentcolumn>1}{%
\expandafter\fullwire\expandafter{\length}{#1}{#4}{#3}%
}{}
}}
\newcommand{\fullwire}[4]{
\edef\wiretype{#3}
\ifstrequal{#3}{a}{
  \ifcsundef{wire@type@\the\pgfmatrixcurrentrow}{
  \edef\wiretype{q}
  }{%
  \edef\wiretype{\csname wire@type@\the\pgfmatrixcurrentrow\endcsname}
  \ifdefstring{\wiretype}{u}{%
    \edef\wiretype{q}
  }{}
  }
  \ifcsdef{wire@type@override@\the\pgfmatrixcurrentrow-\the\pgfmatrixcurrentcolumn}{%
    \edef\wiretype{\csname wire@type@override@\the\pgfmatrixcurrentrow-\the\pgfmatrixcurrentcolumn\endcsname}
  }{}
}{}
\ifdefstring{\wiretype}{q}{
    \arrow[#1,arrows,#4] {}
  }{%
  \ifdefstring{\wiretype}{c}{
    \arrow[arrows,start anchor=#2startone,end anchor=#2endone] {#1}\arrow[arrows,start anchor=#2starttwo,end anchor=#2endtwo,#4] {#1}
  }{%
  \ifdefstring{\wiretype}{b}{
    \arrow[arrows,start anchor=#2startone,end anchor=#2endone,#4] {#1}\arrow[arrows,start anchor=#2starttwo,end anchor=#2endtwo,#4] {#1}\arrow[#1,arrows,#4] {}
  }{%
  \ifdefstring{\wiretype}{n}{
  }{\ifdefstring{\wiretype}{u}{
  }{\PackageWarning{quantikz}{unknown wire type in cell \the\pgfmatrixcurrentrow-\the\pgfmatrixcurrentcolumn}}}}}}
}

\newcommand{\setwiretype}[2][\the\pgfmatrixcurrentrow]{%
\ifstrequal{#2}{u}{
  \csgundef{wire@type@#1}
}{
\expandafter\gdef\csname wire@type@#1\endcsname{#2}
}
}

\NewDocumentCommand{\wireoverride}{O{\the\pgfmatrixcurrentrow}O{\the\pgfmatrixcurrentcolumn}m}{%
\expandafter\gdef\csname wire@type@override@#1-#2\endcsname{#3}
}

\newcounter{dummy}
\newcommand{\importwiretypes}[1]{%
\setcounter{dummy}{1}%
  \foreach \thiswire [count=\rownum] in {#1} {%
    \expandafter\expandafter\expandafter\setwiretype\expandafter\expandafter\expandafter[\expandafter\rownum\expandafter]\expandafter{\thiswire}
    \stepcounter{dummy}
     }
     \pgfmathparse{\arabic{dummy}/2}
     \expandafter\setmiddle\expandafter{\pgfmathresult}
  }%

\newcommand{\resetwiretypes}{
  \foreach \rownum in {1,...,\the\pgfmatrixcurrentrow} {%
\expandafter\setwiretype\expandafter[\rownum]{u} 
  }
}

\tikzset{%
  strike arrow/.style n args={3}{
    decoration={markings, mark=at position 0.5 with {
        \draw [internal,-] 
            ++ (#1, #2 )
            -- ( -#1, -#2) node [anchor=south west, inner sep=0pt] {$\scriptstyle #3$};} 
    },
    postaction={decorate},
}}
\newcommand{\qwbundle}[2][]{%
  \pgfkeys{/quantikz/gates/.cd,style=,Strike Width=0.08cm,Strike Height=0.12cm,#1} 
  \pgfkeysgetvalue{/quantikz/gates/style}{\style}
  \pgfkeysgetvalue{/quantikz/gates/Strike Width}{\sw}
  \pgfkeysgetvalue{/quantikz/gates/Strike Height}{\sh}
  \edef\arg{strike arrow={\sw}{\sh}{#2},\style}
			\expandafter\arrow\expandafter[\arg,phantom]{l}%
	}

\newcommand{\vcw}[1]{
\ifnumcomp{#1}{>}{0}{%
  \wire[d][#1]{c}
}{\ifnumcomp{#1}{<}{0}{%
  \wire[u][-#1]{c}
}{\PackageWarning{quantikz}{You seem to have a vertical classical wire with no height in cell \the\pgfmatrixcurrentrow-\the\pgfmatrixcurrentcolumn!}}}
}
\newcommand{\vqw}[1]{
\ifnumcomp{#1}{>}{0}{%
  \wire[d][#1]{q}
}{\ifnumcomp{#1}{<}{0}{%
  \wire[u][-#1]{q}
}{\PackageWarning{quantikz}{You seem to have a vertical quantum wire with no height in cell \the\pgfmatrixcurrentrow-\the\pgfmatrixcurrentcolumn!}}}
}

\newcommand{\cw}{\wire{c}}
\NewExpandableDocumentCommand{\cwbend}{m}{
  \phase{}\vcw{#1}\cw
}

\newcommand*\pgfdeclareanchoralias[3]{%
    \expandafter\def\csname pgf@anchor@#1@#3\expandafter\endcsname
            \expandafter{\csname pgf@anchor@#1@#2\endcsname}}
\def\pgfaddtoshape#1#2{%
  \begingroup
  \def\pgf@sm@shape@name{#1}%
  \let\anchor\pgf@sh@anchor
  #2%
  \endgroup
}

\pgfaddtoshape{rectangle}{%
    \anchor{dendtwo}{%
    \pgf@process{\southwest}%
    \pgf@xa=.5\pgf@x%
    \pgf@process{\northeast}%
    \pgf@x=.5\pgf@x%
    \advance\pgf@x by \pgf@xa%
    \advance\pgf@x by \pgfkeysvalueof{/tikz/commutative diagrams/classical gap}%
  }%
  \anchor{dstarttwo}{%
    \pgf@process{\northeast}%
    \pgf@xa=.5\pgf@x%
    \pgf@process{\southwest}%
    \pgf@x=.5\pgf@x%
    \advance\pgf@x by \pgf@xa%
    \advance\pgf@x by \pgfkeysvalueof{/tikz/commutative diagrams/classical gap}%
  }%
  \anchor{dendone}{%
    \pgf@process{\southwest}%
    \pgf@xa=.5\pgf@x%
    \pgf@process{\northeast}%
    \pgf@x=.5\pgf@x%
    \advance\pgf@x by \pgf@xa%
    \advance\pgf@x by -\pgfkeysvalueof{/tikz/commutative diagrams/classical gap}%
  }%
  \anchor{dstartone}{%
    \pgf@process{\northeast}%
    \pgf@xa=.5\pgf@x%
    \pgf@process{\southwest}%
    \pgf@x=.5\pgf@x%
    \advance\pgf@x by \pgf@xa%
    \advance\pgf@x by -\pgfkeysvalueof{/tikz/commutative diagrams/classical gap}%
  }%
    \anchor{lstarttwo}{%
    \pgf@process{\northeast}%
    \pgf@ya=.5\pgf@y%
    \pgf@process{\southwest}%
    \pgf@y=.5\pgf@y%
    \advance\pgf@y by \pgf@ya%
    \advance\pgf@y by \pgfkeysvalueof{/tikz/commutative diagrams/classical gap}%
  }%
  \anchor{lendtwo}{%
    \pgf@process{\southwest}%
    \pgf@ya=.5\pgf@y%
    \pgf@process{\northeast}%
    \pgf@y=.5\pgf@y%
    \advance\pgf@y by \pgf@ya%
    \advance\pgf@y by \pgfkeysvalueof{/tikz/commutative diagrams/classical gap}%
  }%
  \anchor{lstartone}{%
    \pgf@process{\northeast}%
    \pgf@ya=.5\pgf@y%
    \pgf@process{\southwest}%
    \pgf@y=.5\pgf@y%
    \advance\pgf@y by \pgf@ya%
    \advance\pgf@y by -\pgfkeysvalueof{/tikz/commutative diagrams/classical gap}%
  }%
  \anchor{lendone}{%
    \pgf@process{\southwest}%
    \pgf@ya=.5\pgf@y%
    \pgf@process{\northeast}%
    \pgf@y=.5\pgf@y%
    \advance\pgf@y by \pgf@ya%
    \advance\pgf@y by -\pgfkeysvalueof{/tikz/commutative diagrams/classical gap}%
  }%
  }
\pgfdeclareanchoralias{rectangle}{dendtwo}{ustarttwo}
\pgfdeclareanchoralias{rectangle}{dendone}{ustartone}
\pgfdeclareanchoralias{rectangle}{dstarttwo}{uendtwo}
\pgfdeclareanchoralias{rectangle}{dstartone}{uendone}
\pgfdeclareanchoralias{rectangle}{lendtwo}{rstarttwo}
\pgfdeclareanchoralias{rectangle}{lendone}{rstartone}
\pgfdeclareanchoralias{rectangle}{lstarttwo}{rendtwo}
\pgfdeclareanchoralias{rectangle}{lstartone}{rendone}

\pgfaddtoshape{circle}{%
  \anchor{dstartone}{
    \centerpoint
    \pgf@xa=\radius
    \advance\pgf@x by-\pgfkeysvalueof{/tikz/commutative diagrams/classical gap}
    \ifdimgreater{\pgfkeysvalueof{/tikz/commutative diagrams/classical gap}}{\radius}{%
\PackageError{quantikz}{You have tried to create a control object with classical control wire, but "classical gap" is set too large.}{Change the environment parameter for the quantikz environment using the "classical gap=" key to a value smaller than 0.06cm.}
    }{}
    \pgfmathparse{-sqrt(\radius*\radius-\pgfkeysvalueof{/tikz/commutative diagrams/classical gap}*\pgfkeysvalueof{/tikz/commutative diagrams/classical gap})}
    \advance\pgf@y by\pgfmathresult pt
  }%
  \anchor{dstarttwo}{
    \centerpoint
    \pgf@xa=\radius
    \ifdimgreater{\pgfkeysvalueof{/tikz/commutative diagrams/classical gap}}{\radius}{%
\PackageError{quantikz}{You have tried to create a control object with classical control wire, but "classical gap" is set too large.}{Change the environment parameter for the quantikz environment using the "classical gap=" key to a value smaller than 0.06cm.}
    }{}
    \advance\pgf@x by\pgfkeysvalueof{/tikz/commutative diagrams/classical gap}
    \pgfmathparse{-sqrt(\radius*\radius-\pgfkeysvalueof{/tikz/commutative diagrams/classical gap}*\pgfkeysvalueof{/tikz/commutative diagrams/classical gap})}
    \advance\pgf@y by\pgfmathresult pt
  }%
  \anchor{dendone}{
    \centerpoint
    \pgf@xa=\radius
    \ifdimgreater{\pgfkeysvalueof{/tikz/commutative diagrams/classical gap}}{\radius}{%
\PackageError{quantikz}{You have tried to create a control object with classical control wire, but "classical gap" is set too large.}{Change the environment parameter for the quantikz environment using the "classical gap=" key to a value smaller than 0.06cm.}
    }{}
    \advance\pgf@x by-\pgfkeysvalueof{/tikz/commutative diagrams/classical gap}
    \pgfmathparse{sqrt(\radius*\radius-\pgfkeysvalueof{/tikz/commutative diagrams/classical gap}*\pgfkeysvalueof{/tikz/commutative diagrams/classical gap})}
    \advance\pgf@y by\pgfmathresult pt
  }%
  \anchor{dendtwo}{
    \centerpoint
    \pgf@xa=\radius
    \ifdimgreater{\pgfkeysvalueof{/tikz/commutative diagrams/classical gap}}{\radius}{%
\PackageError{quantikz}{You have tried to create a control object with classical control wire, but "classical gap" is set too large.}{Change the environment parameter for the quantikz environment using the "classical gap=" key to a value smaller than 0.06cm.}
    }{}
    \advance\pgf@x by\pgfkeysvalueof{/tikz/commutative diagrams/classical gap}
    \pgfmathparse{sqrt(\radius*\radius-\pgfkeysvalueof{/tikz/commutative diagrams/classical gap}*\pgfkeysvalueof{/tikz/commutative diagrams/classical gap})}
    \advance\pgf@y by\pgfmathresult pt
  }%
  \anchor{lstartone}{
    \centerpoint
    \pgf@xa=\radius
    \ifdimgreater{\pgfkeysvalueof{/tikz/commutative diagrams/classical gap}}{\radius}{%
\PackageError{quantikz}{You have tried to create a control object with classical control wire, but "classical gap" is set too large.}{Change the environment parameter for the quantikz environment using the "classical gap=" key to a value smaller than 0.06cm.}
    }{}
    \advance\pgf@y by-\pgfkeysvalueof{/tikz/commutative diagrams/classical gap}
    \pgfmathparse{-sqrt(\radius*\radius-\pgfkeysvalueof{/tikz/commutative diagrams/classical gap}*\pgfkeysvalueof{/tikz/commutative diagrams/classical gap})}
    \advance\pgf@x by\pgfmathresult pt
  }%
  \anchor{lstarttwo}{
    \centerpoint
    \pgf@xa=\radius
    \ifdimgreater{\pgfkeysvalueof{/tikz/commutative diagrams/classical gap}}{\radius}{%
\PackageError{quantikz}{You have tried to create a control object with classical control wire, but "classical gap" is set too large.}{Change the environment parameter for the quantikz environment using the "classical gap=" key to a value smaller than 0.06cm.}
    }{}
    \advance\pgf@y by\pgfkeysvalueof{/tikz/commutative diagrams/classical gap}
    \pgfmathparse{-sqrt(\radius*\radius-\pgfkeysvalueof{/tikz/commutative diagrams/classical gap}*\pgfkeysvalueof{/tikz/commutative diagrams/classical gap})}
    \advance\pgf@x by\pgfmathresult pt
  }%
  \anchor{lendone}{
    \centerpoint
    \pgf@xa=\radius
    \ifdimgreater{\pgfkeysvalueof{/tikz/commutative diagrams/classical gap}}{\radius}{%
\PackageError{quantikz}{You have tried to create a control object with classical control wire, but "classical gap" is set too large.}{Change the environment parameter for the quantikz environment using the "classical gap=" key to a value smaller than 0.06cm.}
    }{}
    \advance\pgf@y by-\pgfkeysvalueof{/tikz/commutative diagrams/classical gap}
    \pgfmathparse{sqrt(\radius*\radius-\pgfkeysvalueof{/tikz/commutative diagrams/classical gap}*\pgfkeysvalueof{/tikz/commutative diagrams/classical gap})}
    \advance\pgf@x by\pgfmathresult pt
  }%
  \anchor{lendtwo}{
    \centerpoint
    \pgf@xa=\radius
    \ifdimgreater{\pgfkeysvalueof{/tikz/commutative diagrams/classical gap}}{\radius}{%
\PackageError{quantikz}{You have tried to create a control object with classical control wire, but "classical gap" is set too large.}{Change the environment parameter for the quantikz environment using the "classical gap=" key to a value smaller than 0.06cm.}
    }{}
    \advance\pgf@y by\pgfkeysvalueof{/tikz/commutative diagrams/classical gap}
    \pgfmathparse{sqrt(\radius*\radius-\pgfkeysvalueof{/tikz/commutative diagrams/classical gap}*\pgfkeysvalueof{/tikz/commutative diagrams/classical gap})}
    \advance\pgf@x by\pgfmathresult pt
  }%
}
\pgfdeclareanchoralias{circle}{dendtwo}{ustarttwo}
\pgfdeclareanchoralias{circle}{dendone}{ustartone}
\pgfdeclareanchoralias{circle}{dstarttwo}{uendtwo}
\pgfdeclareanchoralias{circle}{dstartone}{uendone}
\pgfdeclareanchoralias{circle}{lendtwo}{rstarttwo}
\pgfdeclareanchoralias{circle}{lendone}{rstartone}
\pgfdeclareanchoralias{circle}{lstarttwo}{rendtwo}
\pgfdeclareanchoralias{circle}{lstartone}{rendone}

\pgfaddtoshape{rounded rectangle}{%
	\anchor{dstartone}{%
 		\roundedrectanglepoints%
 		\pgfpointadd{\centerpoint}{\pgfpoint{-\pgfkeysvalueof{/tikz/commutative diagrams/classical gap}}{-\halfheight-\outerysep}}%
	}
	\anchor{dstarttwo}{%
 		\roundedrectanglepoints%
 		\pgfpointadd{\centerpoint}{\pgfpoint{\pgfkeysvalueof{/tikz/commutative diagrams/classical gap}}{-\halfheight-\outerysep}}%
	}
	\anchor{dendone}{%
 		\roundedrectanglepoints%
 		\pgfpointadd{\centerpoint}{\pgfpoint{-\pgfkeysvalueof{/tikz/commutative diagrams/classical gap}}{\halfheight+\outerysep}}%
	}
	\anchor{dendtwo}{%
 		\roundedrectanglepoints%
 		\pgfpointadd{\centerpoint}{\pgfpoint{\pgfkeysvalueof{/tikz/commutative diagrams/classical gap}}{\halfheight+\outerysep}}%
	}
	\anchor{lstarttwo}{%
	\roundedrectanglepoints%
    \ifx\westarc\pgf@lib@sh@misc@rr@text@concave%
    \pgfpointadd{\centerpoint}{\pgfpoint{-\halfwidth-\outerxsep}{\pgfkeysvalueof{/tikz/commutative diagrams/classical gap}}}%
    \else%
        \ifx\westarc\pgf@lib@sh@misc@rr@text@convex%
        		\pgfextract@process\arccenter{%
               	\pgfpointadd{\centerpoint}{\pgfpoint{-\halfwidth-\chordwidth+\radius}{+0pt}}%
            }%
            \pgfmathparse{sqrt((\radius+\outerxsep)^2-\pgfkeysvalueof{/tikz/commutative diagrams/classical gap}^2)}
            \pgfpointadd{\arccenter}{\pgfpoint{-\pgfmathresult pt}{\pgfkeysvalueof{/tikz/commutative diagrams/classical gap}}}
        \else%
            \pgfpointadd{\centerpoint}{\pgfpoint{-\halfwidth-\outerxsep}{\pgfkeysvalueof{/tikz/commutative diagrams/classical gap}}}%
        \fi%
    \fi%
	}
	\anchor{lstartone}{%
	\roundedrectanglepoints%
   \ifx\westarc\pgf@lib@sh@misc@rr@text@concave%
    \pgfpointadd{\centerpoint}{\pgfpoint{-\halfwidth-\outerxsep}{-\pgfkeysvalueof{/tikz/commutative diagrams/classical gap}}}%
    \else%
        \ifx\westarc\pgf@lib@sh@misc@rr@text@convex%
        		\pgfextract@process\arccenter{%
               	\pgfpointadd{\centerpoint}{\pgfpoint{-\halfwidth-\chordwidth+\radius}{+0pt}}%
            }%
            \pgfmathparse{sqrt((\radius+\outerxsep)^2-\pgfkeysvalueof{/tikz/commutative diagrams/classical gap}^2)}
            \pgfpointadd{\arccenter}{\pgfpoint{-\pgfmathresult pt}{-\pgfkeysvalueof{/tikz/commutative diagrams/classical gap}}}
        \else%
            \pgfpointadd{\centerpoint}{\pgfpoint{-\halfwidth-\outerxsep}{-\pgfkeysvalueof{/tikz/commutative diagrams/classical gap}}}%
        \fi%
    \fi%
	}	
	\anchor{lendtwo}{%
	\roundedrectanglepoints%
    \ifx\eastarc\pgf@lib@sh@misc@rr@text@concave%
    \else%
        \ifx\eastarc\pgf@lib@sh@misc@rr@text@convex%
        		\pgfextract@process\arccenter{%
               	\pgfpointadd{\centerpoint}{\pgfpoint{\halfwidth+\chordwidth-\radius}{+0pt}}%
            }%
            \pgfmathparse{sqrt((\radius+\outerxsep)^2-\pgfkeysvalueof{/tikz/commutative diagrams/classical gap}^2)}
            \pgfpointadd{\arccenter}{\pgfpoint{\pgfmathresult pt}{\pgfkeysvalueof{/tikz/commutative diagrams/classical gap}}}
        \else%
            \pgfpointadd{\centerpoint}{\pgfpoint{\halfwidth}{\pgfkeysvalueof{/tikz/commutative diagrams/classical gap}}}%
        \fi%
    \fi%
	}
	\anchor{lendone}{%
	\roundedrectanglepoints%
    \ifx\eastarc\pgf@lib@sh@misc@rr@text@concave%
    \else%
        \ifx\eastarc\pgf@lib@sh@misc@rr@text@convex%
        		\pgfextract@process\arccenter{%
               	\pgfpointadd{\centerpoint}{\pgfpoint{\halfwidth+\chordwidth-\radius}{+0pt}}%
            }%
            \pgfmathparse{sqrt((\radius+\outerxsep)^2-\pgfkeysvalueof{/tikz/commutative diagrams/classical gap}^2)}
            \pgfpointadd{\arccenter}{\pgfpoint{\pgfmathresult pt}{-\pgfkeysvalueof{/tikz/commutative diagrams/classical gap}}}
        \else%
            \pgfpointadd{\centerpoint}{\pgfpoint{\halfwidth}{-\pgfkeysvalueof{/tikz/commutative diagrams/classical gap}}}%
        \fi%
    \fi%
	}
	}
\pgfdeclareanchoralias{rounded rectangle}{dendtwo}{ustarttwo}
\pgfdeclareanchoralias{rounded rectangle}{dendone}{ustartone}
\pgfdeclareanchoralias{rounded rectangle}{dstarttwo}{uendtwo}
\pgfdeclareanchoralias{rounded rectangle}{dstartone}{uendone}
\pgfdeclareanchoralias{rounded rectangle}{lendtwo}{rstarttwo}
\pgfdeclareanchoralias{rounded rectangle}{lendone}{rstartone}
\pgfdeclareanchoralias{rounded rectangle}{lstarttwo}{rendtwo}
\pgfdeclareanchoralias{rounded rectangle}{lstartone}{rendone}

\pgfaddtoshape{signal}{%
	\anchor{lstarttwo}{%
		\installsignalparameters
		\let\firstpoint\anchornorthwest
		\let\secondpoint\anchorwest
    \pgfpointintersectionoflines%
      {\firstpoint}%
      {\secondpoint}%
      {\pgfpointadd{\secondpoint}{\pgfpoint{0cm}{\pgfkeysvalueof{/tikz/commutative diagrams/classical gap}}}}%
      {\pgfpointadd{\secondpoint}{\pgfpoint{0.5cm}{\pgfkeysvalueof{/tikz/commutative diagrams/classical gap}}}}%
	}
	\anchor{lstartone}{%
		\installsignalparameters
		\let\firstpoint\anchorsouthwest
		\let\secondpoint\anchorwest
		\pgfpointintersectionoflines%
      {\firstpoint}%
      {\secondpoint}%
      {\pgfpointadd{\secondpoint}{\pgfpoint{0cm}{-\pgfkeysvalueof{/tikz/commutative diagrams/classical gap}}}}%
      {\pgfpointadd{\secondpoint}{\pgfpoint{0.5cm}{-\pgfkeysvalueof{/tikz/commutative diagrams/classical gap}}}}%
	}
	\anchor{lendtwo}{%
		\installsignalparameters
		\let\firstpoint\anchornortheast
		\let\secondpoint\anchoreast
    \pgfpointintersectionoflines%
      {\firstpoint}%
      {\secondpoint}%
      {\pgfpointadd{\secondpoint}{\pgfpoint{0cm}{-\pgfkeysvalueof{/tikz/commutative diagrams/classical gap}}}}%
      {\pgfpointadd{\secondpoint}{\pgfpoint{0.5cm}{-\pgfkeysvalueof{/tikz/commutative diagrams/classical gap}}}}%
	}
	\anchor{lendone}{%
		\installsignalparameters
		\let\firstpoint\anchorsoutheast
		\let\secondpoint\anchoreast
    \pgfpointintersectionoflines%
      {\firstpoint}%
      {\secondpoint}%
      {\pgfpointadd{\secondpoint}{\pgfpoint{0cm}{\pgfkeysvalueof{/tikz/commutative diagrams/classical gap}}}}%
      {\pgfpointadd{\secondpoint}{\pgfpoint{0.5cm}{\pgfkeysvalueof{/tikz/commutative diagrams/classical gap}}}}%
	}
  \anchor{dstarttwo}{%
  	\installsignalparameters
    \pgf@process{\southanchor}%
    \advance\pgf@x by \pgfkeysvalueof{/tikz/commutative diagrams/classical gap}%
  }%
  \anchor{dstartone}{%
  	\installsignalparameters
    \pgf@process{\southanchor}%
    \advance\pgf@x by -\pgfkeysvalueof{/tikz/commutative diagrams/classical gap}%
  }%
  \anchor{dendtwo}{%
  	\installsignalparameters
    \pgf@process{\northanchor}%
    \advance\pgf@x by \pgfkeysvalueof{/tikz/commutative diagrams/classical gap}%
  }%
  \anchor{dendone}{%
  	\installsignalparameters
    \pgf@process{\northanchor}%
    \advance\pgf@x by -\pgfkeysvalueof{/tikz/commutative diagrams/classical gap}%
  }
 }
\pgfdeclareanchoralias{signal}{dendtwo}{ustarttwo}
\pgfdeclareanchoralias{signal}{dendone}{ustartone}
\pgfdeclareanchoralias{signal}{dstarttwo}{uendtwo}
\pgfdeclareanchoralias{signal}{dstartone}{uendone}
\pgfdeclareanchoralias{signal}{lendtwo}{rstarttwo}
\pgfdeclareanchoralias{signal}{lendone}{rstartone}
\pgfdeclareanchoralias{signal}{lstarttwo}{rendtwo}
\pgfdeclareanchoralias{signal}{lstartone}{rendone}

\tikzset{
circle phase/.style={fill,shape=circle,minimum size=0.12cm,draw},
rrectangle phase/.style={fill,shape=rectangle,rounded corners=1.5pt,minimum width=3pt,minimum height=2.5*\pgfkeysvalueof{/tikz/commutative diagrams/classical gap}+3pt,draw},
phase/.code={%
  \pgfkeys{/quantikz/gates/.cd,style=,label style=,#1}%
  \pgfkeysgetvalue{/quantikz/gates/style}{\style}
  \ifcsundef{wire@type@\the\pgfmatrixcurrentrow}{
    \edef\wiretype{q}
  }{%
    \edef\wiretype{\csname wire@type@\the\pgfmatrixcurrentrow\endcsname}
  }
  \ifcsstring{wiretype}{b}{\ifdimless{\pgfkeysvalueof{/tikz/commutative diagrams/classical gap}}{0.04cm}{\tikzset{circle phase}}{\tikzset{rrectangle phase}}}{%
    \ifcsstring{wiretype}{c}{\ifdimless{\pgfkeysvalueof{/tikz/commutative diagrams/classical gap}}{0.04cm}{\tikzset{circle phase}}{\tikzset{rrectangle phase}}}{\tikzset{circle phase}}
  }
  \expandafter\tikzset\expandafter{\style}
  \pgfkeys{/quantikz/gates/.cd,style=,label style=,#1}
  },
phase label/.code={\tikzset{label distance=2mm,anchor=mid,label position=45}
  \pgfkeys{/quantikz/gates/.cd,style=,label style=,#1}%
  \pgfkeysgetvalue{/quantikz/gates/style}{\tstyle}
  \pgfkeysgetvalue{/quantikz/gates/label style}{\lstyle}
  \edef\style{\tstyle,\lstyle}
  \expandafter\tikzset\expandafter{\style}
},
}

\DeclareExpandableDocumentCommand{\phase}{O{}m}{|[phase={#1},label={[phase label={#1}]#2}]| {}}
\DeclareExpandableDocumentCommand{\control}{O{}m}{|[phase={#1}]| {}}
\DeclareExpandableDocumentCommand{\ocontrol}{O{}m}{|[phase={#1,open}]| {}}
\DeclareExpandableDocumentCommand{\targ}{O{}m}{|[circlewc={#1}]| {}}
\DeclareExpandableDocumentCommand{\targX}{O{}m}{|[crossx2={#1}]| {}}

\tikzset{
	cross/.style={path picture={ 
		\draw[internal](path picture bounding box.north) -- (path picture bounding box.south) (path picture bounding box.west) -- (path picture bounding box.east);
	}},
  circlewc/.code={
  \tikzset{draw,circle,cross,minimum width=4pt,inner sep=3pt}
    \pgfkeys{/quantikz/gates/.cd,style=,#1}%
    \pgfkeysgetvalue{/quantikz/gates/style}{\style}
    \expandafter\tikzset\expandafter{\style}
  },
  crossx/.style={path picture={ 
		\draw[internal,inner sep=0pt]
		(path picture bounding box.south east) -- (path picture bounding box.north west) (path picture bounding box.south west) -- (path picture bounding box.north east); 
	}},
  crossdraw/.pic = {
    \begin{pgfinterruptboundingbox}
      \node[cross out,draw,minimum size=0.7em,#1] {};
    \end{pgfinterruptboundingbox}
  },
  crossx2/.code={
    \pgfkeys{/quantikz/gates/.cd,style=,#1}%
    \pgfkeysgetvalue{/quantikz/gates/style}{\style}
    \edef\styling{crossx3=\style}
    \expandafter\tikzset\expandafter{\styling}
  },
  crossx3/.style={
    append after command={
      (\tikzlastnode.center) pic{crossdraw={#1}}
    }
  }
}

\tikzset{
  meter/.style={draw,
    filling,
    minimum width=2em,
    minimum height=1.5em,
    rectangle, 
    font=\vphantom{A}, 
    thickness,
    path picture={
        \draw ([shift={(.1,-.06)}]path picture bounding box.west) to[bend left=50] ([shift={(-.1,-.06)}]path picture bounding box.east);
        \draw[-{Latex[scale=0.6]}] ([shift={(0,-.1)}]path picture bounding box.center) -- ([shift={(-.1,.2)}]path picture bounding box.east);
    },
    },
    my label/.style={yshift=0.1cm,above,align=center},
}
\DeclareExpandableDocumentCommand{\meter}{O{}O{2em}O{1.5em}m}{%
\gate[#1,priority label=above,ps=meter,disable auto height][#2][#3]{#4}
}

\tikzset{
    metercw/.style={draw=none,
    yshift=0.375em,
        fill=none,
        minimum width=2em,
        minimum height=2.25em,
        font=\vphantom{A}, 
        thickness,
        path picture={
        \node[draw,thickness,filling,#1,inner sep=0pt, minimum height=0pt,minimum width=0pt,fit={([shift={(.5\pgflinewidth,.5\pgflinewidth)}]path picture bounding box.south west) ([shift={(-.5\pgflinewidth,-0.75em)}]path picture bounding box.north east)}] (rect) {};
          \draw ([xshift=\pgfkeysvalueof{/tikz/commutative diagrams/classical gap},yshift=-0.75em]path picture bounding box.north) -- ([xshift=\pgfkeysvalueof{/tikz/commutative diagrams/classical gap}]path picture bounding box.north);
          \draw ([xshift=-\pgfkeysvalueof{/tikz/commutative diagrams/classical gap},yshift=-0.75em]path picture bounding box.north) -- ([xshift=-\pgfkeysvalueof{/tikz/commutative diagrams/classical gap}]path picture bounding box.north);
            \draw ([shift={(.1,-.06)}]rect.west) to[bend left=50] ([shift={(-.1,-.06)}]rect.east);
        \draw[-{Latex[scale=0.6]}] ([shift={(0,-.1)}]rect.center) -- ([shift={(-.1,.2)}]rect.east);
        }
    }
}
\DeclareExpandableDocumentCommand{\metercw}{O{}O{2em}O{2.25em}m}{%
\gate[#1,priority label=above,ps=metercw,disable auto height][#2][#3]{#4}
}

\tikzset{measuretab/.style={draw,signal,signal to=west,filling,minimum width=2em, minimum height=1em,inner sep=4pt}}
\DeclareExpandableDocumentCommand{\measuretab}{O{}{m}}{|[measuretab,#1]| {#2}}

\tikzset{
  meterD/.style={
        draw,
        shape=rounded rectangle,
        rounded rectangle west arc=none,
        inner sep=4pt,
        filling
    },
  inputD/.style={
        draw,
        shape=rounded rectangle,
        rounded rectangle east arc=none,
        inner sep=4pt,
        filling
    }
}
\DeclareExpandableDocumentCommand{\meterD}{O{}{m}}{|[meterD,#1]| {#2}}
\DeclareExpandableDocumentCommand{\inputD}{O{}{m}}{|[inputD,#1]| {#2}\wireoverride{n}}
\tikzset{measure/.style={draw=black,rounded rectangle,filling, minimum width=2em, minimum height=1em, inner sep=4pt}}

\DeclareExpandableDocumentCommand{\measure}{O{}{m}}{|[measure,#1]| {#2}}

\tikzset{trash/.style={path picture={
    \edef\yshift{\pgfkeysvalueof{/tikz/commutative diagrams/classical gap}}
    \ifcsstring{wire@type@\the\pgfmatrixcurrentrow}{c}{%
      \draw[internal,inner sep=0pt,-stealth] ([yshift={\yshift}]path picture bounding box.west) -- ([yshift={\yshift}]path picture bounding box.center) -- (path picture bounding box.south);
      \draw[internal,inner sep=0pt] ([yshift={-\yshift}]path picture bounding box.west) -- ([yshift={-\yshift}]path picture bounding box.center);
    }{%
      \draw[internal,inner sep=0pt,-stealth] (path picture bounding box.west) -- (path picture bounding box.center) -- (path picture bounding box.south);
      \ifcsstring{wire@type@\the\pgfmatrixcurrentrow}{b}{%
        \draw[internal,inner sep=0pt] ([yshift={\yshift}]path picture bounding box.west) -- ([yshift={\yshift}]path picture bounding box.center) -- (path picture bounding box.center);
        \draw[internal,inner sep=0pt] ([yshift={-\yshift}]path picture bounding box.west) -- ([yshift={-\yshift}]path picture bounding box.center);
      }{}
    }
    },
    minimum height=2.5em,
    minimum width=2em}}

\DeclareExpandableDocumentCommand{\trash}{O{}{m}}{|[trash,label={below:#2},#1]| {}}

\tikzset{ground/.style={path picture={
    \draw[internal,inner sep=0pt]([xshift={0.5\pgflinewidth}]path picture bounding box.south west) -- ([xshift={0.5\pgflinewidth}]path picture bounding box.north west);
    \draw[internal,inner sep=0pt]([xshift={0.5\pgflinewidth+2*\pgfkeysvalueof{/tikz/commutative diagrams/classical gap}},yshift={\pgfkeysvalueof{/tikz/commutative diagrams/classical gap}}]path picture bounding box.south west) -- ([xshift={0.5\pgflinewidth+2*\pgfkeysvalueof{/tikz/commutative diagrams/classical gap}},yshift={-\pgfkeysvalueof{/tikz/commutative diagrams/classical gap}}]path picture bounding box.north west);
    \draw[internal,inner sep=0pt]([xshift={0.5\pgflinewidth+4*\pgfkeysvalueof{/tikz/commutative diagrams/classical gap}},yshift={2*\pgfkeysvalueof{/tikz/commutative diagrams/classical gap}}]path picture bounding box.south west) -- ([xshift={0.5\pgflinewidth+4*\pgfkeysvalueof{/tikz/commutative diagrams/classical gap}},yshift={-2*\pgfkeysvalueof{/tikz/commutative diagrams/classical gap}}]path picture bounding box.north west);
  },
  minimum height=8*\pgfkeysvalueof{/tikz/commutative diagrams/classical gap},
  minimum width=5*\pgfkeysvalueof{/tikz/commutative diagrams/classical gap}
  }}
\DeclareExpandableDocumentCommand{\ground}{O{}{m}}{|[ground,label={below:#2},#1]| {}}

\NewExpandableDocumentCommand{\ctrl}{O{}m}{\control[#1]{}%
  \pgfkeys{/quantikz/gates/.cd,style=,label style=,wire style=,vertical wire=q,#1}%
  \pgfkeysgetvalue{/quantikz/gates/style}{\tstyle}
  \pgfkeysgetvalue{/quantikz/gates/wire style}{\wstyle}
  \edef\style{\tstyle,\wstyle}
  \pgfkeysgetvalue{/quantikz/gates/vertical wire}{\wtype}
\ifnumcomp{#2}{>}{0}{%
   \expandafter\expandafter\expandafter\expandedwire\expandafter\expandafter\expandafter{\expandafter\style\expandafter}\expandafter{\wtype}{d}{#2}
}{}
\ifnumcomp{#2}{<}{0}{%
  \expandafter\expandafter\expandafter\expandedwire\expandafter\expandafter\expandafter{\expandafter\style\expandafter}\expandafter{\wtype}{u}{-#2}
}{}
}
\NewExpandableDocumentCommand{\octrl}{O{}m}{\ctrl[#1,open]{#2}}

\NewDocumentCommand\expandedwire{mmmm}{\wire[#3][#4][#1]{#2}}

\DeclareExpandableDocumentCommand{\swap}{O{}m}{
|[crossx2={#1}]| {}
\pgfkeys{/quantikz/gates/.cd,partial swap=,style=,partial position=0.5,label style=,vertical wire=q,#1}%
\pgfkeysgetvalue{/quantikz/gates/partial swap}{\partial}
\pgfkeysgetvalue{/quantikz/gates/vertical wire}{\wtype}
\pgfkeysgetvalue{/quantikz/gates/style}{\tstyle}
\ifdefempty{\partial}{%
  \edef\tempstyle{\tstyle}
  }{%
  \pgfkeysgetvalue{/quantikz/gates/partial position}{\pos}
  \pgfkeysgetvalue{/quantikz/gates/label style}{\lstyle}
  \ifdefstring{\wtype}{c}{%
\edef\tempstyle{"{\partial}"{grade,pos=\pos,\lstyle,xshift=-\pgfkeysvalueof{/tikz/commutative diagrams/classical gap}},\tstyle}
  }{%
  \edef\tempstyle{"{\partial}"{grade,pos=\pos,\lstyle},\tstyle}
  }
  }
 \expandafter\expandafter\expandafter\expandedwire\expandafter\expandafter\expandafter{\expandafter\tempstyle\expandafter}\expandafter{\wtype}{d}{#2}
}

\DeclareDocumentCommand{\makeebit}{O{}m}{
  \pgfkeys{/quantikz/gates/.cd,style=,label style=,angle=-45,#1}%
  \pgfkeysgetvalue{/quantikz/gates/angle}{\angle}
  \pgfkeysgetvalue{/quantikz/gates/style}{\style}
  \pgfkeysgetvalue{/quantikz/gates/label style}{\lstyle}
  \expandafter\expandafter\expandafter\expandafter\expandafter\expandafter\expandafter\make@ebit\expandafter\expandafter\expandafter\expandafter\expandafter\expandafter\expandafter{\expandafter\expandafter\expandafter\style\expandafter\expandafter\expandafter}\expandafter\expandafter\expandafter{\expandafter\lstyle\expandafter}\expandafter{\angle}{#2}
}
\DeclareDocumentCommand{\make@ebit}{mmmm}{%
  \arrow[arrows,line cap=round,#1,to path={(\tikztostart) --  ($(\tikztostart)!{0.5/cos(#3)}!#3:(\tikztotarget)$) node [anchor=east,style={#2}]{#4} --(\tikztotarget) }]{d}
}

\newlength{\myl}
\newlength{\myh}
\newlength{\myd}

\newcounter{aaa}
\tikzset{
  apply/.style args={#1 except on segments #2}{postaction={
      /utils/exec={
        \@for\mattempa:=#2\do{\csdef{aaa@\mattempa}{}}
        \setcounter{aaa}{0}
      },
      decorate,decoration={show path construction,
        moveto code={},
        lineto code={
          \stepcounter{aaa}
          \ifcsdef{aaa@\theaaa}{}{
            \path[#1] (\tikzinputsegmentfirst) -- (\tikzinputsegmentlast);
          }
        },
        curveto code={
          \stepcounter{aaa}
          \ifcsdef{aaa@\theaaa}{}{
            \path [#1] (\tikzinputsegmentfirst) .. controls
            (\tikzinputsegmentsupporta) and (\tikzinputsegmentsupportb)
            ..(\tikzinputsegmentlast);
          }
        },
        closepath code={
          \stepcounter{aaa}
          \ifcsdef{aaa@\theaaa}{}{
            \path [#1] (\tikzinputsegmentfirst) -- (\tikzinputsegmentlast);
          }
        },
      },
    },
  },
}

\protected\def\verticaltext#1{\leavevmode\bgroup\vbox\bgroup\xvvv#1\relax}
\def\xvvv{\afterassignment\xxvvv\let\tmp= }
\def\xxvvv{%
\ifx\tmp\relax\egroup\egroup\let\next\relax
 \else
\hbox to 1.1em{\hfill\tmp\hfill}
\let\next\xvvv\fi
\next}
\long\def\ifnodedefined#1#2#3{%
    \@ifundefined{pgf@sh@ns@#1}{#3}{#2}%
}

\pgfmathsetmacro\MathAxis{height("$\vcenter{}$")}

\newcounter{wirenumberpermute}

\newcommand{\permute}[1]{%
\hphantom{Wide}%
\def\firstlist{#1}
 	\edef\n{\the\pgfmatrixcurrentrow} 
 	\edef\m{\the\pgfmatrixcurrentcolumn} 
 	\edef\mn{\the\numexpr\m-1\relax}
 	\edef\mp{\the\numexpr\m+1\relax}
 	\settowidth{\myl}{$Wide$}
 	\setcounter{wirenumberpermute}{0}
 	\foreach \x [count=\c] in \firstlist {%
 		\edef\start{\the\numexpr\c+\n-1\relax}%
 		\edef\endy{\the\numexpr\x+\n-1\relax}%
    \csxdef{cell@width@\start-\m}{\the\myl} 
 		\stepcounter{wirenumberpermute}
 	 	}
 	 	\expandafter\expandafter\expandafter\pgfutil@g@addto@macro\expandafter\expandafter\expandafter\tikzcd@atendsavedpaths\expandafter\expandafter\expandafter{%
 	 	\expandafter\expandafter\expandafter\wirepair@end\expandafter\expandafter\expandafter{\expandafter\n\expandafter}\expandafter{\m}{#1}%
 		}
 	\edef\lim{\the\numexpr\arabic{wirenumberpermute}+\n-1\relax}
 	 	\foreach \i in {\n,...,\lim} {%
 	     \edef\newcom{\noexpand\vqwexplicit{\i-\m}{\i-\mn}}
 	 		 \newcom%
 	 	}
}

\newcommand{\wirepair@end}[3]{
	\xdef\LoopGG{}
	\edef\i{#1}
	\def\firstlist{#3}
	\foreach \n in \firstlist {%
	\ifnodedefined{\tikzcdmatrixname-\the\numexpr\n+\i-1\relax-#2}{%
		\xdef\LoopGG{\LoopGG(\tikzcdmatrixname-\the\numexpr\n+\i-1\relax-#2)}
		}{}
	}
	\ifnodedefined{\tikzcdmatrixname-\i-#2}{%
		\xdef\LoopGG{\LoopGG(\tikzcdmatrixname-\i-#2)}
		}{}
	\node (group\tikzcdmatrixname-#1-#2) [fit=\LoopGG,transparent,inner sep=0pt] {\phantom{Wide}};
		\foreach \n [count=\c] in \firstlist{%
			\draw [line width=3pt,\pgfkeysvalueof{/tikz/commutative diagrams/background color},shorten >=0.9pt,shorten <=0.9pt] (group\tikzcdmatrixname-#1-#2.west|-\tikzcdmatrixname-\the\numexpr\i+\c-1\relax-#2.center) to[out=0,in=180] (group\tikzcdmatrixname-#1-#2.east|-\tikzcdmatrixname-\the\numexpr\i+\n-1\relax-#2.center);
			\draw [thickness] (group\tikzcdmatrixname-#1-#2.west|-\tikzcdmatrixname-\the\numexpr\i+\c-1\relax-#2.center) to[out=0,in=180] (group\tikzcdmatrixname-#1-#2.east|-\tikzcdmatrixname-\the\numexpr\i+\n-1\relax-#2.center);
		}
}

\DeclareExpandableDocumentCommand{\gate}{O{}O{1.5pt}O{1.5pt}m}{
	|[inner sep=4pt,minimum width=#2,minimum height=#3]|%
 	\edef\n{\the\pgfmatrixcurrentrow} 
 	\edef\m{\the\pgfmatrixcurrentcolumn} 
 	\edef\options{row=\n,col=\m,#1}
 	\def\toswap{0}%
 	\def\DisableMinSize{0}%
  	\pgfkeys{/quantikz/gates/.cd,wires=1,style=,label style=,braces=,ps=,#1}%
 	\pgfkeysgetvalue{/quantikz/gates/wires}{\quantwires}%
  \ifnumless{\quantwires}{0}{%
    \PackageError{quantikz}{You cannot have a gate command with a negative number of wires. The culprit appears to be cell \the\pgfmatrixcurrentrow-\the\pgfmatrixcurrentcolumn}
    }{%
      \ifnumequal{\quantwires}{0}{%
        \PackageError{quantikz}{You cannot have a gate command with 0 wires. The culprit appears to be cell \the\pgfmatrixcurrentrow-\the\pgfmatrixcurrentcolumn}
      }{}
      }
  \pgfkeyssetevalue{/quantikz/gates/style}{\pgfkeysvalueof{/quantikz/gates/ps},\pgfkeysvalueof{/quantikz/gates/style}}
 	\pgfkeysgetvalue{/quantikz/gates/style}{\a}%
 	\pgfkeysgetvalue{/quantikz/gates/label style}{\b}%
 	\ifthenelse{\toswap=1}{
  \ifnumequal{\quantwires}{2}{
  }{%
  \PackageWarning{quantikz}{You have asked for a swap gate in cell \the\pgfmatrixcurrentrow-\the\pgfmatrixcurrentcolumn. This required the number of wires that the gate acts on to be overridden. Check this is your intended behaviour}
 		\pgfkeys{/quantikz/gates/wires=2}
 		\def\quantwires{2}
    }
 		\phantom{wide}
 		\settowidth{\myl}{$wide$}
 		\settoheight{\myh}{$wide$}
 		\settodepth{\myd}{$wide$}
 	}{
 		\settowidth{\myl}{$#4$}
 		\ifthenelse{\DisableMinSize=1}{
 			\phantom{U}
 			\settoheight{\myh}{$U$}
 			\settodepth{\myd}{$U$}
 		}{
 			\phantom{#4}
 			\settoheight{\myh}{$#4$}
 			\settodepth{\myd}{$#4$}
 		}
 	}
 	\edef\k{\the\numexpr\n+\quantwires-1\relax}
  \ifnumgreater{\quantwires}{1}{%
 	\foreach \i in {\the\numexpr\n+1\relax,...,\k} {
    \csxdef{cell@width@\i-\m}{max(\the\myl+8pt,#2)} 
 	}
  \csxdef{cell@height@\k-\m}{max(\the\myh+\the\myd+8pt,#3)} 
 	}{}
	\expandafter\expandafter\expandafter\expandafter\expandafter\expandafter\expandafter\pgfutil@g@addto@macro\expandafter\expandafter\expandafter\expandafter\expandafter\expandafter\expandafter\tikzcd@atendsavedpaths\expandafter\expandafter\expandafter\expandafter\expandafter\expandafter\expandafter{%
		\expandafter\expandafter\expandafter\expandafter\expandafter\expandafter\expandafter\gate@end\expandafter\expandafter\expandafter\expandafter\expandafter\expandafter\expandafter{\expandafter\expandafter\expandafter\a\expandafter\expandafter\expandafter}\expandafter\expandafter\expandafter{\expandafter\b\expandafter}\expandafter{\options}{#4}
	}
}

\newcommand{\gate@end}[4]{
	\pgfkeys{/quantikz/gates/.cd,wires=1,priority label={center}}
	\def\toswap{0}
	\def\DisableMinSize{0}
 	\pgfkeys{/quantikz/gates/.cd,#3}
	\pgfkeysgetvalue{/quantikz/gates/wires}{\quantwires}
	\pgfkeysgetvalue{/quantikz/gates/row}{\row}
	\pgfkeysgetvalue{/quantikz/gates/col}{\col}
  \pgfkeysgetvalue{/quantikz/gates/priority label}{\priority}
	\ifthenelse{\toswap=1}{\def\quantwires{2}}{}
	\xdef\LoopGG{}
	\foreach \n in  {\row,...,\the\numexpr\row+\quantwires-1\relax} {
	\ifnodedefined{\tikzcdmatrixname-\n-\col}{
		\xdef\LoopGG{\LoopGG(\tikzcdmatrixname-\n-\col)}
		}{}
	}
	\ifthenelse{\toswap=1}{%
		\node (group\tikzcdmatrixname-\row-\col) [fit=\LoopGG,operator,inner sep=0pt,#1] {\hphantom{Wide}};
		\draw [thickness] (group\tikzcdmatrixname-\row-\col.west|-\tikzcdmatrixname-\row-\col.center) to[out=0,in=180] (group\tikzcdmatrixname-\row-\col.east|-\tikzcdmatrixname-\the\numexpr\row+1\relax-\col.center);
		\draw [line width=3pt,\pgfkeysvalueof{/tikz/commutative diagrams/background color},shorten >=0.9pt,shorten <=0.9pt] (group\tikzcdmatrixname-\row-\col.east|-\tikzcdmatrixname-\row-\col.center) to[out=180,in=0] (group\tikzcdmatrixname-\row-\col.west|-\tikzcdmatrixname-\the\numexpr\row+1\relax-\col.center);
		\draw [thickness] (group\tikzcdmatrixname-\row-\col.east|-\tikzcdmatrixname-\row-\col.center) to[out=180,in=0] (group\tikzcdmatrixname-\row-\col.west|-\tikzcdmatrixname-\the\numexpr\row+1\relax-\col.center);
	}{%
	  \node (group\tikzcdmatrixname-\row-\col) [fit=\LoopGG,operator,inner sep=0pt,label={[gg label,#2]\priority:$#4$},#1] {\hphantom{$#4$}};
	}
}

\DeclareExpandableDocumentCommand{\ghost}{O{0pt}O{1.5pt}m}{
	|[inner ysep=4pt,minimum width=#1,minimum height=#2]| \vphantom{#3}
}

\newcommand\slice[2][]{%
	\pgfkeys{/quantikz/gates/.cd,wires=1,style=,label style=,braces=}
	\pgfkeys{/quantikz/gates/.cd,#1}%
 	\edef\options{\pgfkeysvalueof{/quantikz/gates/style}}
 	\edef\opts{\pgfkeysvalueof{/quantikz/gates/label style}}
	\edef\n{\the\pgfmatrixcurrentcolumn}
	\expandafter\expandafter\expandafter\expandafter\expandafter\expandafter\expandafter\pgfutil@g@addto@macro\expandafter\expandafter\expandafter\expandafter\expandafter\expandafter\expandafter\tikzcd@atendslices\expandafter\expandafter\expandafter\expandafter\expandafter\expandafter\expandafter{%
		\expandafter\expandafter\expandafter\expandafter\expandafter\expandafter\expandafter\slice@end\expandafter\expandafter\expandafter\expandafter\expandafter\expandafter\expandafter{\expandafter\expandafter\expandafter\n\expandafter\expandafter\expandafter}\expandafter\expandafter\expandafter{\expandafter\options\expandafter}\expandafter{\opts}{#2}%
	}}
\newcommand{\slice@end}[4]{
	\edef\top{($1/2*(\tikzcdmatrixname-col#1.east |- \tikzcdmatrixname-row1.north)+1/2*(\tikzcdmatrixname-col\the\numexpr#1+1\relax.west |- \tikzcdmatrixname-row1.north)$)}
	\edef\bottom{($1/2*(\tikzcdmatrixname-col#1.east |- \tikzcdmatrixname-row\the\pgfmatrixcurrentrow.south)+1/2*(\tikzcdmatrixname-col\the\numexpr#1+1\relax.west |- \tikzcdmatrixname-row\the\pgfmatrixcurrentrow.south)+(0,-3pt)$)}
	\expandafter\expandafter\expandafter\make@slice\expandafter\expandafter\expandafter{\expandafter\top\expandafter}\expandafter{\bottom}{#4}{#2}{#3}
}
\newcommand{\make@slice}[5]{
	\draw[slice,#4] #1 to node[pos=0,inner sep=4pt,anchor=south,color=black,#5] {#3} #2;
}
\newcommand{\sliceallr}{
	\edef\sstyle{\pgfkeysvalueof{/tikz/commutative diagrams/slice style}}
	\edef\slstyle{\pgfkeysvalueof{/tikz/commutative diagrams/slice label style}}
	\foreach \n in  {2,...,\the\numexpr\pgfmatrixcurrentcolumn-1-\pgfkeysvalueof{/tikz/commutative diagrams/remove end slices}\relax} {
		\edef\col{\the\numexpr\n-1\relax}
		\edef\title{\pgfkeysvalueof{/tikz/commutative diagrams/slice titles}}
		\expandafter\expandafter\expandafter\expandafter\expandafter\expandafter\expandafter\slice@end\expandafter\expandafter\expandafter\expandafter\expandafter\expandafter\expandafter{\expandafter\expandafter\expandafter\n\expandafter\expandafter\expandafter}\expandafter\expandafter\expandafter{\expandafter\sstyle\expandafter}\expandafter{\slstyle}{\title}
	}
}
\newcommand{\sliceallvr}{
	\edef\sstyle{\pgfkeysvalueof{/tikz/commutative diagrams/slice style}}
	\edef\slstyle{\pgfkeysvalueof{/tikz/commutative diagrams/slice label style}}
	\foreach \n in  {2,...,\the\numexpr\pgfmatrixcurrentcolumn-1-\pgfkeysvalueof{/tikz/commutative diagrams/remove end slices}\relax} {
		\edef\col{\the\numexpr\n-1\relax}
		\edef\title{\verticaltext{\pgfkeysvalueof{/tikz/commutative diagrams/slice titles}}}
		\expandafter\expandafter\expandafter\expandafter\expandafter\expandafter\expandafter\slice@end\expandafter\expandafter\expandafter\expandafter\expandafter\expandafter\expandafter{\expandafter\expandafter\expandafter\n\expandafter\expandafter\expandafter}\expandafter\expandafter\expandafter{\expandafter\sstyle\expandafter}\expandafter{\slstyle}{\title}
	}
}

\newcommand\lstick[2][]{%
	\pgfkeys{/quantikz/gates/.cd,wires=1,style=,label style=,braces=}
	\pgfkeys{/quantikz/gates/.cd,#1}%
	\edef\newoptions{row=\the\pgfmatrixcurrentrow,col=\the\pgfmatrixcurrentcolumn,#1}
	\pgfkeysgetvalue{/quantikz/gates/label style}{\options}
	\pgfkeysgetvalue{/quantikz/gates/braces}{\opts}
  \pgfkeysgetvalue{/quantikz/gates/wires}{\quantwires}
   \ifnumless{\quantwires}{0}{%
    \PackageError{quantikz}{You cannot have an lstick command with a negative number of wires. The culprit appears to be cell \the\pgfmatrixcurrentrow-\the\pgfmatrixcurrentcolumn}
    }{%
      \ifnumequal{\quantwires}{0}{%
        \PackageError{quantikz}{You cannot have an lstick command with 0 wires. The culprit appears to be cell \the\pgfmatrixcurrentrow-\the\pgfmatrixcurrentcolumn}
      }{}
      }
	\expandafter\expandafter\expandafter\expandafter\expandafter\expandafter\expandafter\pgfutil@g@addto@macro\expandafter\expandafter\expandafter\expandafter\expandafter\expandafter\expandafter\tikzcd@atendsavedpaths\expandafter\expandafter\expandafter\expandafter\expandafter\expandafter\expandafter{%
		\expandafter\expandafter\expandafter\expandafter\expandafter\expandafter\expandafter\groupinput@end\expandafter\expandafter\expandafter\expandafter\expandafter\expandafter\expandafter{\expandafter\expandafter\expandafter\newoptions\expandafter\expandafter\expandafter}\expandafter\expandafter\expandafter{\expandafter\options\expandafter}\expandafter{\opts}{#2}%
	}
}
\newcommand\rstick[2][]{%
	\pgfkeys{/quantikz/gates/.cd,wires=1,style=,label style=,braces=}
	\pgfkeys{/quantikz/gates/.cd,#1}%
	\edef\newoptions{row=\the\pgfmatrixcurrentrow,col=\the\pgfmatrixcurrentcolumn,#1}
	\pgfkeysgetvalue{/quantikz/gates/label style}{\options}
	\pgfkeysgetvalue{/quantikz/gates/braces}{\opts}
    \pgfkeysgetvalue{/quantikz/gates/wires}{\quantwires}
   \ifnumless{\quantwires}{0}{%
    \PackageError{quantikz}{You cannot have an rstick command with a negative number of wires. The culprit appears to be cell \the\pgfmatrixcurrentrow-\the\pgfmatrixcurrentcolumn}
    }{%
      \ifnumequal{\quantwires}{0}{%
        \PackageError{quantikz}{You cannot have an rstick command with 0 wires. The culprit appears to be cell \the\pgfmatrixcurrentrow-\the\pgfmatrixcurrentcolumn}
      }{}
      }
	\expandafter\expandafter\expandafter\expandafter\expandafter\expandafter\expandafter\pgfutil@g@addto@macro\expandafter\expandafter\expandafter\expandafter\expandafter\expandafter\expandafter\tikzcd@atendsavedpaths\expandafter\expandafter\expandafter\expandafter\expandafter\expandafter\expandafter{%
		\expandafter\expandafter\expandafter\expandafter\expandafter\expandafter\expandafter\groupoutput@end\expandafter\expandafter\expandafter\expandafter\expandafter\expandafter\expandafter{\expandafter\expandafter\expandafter\newoptions\expandafter\expandafter\expandafter}\expandafter\expandafter\expandafter{\expandafter\options\expandafter}\expandafter{\opts}{#2}%
	}
}

\newcommand\midstick[2][]{%
	\hphantom{\text{g#2g}}\ 
	\pgfkeys{/quantikz/gates/.cd,wires=1,style=,label style=,braces=}
	\pgfkeys{/quantikz/gates/.cd,#1}%
	\edef\newoptions{row=\the\pgfmatrixcurrentrow,col=\the\pgfmatrixcurrentcolumn,#1}
	\pgfkeysgetvalue{/quantikz/gates/wires}{\quantwires}
	\pgfkeysgetvalue{/quantikz/gates/label style}{\options}
	\pgfkeysgetvalue{/quantikz/gates/braces}{\opts}
   \ifnumless{\quantwires}{0}{%
    \PackageError{quantikz}{You cannot have a midstick command with a negative number of wires. The culprit appears to be cell \the\pgfmatrixcurrentrow-\the\pgfmatrixcurrentcolumn}
    }{%
      \ifnumequal{\quantwires}{0}{%
        \PackageError{quantikz}{You cannot have a midstick command with 0 wires. The culprit appears to be cell \the\pgfmatrixcurrentrow-\the\pgfmatrixcurrentcolumn}
      }{}
      }
	 \edef\n{\the\pgfmatrixcurrentrow} 
 	\edef\m{\the\pgfmatrixcurrentcolumn} 
	\edef\k{\the\numexpr\n+\quantwires-1\relax}
	\settowidth{\myl}{g#2g}
	\ifthenelse{\quantwires=1}{}{
	 	\foreach \i in {\the\numexpr\n+1\relax,...,\k} {
    \csxdef{cell@width@\i-\m}{\the\myl} 
 	}
 	}
	\expandafter\expandafter\expandafter\expandafter\expandafter\expandafter\expandafter\pgfutil@g@addto@macro\expandafter\expandafter\expandafter\expandafter\expandafter\expandafter\expandafter\tikzcd@atendsavedpaths\expandafter\expandafter\expandafter\expandafter\expandafter\expandafter\expandafter{%
		\expandafter\expandafter\expandafter\expandafter\expandafter\expandafter\expandafter\groupoutput@mid\expandafter\expandafter\expandafter\expandafter\expandafter\expandafter\expandafter{\expandafter\expandafter\expandafter\newoptions\expandafter\expandafter\expandafter}\expandafter\expandafter\expandafter{\expandafter\options\expandafter}\expandafter{\opts}{#2}%
	}
}
\newcommand{\ifcsstringeitheror}[4]{%
\ifcsstring{#1}{#2}{#4}{\ifcsstring{#1}{#3}{#4}{}}
}
\newcommand{\groupinput@end}[4]{
	\pgfkeys{/quantikz/gates/.cd,wires=1}
	\def\rightbrace{1}
 	\pgfkeys{/quantikz/gates/.cd,#1}%
	\pgfkeysgetvalue{/quantikz/gates/wires}{\quantwires}
	\pgfkeysgetvalue{/quantikz/gates/row}{\row}
	\pgfkeysgetvalue{/quantikz/gates/col}{\col}
	\xdef\LoopGI{}
  \ifcsstringeitheror{wire@type@\row}{c}{b}{
\xdef\LoopGI{\LoopGI($(\tikzcdmatrixname-\row-\col.center)+(0,\pgfkeysvalueof{/tikz/commutative diagrams/classical gap})$)}
  }
   \ifcsstringeitheror{wire@type@\the\numexpr\row+\quantwires-1\relax}{c}{b}{
\xdef\LoopGI{\LoopGI($(\tikzcdmatrixname-\the\numexpr\row+\quantwires-1\relax-\col.center)+(0,-\pgfkeysvalueof{/tikz/commutative diagrams/classical gap})$)}
  }
	\foreach \n in  {\row,...,\the\numexpr\row+\quantwires-1\relax} {
	\ifnodedefined{\tikzcdmatrixname-\n-\col}{
		\xdef\LoopGI{\LoopGI(\tikzcdmatrixname-\n-\col)} 
		}{}
		}
	\ifthenelse{\quantwires=1} {
		\node (ingr-\row) [fit=\LoopGI, inner sep=0pt,label={[align=center,#2]left:#4}] {};
	}{
	\node (ingr-\row) [fit=\LoopGI, inner sep=0pt,label={[align=center,anchor=east,xshift=-0.2cm,#2]left:#4}] {};
	\ifthenelse{\rightbrace=1}{
	\draw[dm,#3] ($(ingr-\row.north west)+(-0.1cm,0.1cm)$) to ($(ingr-\row.south west)+(-0.1cm,-0.1cm)$);
	}{}
	}
} %
\newcommand{\groupoutput@end}[4]{
	\pgfkeys{/quantikz/gates/.cd,wires=1}
	\def\leftbrace{1}
 	\pgfkeys{/quantikz/gates/.cd,#1}%
	\pgfkeysgetvalue{/quantikz/gates/wires}{\quantwires}
	\pgfkeysgetvalue{/quantikz/gates/row}{\row}
	\pgfkeysgetvalue{/quantikz/gates/col}{\col}
	\xdef\LoopGO{}
    \ifcsstringeitheror{wire@type@\row}{c}{b}{
\xdef\LoopGO{\LoopGO($(\tikzcdmatrixname-\row-\col.center)+(0,\pgfkeysvalueof{/tikz/commutative diagrams/classical gap})$)}
  }
   \ifcsstringeitheror{wire@type@\the\numexpr\row+\quantwires-1\relax}{c}{b}{
\xdef\LoopGO{\LoopGO($(\tikzcdmatrixname-\the\numexpr\row+\quantwires-1\relax-\col.center)+(0,-\pgfkeysvalueof{/tikz/commutative diagrams/classical gap})$)}
  }
	\foreach \n in  {\row,...,\the\numexpr\row+\quantwires-1\relax} {
		\ifnodedefined{\tikzcdmatrixname-\n-\col}{
			\xdef\LoopGO{\LoopGO(\tikzcdmatrixname-\n-\col)} 
		}}
		\ifthenelse{\quantwires=1} {
		\node (outgr-\row) [fit=\LoopGO, inner sep=0pt,label={[align=center,#2]right:#4}] {};
	}{
	\node (outgr-\row) [fit=\LoopGO, inner sep=0pt,label={[align=center,anchor=west,xshift=0.2cm,#2]left:#4}] {};
	\ifthenelse{\leftbrace=1}{
	\draw[dd,#3] ($(outgr-\row.north east)+(0.1cm,0.1cm)$) to ($(outgr-\row.south east)+(0.1cm,-0.1cm)$);
	}{}
	}
} %
\newcommand{\groupoutput@mid}[4]{
	\pgfkeys{/quantikz/gates/.cd,wires=1}
	\def\leftbrace{1}\def\rightbrace{1}
 	\pgfkeys{/quantikz/gates/.cd,#1}%
	\pgfkeysgetvalue{/quantikz/gates/wires}{\quantwires}
	\pgfkeysgetvalue{/quantikz/gates/row}{\row}
	\pgfkeysgetvalue{/quantikz/gates/col}{\col}
	\xdef\LoopGO{}
    \ifcsstringeitheror{wire@type@\row}{c}{b}{
\xdef\LoopGO{\LoopGO($(\tikzcdmatrixname-\row-\col.center)+(0,\pgfkeysvalueof{/tikz/commutative diagrams/classical gap})$)}
  }
   \ifcsstringeitheror{wire@type@\the\numexpr\row+\quantwires-1\relax}{c}{b}{
\xdef\LoopGO{\LoopGO($(\tikzcdmatrixname-\the\numexpr\row+\quantwires-1\relax-\col.center)+(0,-\pgfkeysvalueof{/tikz/commutative diagrams/classical gap})$)}
  }
	\foreach \n in  {\row,...,\the\numexpr\row+\quantwires-1\relax} {
		\ifnodedefined{\tikzcdmatrixname-\n-\col}{
			\xdef\LoopGO{\LoopGO(\tikzcdmatrixname-\n-\col)} 
		}}
		\ifthenelse{\quantwires=1} {
		\node (midgr-\row-\col) [fit=\LoopGO, inner sep=0pt,label={[align=center,anchor=mid,#2]center:#4}] {};
	}{
	\node (midgr-\row-\col) [fit=\LoopGO, inner sep=0pt,label={[align=center,anchor=mid,#2]center:#4}] {};
	\ifthenelse{\rightbrace=1}{
	\draw[dm,#3] ($(midgr-\row-\col.north east)+(-0.1cm,0.05cm)$) to ($(midgr-\row-\col.south east)+(-0.1cm,-0.05cm)$);
	}{}
	\ifthenelse{\leftbrace=1}{
	\draw[dd,#3] ($(midgr-\row-\col.north west)+(0.1cm,0.05cm)$) to ($(midgr-\row-\col.south west)+(0.1cm,-0.05cm)$);
	}{}
	}
} %
\newcommand\gateinput[2][]{%
	\pgfkeys{/quantikz/gates/.cd,wires=1,style=,label style=,braces=}%
	\pgfkeys{/quantikz/gates/.cd,#1}%
	\edef\newoptions{row=\the\pgfmatrixcurrentrow,col=\the\pgfmatrixcurrentcolumn,#1}
 	\pgfkeysgetvalue{/quantikz/gates/label style}{\options}
 	\pgfkeysgetvalue{/quantikz/gates/braces}{\opts}%
    \pgfkeysgetvalue{/quantikz/gates/wires}{\quantwires}
   \ifnumless{\quantwires}{0}{%
    \PackageError{quantikz}{You cannot have a gate input command with a negative number of wires. The culprit appears to be cell \the\pgfmatrixcurrentrow-\the\pgfmatrixcurrentcolumn}
    }{%
      \ifnumequal{\quantwires}{0}{%
        \PackageError{quantikz}{You cannot have a gate input command with 0 wires. The culprit appears to be cell \the\pgfmatrixcurrentrow-\the\pgfmatrixcurrentcolumn}
      }{}
      }
	\expandafter\expandafter\expandafter\expandafter\expandafter\expandafter\expandafter\pgfutil@g@addto@macro\expandafter\expandafter\expandafter\expandafter\expandafter\expandafter\expandafter\tikzcd@atendlabels\expandafter\expandafter\expandafter\expandafter\expandafter\expandafter\expandafter{%
		\expandafter\expandafter\expandafter\expandafter\expandafter\expandafter\expandafter\mginput@end\expandafter\expandafter\expandafter\expandafter\expandafter\expandafter\expandafter{\expandafter\expandafter\expandafter\newoptions\expandafter\expandafter\expandafter}\expandafter\expandafter\expandafter{\expandafter\options\expandafter}\expandafter{\opts}{#2}%
	}
}
\newcommand\gateoutput[2][]{%
	\pgfkeys{/quantikz/gates/.cd,wires=1,style=,label style=,braces=}
	\pgfkeys{/quantikz/gates/.cd,#1}%
	\edef\newoptions{row=\the\pgfmatrixcurrentrow,col=\the\pgfmatrixcurrentcolumn,#1}
 	\pgfkeysgetvalue{/quantikz/gates/label style}{\options}
 	\pgfkeysgetvalue{/quantikz/gates/braces}{\opts}
    \pgfkeysgetvalue{/quantikz/gates/wires}{\quantwires}
   \ifnumless{\quantwires}{0}{%
    \PackageError{quantikz}{You cannot have a gate output command with a negative number of wires. The culprit appears to be cell \the\pgfmatrixcurrentrow-\the\pgfmatrixcurrentcolumn}
    }{%
      \ifnumequal{\quantwires}{0}{%
        \PackageError{quantikz}{You cannot have a gate output command with 0 wires. The culprit appears to be cell \the\pgfmatrixcurrentrow-\the\pgfmatrixcurrentcolumn}
      }{}
      }
	\expandafter\expandafter\expandafter\expandafter\expandafter\expandafter\expandafter\pgfutil@g@addto@macro\expandafter\expandafter\expandafter\expandafter\expandafter\expandafter\expandafter\tikzcd@atendlabels\expandafter\expandafter\expandafter\expandafter\expandafter\expandafter\expandafter{%
		\expandafter\expandafter\expandafter\expandafter\expandafter\expandafter\expandafter\mgoutput@end\expandafter\expandafter\expandafter\expandafter\expandafter\expandafter\expandafter{\expandafter\expandafter\expandafter\newoptions\expandafter\expandafter\expandafter}\expandafter\expandafter\expandafter{\expandafter\options\expandafter}\expandafter{\opts}{#2}%
	}
}
\newcommand{\mginput@end}[4]{
	\pgfkeys{/quantikz/gates/.cd,wires=1}
 	\pgfkeys{/quantikz/gates/.cd,#1}%
 	\edef\quantwires{\pgfkeysvalueof{/quantikz/gates/wires}}
	\pgfkeysgetvalue{/quantikz/gates/row}{\row}
	\pgfkeysgetvalue{/quantikz/gates/col}{\col}
\xdef\cell{group\tikzcdmatrixname-1-\col}
\foreach \n in {\row,...,1} {%
	\ifnodedefined{group\tikzcdmatrixname-\n-\col}{%
    	\xdef\cell{group\tikzcdmatrixname-\n-\col}
    	\breakforeach
	}{}
}
\ifthenelse{\quantwires=1}{%
	\node at ($(\cell.west |- \tikzcdmatrixname-\row-\col.west)+(0,0cm)$)[leftinternal,#2]{#4};
}{%
\draw[dd,#3] ($(\cell.west |- \tikzcdmatrixname-\row-\col.west)+(0.1cm,0.1cm)$) to node[leftinternal,midway,#2] {#4} ($(\cell.west |- \tikzcdmatrixname-\the\numexpr\row+\quantwires-1\relax-\col.west)+(0.1cm,-0.1cm)$);
}
} %
\newcommand{\mgoutput@end}[4]{%
	\pgfkeys{/quantikz/gates/.cd,wires=1}
 	\pgfkeys{/quantikz/gates/.cd,#1}%
 	\edef\quantwires{\pgfkeysvalueof{/quantikz/gates/wires}}
	\pgfkeysgetvalue{/quantikz/gates/row}{\row}
	\pgfkeysgetvalue{/quantikz/gates/col}{\col}
\xdef\cell{group\tikzcdmatrixname-1-\col}
\foreach \n in {\row,...,1} {%
	\ifnodedefined{group\tikzcdmatrixname-\n-\col}{%
    	\xdef\cell{group\tikzcdmatrixname-\n-\col}
    	\breakforeach
	}{}
}
\ifthenelse{\quantwires=1}{%
	\node at ($(\cell.east |- \tikzcdmatrixname-\row-\col.east)+(0,0cm)$)[rightinternal,#2]{#4};
}{%
\draw[dm,#3] ($(\cell.east |- \tikzcdmatrixname-\row-\col.east)+(-0.1cm,0.1cm)$) to node[rightinternal,midway,#2] {#4} ($(\cell.east |- \tikzcdmatrixname-\the\numexpr\row+\quantwires-1\relax-\col.east)+(-0.1cm,-0.1cm)$);
}
} %

\newcommand\wave[1][]{%
\setwiretype{n}
	\edef\n{\the\pgfmatrixcurrentrow}
	\expandafter\pgfutil@g@addto@macro\expandafter\tikzcd@atendslices\expandafter{%
		\expandafter\wave@end\expandafter{\n}{#1}%
	}
}
\newcommand{\wave@end}[2]{
	\node (wave-#1) [fit=(\tikzcdmatrixname-row#1),wave,#2] {};
}

\newcommand\gategroup[2][]{%
	\pgfkeys{/quantikz/gates/.cd,wires=1,style=,label style=,braces=,steps=1}
	\pgfkeys{/quantikz/gates/.cd,#1}%
	\edef\newoptions{row=\the\pgfmatrixcurrentrow,col=\the\pgfmatrixcurrentcolumn,#1}
 	\pgfkeysgetvalue{/quantikz/gates/style}{\options}
 	\pgfkeysgetvalue{/quantikz/gates/label style}{\opts}
    \pgfkeysgetvalue{/quantikz/gates/wires}{\quantwires}
   \ifnumless{\quantwires}{0}{%
    \PackageError{quantikz}{You cannot have a gate group command with a negative number of wires. The culprit appears to be cell \the\pgfmatrixcurrentrow-\the\pgfmatrixcurrentcolumn}
    }{%
      \ifnumequal{\quantwires}{0}{%
        \PackageError{quantikz}{You cannot have a gate group command with 0 wires. The culprit appears to be cell \the\pgfmatrixcurrentrow-\the\pgfmatrixcurrentcolumn}
      }{}
      }
    \pgfkeysgetvalue{/quantikz/gates/steps}{\steps}
   \ifnumless{\steps}{0}{%
    \PackageError{quantikz}{You cannot have a gate group command with a negative number of steps. The culprit appears to be cell \the\pgfmatrixcurrentrow-\the\pgfmatrixcurrentcolumn}
    }{%
      \ifnumequal{\steps}{0}{%
        \PackageError{quantikz}{You cannot have a gate group command with 0 steps. The culprit appears to be cell \the\pgfmatrixcurrentrow-\the\pgfmatrixcurrentcolumn}
      }{}
      }
	\expandafter\expandafter\expandafter\expandafter\expandafter\expandafter\expandafter\pgfutil@g@addto@macro\expandafter\expandafter\expandafter\expandafter\expandafter\expandafter\expandafter\tikzcd@atendlabels\expandafter\expandafter\expandafter\expandafter\expandafter\expandafter\expandafter{%
		\expandafter\expandafter\expandafter\expandafter\expandafter\expandafter\expandafter\gategroup@end\expandafter\expandafter\expandafter\expandafter\expandafter\expandafter\expandafter{\expandafter\expandafter\expandafter\newoptions\expandafter\expandafter\expandafter}\expandafter\expandafter\expandafter{\expandafter\options\expandafter}\expandafter{\opts}{#2}%
	}
}
\newcommand{\gategroup@end}[4]{
	\pgfkeys{/quantikz/gates/.cd,wires=1,style=,label style=,braces=,steps=1}%
	\edef\background{0}%
	\pgfkeys{/quantikz/gates/.cd,#1}%
	\pgfkeysgetvalue{/quantikz/gates/wires}{\quantwires}%
	\pgfkeysgetvalue{/quantikz/gates/row}{\row}%
	\pgfkeysgetvalue{/quantikz/gates/col}{\col}%
	\pgfkeysgetvalue{/quantikz/gates/steps}{\steps}%
	\edef\fit{(\tikzcdmatrixname-col\col.west |- \tikzcdmatrixname-row\row.north)(\tikzcdmatrixname-col\the\numexpr\col+\steps-1\relax.east |- \tikzcdmatrixname-row\the\numexpr\row+\quantwires-1\relax.south)}%
	\ifthenelse{\background=1}{%
		\begin{pgfonlayer}{background}\node (ggroup-\row-\col) [fit=\fit,ggroup,label={[group label,#3]:#4},#2] {};\end{pgfonlayer}
	}{%
		\node (ggroup-\row-\col) [fit=\fit,ggroup,label={[group label,#3]:#4},#2] {};
	}
}

\newcommand{\DivideRowsCols}{
	\foreach \n in {1,...,\the\pgfmatrixcurrentrow} {
	\xdef\LoopRow{}
		\foreach \m in {1,...,\the\pgfmatrixcurrentcolumn}{
			\ifnodedefined{\tikzcdmatrixname-\n-\m}{
				\xdef\LoopRow{\LoopRow(\tikzcdmatrixname-\n-\m)}
			}{}
			\ifnodedefined{group\tikzcdmatrixname-\n-\m}{
				\xdef\LoopRow{\LoopRow(group\tikzcdmatrixname-\n-\m)}
			}{}
	}
	\node (\tikzcdmatrixname-row\n) [fit=\LoopRow] {};
	}
	\foreach \n in {1,...,\the\pgfmatrixcurrentcolumn} {
	\xdef\LoopCol{}
		\foreach \m in {1,...,\the\pgfmatrixcurrentrow}{
			\ifnodedefined{\tikzcdmatrixname-\m-\n}{
				\xdef\LoopCol{\LoopCol(\tikzcdmatrixname-\m-\n)}
			}{}
			\ifnodedefined{group\tikzcdmatrixname-\m-\n}{
				\xdef\LoopCol{\LoopCol(group\tikzcdmatrixname-\m-\n)}
			}{}
	}
	\node (\tikzcdmatrixname-col\n) [fit=\LoopCol] {};
	}
}

\providecommand{\setmiddle}[1]{%
\IfInteger{#1}{
\pgfmathtruncatemacro\wholepart{floor(#1)}
\edef\temp{\noexpand\tikzset{%
/tikz/baseline={([yshift=-\MathAxis]\noexpand\tikzcdmatrixname-\wholepart-1.center)}
}}
\temp
}{%
\pgfmathtruncatemacro\wholepart{floor(#1)}
\pgfmathtruncatemacro\neighbour{floor(#1)+1}
\pgfmathsetmacro\fractionalpart{#1-floor(#1)}
\edef\temp{
\noexpand\tikzset{%
/tikz/baseline={([yshift=-\MathAxis]$(\noexpand\tikzcdmatrixname-\wholepart-1.center)!\fractionalpart!(\noexpand\tikzcdmatrixname-\neighbour-1.center)$)}
}}
\temp
}
}

\tikzcdset{%
	slice all/.code={\gdef\toslice@qtkz{1}},
	remove end slices/.initial=0,
	slice titles/.initial={\col},
	slice style/.initial={},
	slice label style/.initial={},
	thin lines/.code={\resetstyles},
	transparent/.code={\maketransparent},
	vertical slice labels/.code={\def\vert@qtkz{1}},
	align equals at/.code={\setmiddle{#1}},
  wire types/.code={\importwiretypes{#1}},
  classical gap/.initial=0.03cm, 
}
\pgfkeys{/quantikz/gates/.cd,%
	.unknown/.style={%
		/quantikz/gates/wires=\pgfkeyscurrentname
	},%
	wires/.initial=1,%
	style/.initial={},
	label style/.initial={},
	braces/.initial={},
	background/.code={\def\background{1}},
  alternate/.code={\PackageWarning{quantikz}{Use of alternate is deprecated.}},
	row/.initial=1,
	col/.initial=1,
	steps/.initial=1,
	Strike Width/.initial=0.08cm,
	Strike Height/.initial=0.12cm,
	swap/.code={\def\toswap{1}},
	disable auto height/.code={\def\DisableMinSize{1}},
  nwires/.code={\PackageWarning{quantikz}{Use of nwires is deprecated. Set wire types globally instead.}},
  cwires/.code={\PackageWarning{quantikz}{Use of cwires is deprecated. Set wire types globally instead.}},
	brackets/.is choice,
	brackets/.initial=both,
  priority label/.initial={},
  ps/.initial={},
  angle/.initial=-45,
  vertical wire/.initial=q,
  wire style/.initial={},
  open/.code={\tikzset{filling}},
  partial swap/.initial={},
  partial position/.initial={0.5},
}
\pgfkeys{/quantikz/gates/brackets/.cd,
	none/.code={\def\leftbrace{0}\def\rightbrace{0}},
	left/.code={\def\leftbrace{1}\def\rightbrace{0}},
	right/.code={\def\leftbrace{0}\def\rightbrace{1}},
	both/.code={\def\leftbrace{1}\def\rightbrace{1}}
}

\providecommand{\ket}[1]{\ensuremath{\left|#1\right\rangle}}

\providecommand{\braket}[2]{\ensuremath{\left\langle#1\middle|#2\right\rangle}}

\newcommand{\vqwexplicit}[2]{
	\arrow[from=#1,to=#2,arrows] {}
}

\tikzcdset{%
	row sep/normal=0.5cm,
	column sep/normal=0.5cm,
	thick,
	nodes in empty cells,
	every cell/.style={
        anchor=center,minimum size=0pt,inner sep=0pt,outer sep=0pt,thick,
        minimum height=\ifcsundef{cell@height@\the\pgfmatrixcurrentrow-\the\pgfmatrixcurrentcolumn}{0}{\csname cell@height@\the\pgfmatrixcurrentrow-\the\pgfmatrixcurrentcolumn\endcsname},
        minimum width=\ifcsundef{cell@width@\the\pgfmatrixcurrentrow-\the\pgfmatrixcurrentcolumn}{0}{\csname cell@width@\the\pgfmatrixcurrentrow-\the\pgfmatrixcurrentcolumn\endcsname},
        execute at end cell={\wire{a}
        \csgundef{cell@width@\the\pgfmatrixcurrentrow-\the\pgfmatrixcurrentcolumn}
      \csgundef{cell@height@\the\pgfmatrixcurrentrow-\the\pgfmatrixcurrentcolumn}
      \csgundef{wire@type@override@\the\pgfmatrixcurrentrow-\the\pgfmatrixcurrentcolumn}}
    },
  arrows/.style={dash,thick,line cap=round},
  1-row diagram/.style={/tikz/baseline={([yshift=-\MathAxis]\tikzcdmatrixname-1-1.center)}},
  grade/.style={description,circle,draw,fill=white,inner sep=0pt, outer sep=0pt,font=\tiny}
}
\tikzset{
	thickness/.style={thick},
  filling/.style={fill=\pgfkeysvalueof{/tikz/commutative diagrams/background color}},
  operator/.style={draw,filling, inner sep=2pt,thickness,align=center},
  ggroup/.style={draw,minimum size=1.5em,thickness,align=center,inner sep=4pt},
  leftinternal/.style={anchor=mid west,font=\scriptsize,inner sep=4pt,align=center},
  rightinternal/.style={anchor=mid east,font=\scriptsize,inner sep=4pt,align=center},
  wave/.style={inner sep=-3pt,tape,filling,apply={draw=black} except on segments {5,6,1,2,9}},
  phase bundle/.style={fill,shape=rectangle,rounded corners=1.5pt,minimum width=4pt,minimum height=10pt},
  internal/.style={thickness},
  line/.style={path picture={ 
		\draw[internal](path picture bounding box.west) -- (path picture bounding box.east);
	}},
  dd/.style={decoration={brace},decorate,thickness},
  dm/.style={decoration={brace,mirror},decorate,thickness},
  slice/.style={thickness,red,dash pattern=on 5pt off 3pt,align=center},
 	my labelcw/.style={yshift=0.04cm,above,align=center},
 	gg label/.style={label position=center,align=center},
 	group label/.style={label position=above,yshift=0.2cm,anchor=mid}
}

\def\resetstyles{
\tikzcdset{thin,every cell/.append style={thin},arrows/.append style={thin}
    }
\tikzset{
	thickness/.style={thin},
	meter/.append style={thin},
	phase/.append style={minimum size=3pt},
}
}

\def\maketransparent{
\tikzset{
  filling/.append style={fill opacity=0,text opacity=1},
}
}

\makeatother
\usetikzlibrary{shapes}
\usetikzlibrary{arrows}
\makeatletter
\DeclareRobustCommand
  \myvdots{\vbox{\baselineskip4\p@ \lineskiplimit\z@
    \hbox{.}\hbox{.}\hbox{.}}}
\makeatother

\newcommand{\twoqdepth}[1]{\ensuremath{\texttt{depth}_{2q}}}

\usepackage{xcolor}

\colorlet{rev@stale}{red!75!black}
\colorlet{rev@toreview}{orange!85!black}
\colorlet{rev@reviewed}{green!50!black}
\colorlet{rev@plain}{black}
\colorlet{rev@update}{blue!80!black}

\ExplSyntaxOn
\seq_new:N \g__rev_stack_seq
\bool_new:N \g__rev_show_bool
\bool_gset_true:N \g__rev_show_bool
\msg_new:nnn { revstatus } { unknown } { Unknown~review~status~'#1'. }
\msg_new:nnn { revstatus } { underflow } { \token_to_str:N \revpop \ without~matching~\token_to_str:N \revpush. }

\cs_new_protected:Npn \__rev_apply:n #1
  { \bool_if:NTF \g__rev_show_bool { \color { rev@#1 } } { \color { black } } }
\cs_generate_variant:Nn \__rev_apply:n { V }

\NewDocumentCommand \revshow { } { \bool_gset_true:N \g__rev_show_bool }
\NewDocumentCommand \revhide { } { \bool_gset_false:N \g__rev_show_bool }

\NewDocumentCommand \revpush { m }
  {
    \clist_if_in:nnF { stale, toreview, reviewed, plain, update } {#1}
      { \msg_error:nnn { revstatus } { unknown } {#1} }
    \seq_gpush:Nn \g__rev_stack_seq {#1}
    \__rev_apply:n {#1}
  }

\NewDocumentCommand \revpop { }
  {
    \seq_gpop:NNF \g__rev_stack_seq \l_tmpa_tl
      { \msg_error:nn { revstatus } { underflow } }
    \seq_get:NNTF \g__rev_stack_seq \l_tmpa_tl
      { \__rev_apply:V \l_tmpa_tl }
      { \__rev_apply:n { plain } }
  }
\ExplSyntaxOff

\NewDocumentCommand\upd{+m}{{\revpush{update}#1\revpop}}

\NewDocumentEnvironment{staleblock}{}{\revpush{stale}}{\revpop}
\NewDocumentEnvironment{toreviewblock}{}{\revpush{toreview}}{\revpop}
\NewDocumentEnvironment{reviewedblock}{}{\revpush{reviewed}}{\revpop}
\NewDocumentEnvironment{plainblock}{}{\revpush{plain}}{\revpop}
\NewDocumentEnvironment{updblock}{}{\revpush{update}}{\revpop}

\ExplSyntaxOn
\NewDocumentCommand \revlegend { }
  {
    \bool_if:NT \g__rev_show_bool
      {
        \textcolor{rev@stale}{\textbf{stale}} \quad
        \textcolor{rev@toreview}{\textbf{to~review}} \quad
        \textcolor{rev@reviewed}{\textbf{reviewed}} \quad
        \textbf{plain}
      }
  }
\ExplSyntaxOff

\newacronym{FTQC}{FTQC}{fault-tolerant quantum computing}
\newacronym{QPU}{QPU}{quantum processing unit}
\newacronym{CPU}{CPU}{central processing unit}
\newacronym{GPU}{GPU}{graphics processing unit}
\newacronym{FPGA}{FPGA}{field programmable gate array}
\newacronym{RFSoC}{RFSoC}{radio frequency system-on-chip}
\newacronym{QEC}{QEC}{quantum error correction}
\newacronym{QEM}{QEM}{quantum error mitigation}
\newacronym{QFT}{QFT}{quantum Fourier transform}
\newacronym{HLS}{HLS}{high-level synthesis}
\newacronym{MWPM}{MWPM}{minimum-weight perfect matching}
\newacronym{LUT}{LUT}{look-up table}
\newacronym{LER}{LER}{logical error rate}
\newacronym{KPI}{KPI}{key performance indicator}
\newacronym{UF}{UF}{union find}
\newacronym{PU}{PU}{processing unit}
\newacronym{CC}{CC}{clock cycle}
\newacronym{HBM}{HBM}{high-bandwidth memory}
\newacronym{HACC}{HACC}{Heterogeneous Accelerated Compute Cluster}
\newacronym{FF}{FF}{flip flop}
\newacronym{BA}{BA}{blossom algorithm}
\newacronym{SBA}{SBA}{sparse blossom algorithm}
\newacronym{PL}{PL}{programmable logic}
\newacronym{CLB}{CLB}{configurable logic block}
\newacronym{BRAM}{BRAM}{block RAM}
\newacronym{REG}{REG}{CLB register}
\newacronym{EE}{EE}{energy efficiency}
\newacronym{VBMP}{VBMP}{vector Boolean matching problem}
\newacronym{SoA}{SoA}{state of the art}
\newacronym{ISA}{ISA}{instruction set architecture}
\newacronym{API}{API}{application programming interface}
\newacronym{ML}{ML}{machine learning}
\newacronym{QML}{QML}{quantum machine learning}
\newacronym{DEM}{DEM}{detector error model}
\newacronym{QLDPC}{QLDPC}{quantum low-density parity-check}
\newacronym{SE}{SE}{syndrome extraction}
\newacronym{CNN}{CNN}{convolutional neural network}
\newacronym{QCS}{QCS}{quantum control system}
\newacronym{BP}{BP}{belief propagation}
\newacronym{EDEM}{EDEM}{extended DEM}
\newacronym{MCCD}{MCCD}{Multi-Core Circuit Decoder}
\newacronym{MoE}{MoE}{mixture-of-experts}
\newacronym{ASIC}{ASIC}{application-specific integrated circuit}
\newacronym{GNN}{GNN}{graph neural network}
\newacronym{SFQ}{SFQ}{single-flux quantum}
\newacronym{ConvGRU}{ConvGRU}{convolutional gated recurrent unit}

\revhide

\begin{document}


\title[Real-Time Dynamic Decoding for Fast Transversal Architectures]{Real-Time Dynamic Decoding\texorpdfstring{\\}{ }for Fast Transversal Architectures}

\author{Marco~Venere$^{1,2,*}$, M.~Subhi~Abo~Rdan$^{3}$, Adrian~Liu$^{4}$, Andi~Gu$^{5}$,\\
  Juan~Pablo~Bonilla~Ataides$^{5}$, Ipek~Eryilmaz$^{5}$, Marco~D.~Santambrogio$^{1}$, Soonwon~Choi$^{2}$,\\
  Mikhail~Lukin$^{5}$, Susanne~F.~Yelin$^{5}$, Jason~Cong$^{4,*}$, Hengyun~Zhou$^{3,*}$}
\affiliation{%
  \institution{\normalsize\itshape\rule{0pt}{2.6ex}%
    $^{1}$Department of Electronics, Information and Bioengineering, Politecnico di Milano, Milan 20133, Italy\\
    $^{2}$Center for Theoretical Physics---a Leinweber Institute, Massachusetts Institute of Technology, Cambridge, MA 02139, USA\\
    $^{3}$Department of Electrical Engineering and Computer Science, Massachusetts Institute of Technology, Cambridge, MA 02139, USA\\
    $^{4}$Departments of Computer Science and Electrical and Computer Engineering, University of California, Los Angeles, CA 90095, USA\\
    $^{5}$Department of Physics, Harvard University, Cambridge, MA 02138, USA}
  \country{}}
\renewcommand{\shortauthors}{Venere et al.}

\begin{abstract}
Large-scale fault-tolerant quantum computing relies on quantum error correction, which requires fast and accurate decoders to infer errors from syndrome measurements. Universal quantum circuits impose an additional requirement: decoded mid-circuit measurement outcomes determine subsequent logical operations, so the decoding problem itself must adapt in real time as the circuit executes. \upd{While literature mostly focused on memory experiments and fixed circuits, whose sequence of instructions is static and known in advance, decoding dynamic circuits in real time introduces novel challenges.}
Here, we develop methods for this dynamic decoding problem, focusing on fast transversal architectures. These architectures require only a constant number of syndrome extraction rounds per logical gate, significantly improving the logical clock speed, but introduce correlations across logical qubits that make dynamic decoding more challenging.
To address these challenges, we first exploit the locality of the decoding problem to develop a detector error model (DEM) compiler that assembles precomputed components and updates them on the fly as measurement outcomes determine which gates are executed. This reuse of operation-specific components also guides the design of \upd{TRAQ (Transversal, Real-time, Adaptive Quantum decoder),} a mixture-of-experts neural decoder in which gate-specific experts are selected dynamically to follow the executed circuit. We implement \upd{TRAQ} on an FPGA, demonstrating real-time dynamic decoding of transversal surface code circuits, including feed-forward of decoded outcomes on chip, with a \si{\micro\second}-level latency. Our work paves the way for integrating real-time dynamic decoding into large-scale fault-tolerant quantum computation.

\end{abstract}

\maketitle
\hypersetup{pdfauthor={Marco Venere, M. Subhi Abo Rdan, Adrian Liu, Andi Gu, Juan Pablo Bonilla Ataides,
  Ipek Eryilmaz, Marco D. Santambrogio, Soonwon Choi, Mikhail Lukin, Susanne F. Yelin, Jason Cong, Hengyun Zhou}}
\begingroup
\renewcommand{\thefootnote}{$*$}%
\footnotetext{Corresponding authors: \href{mailto:marco.venere@polimi.it}{marco.venere@polimi.it},
  \href{mailto:cong@cs.ucla.edu}{cong@cs.ucla.edu}, \href{mailto:hyzhou@mit.edu}{hyzhou@mit.edu}.}%
\endgroup

\section{Introduction}

Quantum computers have the potential to solve problems beyond the reach of classical computation, with applications ranging from cryptography~\cite{shor1994algorithms} to quantum many-body physics~\cite{fauseweh2024quantum} and chemistry~\cite{bauer2020quantum}. Realizing these applications requires quantum error correction, which encodes logical information across many physical qubits to suppress errors~\cite{fowler2012surface}. In conventional fault-tolerant constructions, logical operations typically require a number of syndrome extraction rounds proportional to the code distance, limiting the speed of logical computation~\cite{horsman2012surface,zhou2025low}. Recent approaches based on transversal gates~\cite{zhou2025low} and fast surgery~\cite{cowtan2025fast} can reduce this time overhead, enabling faster logical operations. However, realizing these time gains also places stringent requirements on the classical decoder, which must often work over a larger volume of syndrome information and provide decoded measurement outcomes in time for subsequent operations~\cite{cain2025fast,zhou2025resource}.

These timing requirements are particularly important for logical operations that depend on decoded measurement outcomes. For example, implementing a non-Clifford gate through gate teleportation requires decoding a mid-circuit logical measurement to determine a subsequent feed-forward correction~\cite{zhou2025low,zhou2025resource}. The classical reaction time, including decoding and the control needed to implement feed-forward, can limit the speed of logical computation~\cite{zhou2025resource}. When logical operations are separated by a number of \gls{SE} rounds proportional to the code distance $d$, decoding can naturally be organized into reusable blocks with interfaces between them, as in the LEGO architecture~\cite{zhou2025low,wu2024lego}. Fast logical circuits often lack this temporal separation, so decoding must account for correlations across successive operations~\cite{zhou2025low,cain2025fast}. Feed-forward further makes the decoding problem dynamic, as it must adapt to the gates selected by earlier measurement outcomes. A circuit with $k$ binary feed-forward decisions can have up to $2^k$ possible realizations, making it impractical to precompute a separate error model for every realization in a long computation. Rebuilding the error model from scratch after each decision also incurs a cost that grows with the circuit history. Together, these challenges motivate decoding methods that efficiently incorporate correlations across logical operations while adapting to the circuit as it executes.

In this work, we develop and implement methods for real-time dynamic decoding in fast fault-tolerant architectures, focusing on transversal surface-code circuits. We first develop a compiler for fast updates to the \gls{DEM}, which describes how physical errors affect detectors and logical measurements~\cite{gidney2021stim,derks2024designing}. Building on the compositional approach of prior work~\cite{microsoft_qdkec,kliuchnikov2026composing}, we exploit the local structure of transversal gates to assemble the \gls{DEM} from precomputed components as the circuit executes. The number of components and the work required per update are independent of circuit depth. This provides an efficient way to adapt algorithmic decoders to feed-forward circuits.

We next develop \upd{TRAQ (Transversal, Real-time, Adaptive Quantum decoder),} a physics-informed \gls{MoE} neural decoder that adapts to the executed circuit without an explicit error model at runtime. We carry the same locality principle over to the \gls{MoE} architecture, assigning a dedicated expert to each type of transversal gate and selecting the appropriate expert as the circuit executes. To capture gate-induced correlations, we augment the network inputs using fixed maps derived from the detector definitions of each gate.

Finally, we develop a \gls{FPGA} accelerator \upd{for TRAQ, enabling} real-time dynamic neural decoding with transversal circuits. Prior hardware implementations of neural decoders with real-time feedback have been limited to a single logical qubit without transversal gates~\cite{yang2026realtimesurfacecodeerrorcorrection}. The decoder processes syndrome measurements as they arrive and maintains a recurrent state for each logical patch, with a fixed amount of computation per round independent of circuit depth. Its convolutional operations are parallelized on the FPGA, enabling conditioned gates to be resolved on chip \upd{with a measured reaction time of \qty{0.84}{\micro\second} at $d=3$}.

The main contributions of our work are the following:

\begin{itemize}
    \item \textbf{Fast, dynamic \gls{DEM} updates for transversal architectures.}
    We develop a compiler that updates the \gls{DEM} on the fly from $\mathcal{O}(1)$ components generated offline, whose number is independent of circuit depth. On random Hadamard/idle sequences on one logical qubit and on rotation synthesis on two logical qubits, each update is $1.5$--$3.0\times$ faster than our own incremental, feed-forward-capable version of Stim's error analyzer, and over three orders of magnitude faster than fully regenerating it with Stim after 500 steps.

    \item \textbf{\upd{TRAQ,} a physics-informed \gls{MoE} neural decoder for dynamic quantum circuits.}
    We design a decoder whose gate-specific experts combine space-time convolutions with a \gls{ConvGRU} that keeps a hidden state per logical patch, and introduce \emph{physics-informed channel augmentation} to capture the non-local correlations of swap-transversal $H$, fold-transversal $S$, and transversal $\mathit{CNOT}$ gates, including those across logical patches. On random logical programs with $H$, $S$ and $\mathit{CNOT}$ gates on four logical qubits, the decoder, which never sees a \gls{DEM}, fails up to $4\times$ less often than BP+OSD at $d=3$ and, with a wider model, up to $2.5\times$ less often at $d=5$. A memory--accuracy analysis then identifies the configuration that fits on chip.

    \item \textbf{An FPGA-based accelerator for low-latency dynamic neural decoding.}
    We implement \upd{TRAQ} in SystemVerilog, using low-precision integer arithmetic (6-bit activations and recurrent weights, 4-bit convolution and readout weights) and \glspl{LUT} for non-linear activation functions, and deploy it on an AMD RFSoC~4x2 for rotated surface codes with $d=3$ and $d=5$ across four logical patches. At $d=3$, each \gls{SE} round is decoded in less than \qty{1}{\micro\second}. Feed-forward between two logical qubits is resolved on chip, \upd{with a measured reaction time of \qty{0.84}{\micro\second} at $d=3$ and \qty{1.26}{\micro\second} at $d=5$}, and in closed loop the $d=3$ decoder fails $12$--$25\%$ less often than BP+OSD. \upd{Ported to an AMD Alveo V80, the same core sustains a round period of \qty{0.88}{\micro\second} at $d=3$, and, with untrained models beyond $d=3$, we characterize how its decoding time and hardware resources scale up to $d=15$.} To the best of our knowledge, this is the first hardware implementation of a neural decoder for logical circuits with transversal gates.
\end{itemize}

\begin{figure}
    \centering
    \begin{subfigure}{\linewidth}
        \centering
        \includegraphics[width=0.6\linewidth]{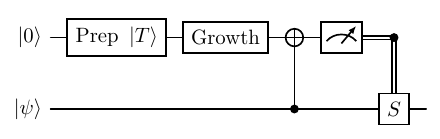}
        \caption{$T$ gate teleportation.}
        \label{fig:t-telep-circuit}
    \end{subfigure}
    \begin{subfigure}{\linewidth}
        \centering
        \includegraphics[width=0.65\linewidth]{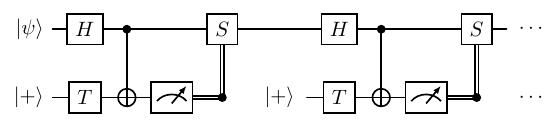}
        \caption{Rotation synthesis.}
        \label{fig:solovay-kitaev}
    \end{subfigure}
    \caption{Feed-forward circuits on surface-code patches. (a) A $T$ state is injected into a $d=3$ auxiliary patch, which is then grown to the final code distance and used to teleport the gate onto the target logical qubit $\ket{\psi}$; the decoded outcome of the mid-circuit measurement decides whether a logical $S$ correction is applied~\cite{zheng2026magic,fowler2018low}. (b) Synthesis of custom rotations through the Solovay-Kitaev theorem~\cite{dawson2005solovay}, as a chain of logical $H$ and $T$ gates on $\ket{\psi}$, using an auxiliary logical qubit.}
    \label{fig:ff-circuits}
\end{figure}

\section{Background}

\subsection{Quantum Error Correction}\label{sec:bg-qec}

Current quantum hardware often has physical error rates between $10^{-2}$ and $10^{-4}$~\cite{acharya2024quantum,bluvstein2024logical}, whereas useful computation requires logical error rates of the order of $10^{-10}$~\cite{gidney2025how,beverland2022assessing}. Quantum error correction (QEC) bridges this gap~\cite{nielsen2010quantum,shor1996fault,kitaev2003fault}: \gls{FTQC} encodes each logical qubit into a patch of physical data and parity qubits~\cite{gottesman2010introduction}, and performs operations on them fault-tolerantly~\cite{aliferis2005quantum}.

A code with parameters $[[n, k, d]]$ encodes $k$ logical qubits into $n$ physical qubits and corrects up to $\left\lfloor \frac{d-1}{2} \right\rfloor$ errors; below a code-dependent threshold, the logical error rate decreases exponentially with the distance $d$~\cite{aharonov1997fault,dennis2002topological,fowler2012surface}. The codespace of a stabilizer code is the joint $+1$ eigenspace of commuting Pauli operators, the stabilizers, which parity qubits measure repeatedly in \gls{SE} rounds: an error that anticommutes with a stabilizer flips its outcome~\cite{Gottesman1997stabilizer}. We consider the rotated surface code, with a $d \times d$ grid of data qubits and $d^2 - 1$ parity qubits per logical qubit~\cite{bombin2007optimal,horsman2012surface,tomita2014low}. A logical gate takes $\mathcal{O}(d)$ \gls{SE} rounds with lattice surgery and code deformation~\cite{horsman2012surface,bombin2009quantum}, but $\mathcal{O}(1)$ with transversal gates and correlated decoding~\cite{cain2024correlated,zhou2025low,cain2025fast}. We adopt the latter approach, which substantially reduces the time cost and space-time volume of the computation~\cite{zhou2025resource}.

Decoding uses the parity measurements to infer errors and correct the logical measurements of the circuit~\cite{dennis2002topological}. A \emph{detector} is a parity of measurement outcomes whose value is fixed in the absence of errors. A deviation from that value is a detection event. A \glsentryfull{DEM} specifies the detectors and logical observables flipped by each error mechanism, together with its probability~\cite{gidney2021stim,derks2024designing}. It can be represented as a hypergraph, with detectors as nodes and error mechanisms as hyperedges.

\subsection{Transversal Gates and their Error Propagation}\label{subsec:transversal}

A strictly transversal gate consists of independent physical gates, each acting on at most one qubit per code block, and is therefore inherently fault-tolerant~\cite{gottesman2010introduction}. We use the term in a broader sense, which includes swap- and fold-transversal gates: these also permute the qubits of a patch or couple pairs of qubits within it~\cite{breuckmann2024fold,chen2026transversal}. In all cases, a gate takes $\mathcal{O}(1)$ \gls{SE} rounds with correlated decoding~\cite{zhou2025low,cain2025fast}. A logical $H$ applies physical $H$ gates to all data qubits and rotates the patch, to account for the exchange of $X$ and $Z$ stabilizers; a logical $S$ folds the patch at half-\gls{SE}-cycle, with $S$ and $S^\dagger$ gates on its anti-diagonal and $CZ$ gates between pairs of reflected qubits~\cite{chen2026transversal}; a transversal $\mathit{CNOT}$ applies physical $\mathit{CNOT}$s between matching qubits of two patches~\cite{bluvstein2024logical}. Pauli gates are instead tracked classically through Pauli frames~\cite{knill2005quantum,riesebos2017pauli}, while non-Clifford resources are prepared through distillation~\cite{bravyi2005universal} or cultivation~\cite{gidney2024magic}.

As logical gates take place between \gls{SE} rounds, they change the detectors that enter the \gls{DEM}. A detector across a logical $H$ compares an $X$ ($Z$) stabilizer before the gate with the $Z$ ($X$) stabilizer at its rotated position after it. Across the fold-transversal $S$, which maps $X$ to $Y$, $Z$ detectors are unchanged, while each $X$ detector also includes the mirrored $Z$ stabilizer of the previous round~\cite{chen2026transversal}. Across a $\mathit{CNOT}$, $X$ errors propagate from control to target and $Z$ errors from target to control, leading to three-term definitions on the control's $X$ and the target's $Z$ detectors~\cite{cain2025fast}. As a consequence, a single fault across a gate can flip detectors of both bases and of both patches, so that the \gls{DEM} of a transversal circuit contains hyperedges that cannot, in general, be split into independent matching problems. Matching decoders must therefore rely on an approximate decomposition into graph-like edges, or consider a matchable subgraph~\cite{cain2025fast,serra2025decoding}, so we take belief propagation with ordered statistics decoding (BP+OSD) as our main algorithmic baseline~\cite{roffe2020decoding,panteleev2019degenerate}.

\subsection{The Dynamic Decoding Problem}\label{sec:bg-dynamic}

Gate teleportation of magic states introduces logical operations conditioned on earlier measurement outcomes. For example, in the $T$-gate teleportation circuit in \Cref{fig:t-telep-circuit}, the auxiliary logical qubit is measured, and its decoded outcome determines whether an $S$ correction is applied to the target qubit~\cite{zhou2025low,zhou2025resource}. Since this correction changes the detectors in subsequent rounds, the decoding problem depends on the measurement outcome. This dependence occurs repeatedly when implementing a sequence of $T$ gates, as illustrated by the rotation-synthesis circuit in \Cref{fig:solovay-kitaev}. We refer to decoding such circuits as \emph{dynamic decoding}.

In fast transversal circuits, a single error can propagate across several logical operations and between logical qubits. With only $\mathcal{O}(1)$ \gls{SE} rounds per operation, reliably interpreting a logical measurement requires accounting for these correlations using the syndrome information available up to that measurement~\cite{zhou2025low,cain2025fast}. This places demands on both decoding throughput and latency. The decoder must keep up with syndrome generation to avoid a growing backlog~\cite{terhal2015quantum}, and must return each logical measurement outcome in time for the operations conditioned on it. \upd{Following Gidney and Ekerå, the \emph{reaction time} is the time the classical control system takes to trigger a logical measurement, collect and error-correct its result, and decide which measurement basis, or more generally which operation, to apply next~\cite{gidney2021how,battistel2023real}.} Reducing the number of \gls{SE} rounds per logical operation therefore requires sufficiently fast classical decoding to realize the corresponding reduction in computation time.

For a fixed logical circuit, the \gls{DEM} can be computed before execution. In the presence of feed-forward, however, $k$ binary decisions can lead to as many as $2^k$ different circuits, making it impractical to precompute a separate \gls{DEM} for every possibility. Recomputing the full \gls{DEM} after each decision also becomes increasingly costly as the circuit grows. Precomputed components can be reused to construct the model for the executed circuit~\cite{microsoft_qdkec,kliuchnikov2026composing}, provided that correlations across their boundaries are correctly included. The challenge is thus to update the decoding problem efficiently as gates are selected during execution, while meeting the timing requirements of feed-forward.

\subsection{Algorithmic Decoding}

Algorithmic decoders use an explicit \gls{DEM}, in which each error mechanism with probability $p$ is assigned a weight $\log((1-p)/p)$, so that more likely errors have lower weights. They map detection events to the \gls{DEM} nodes, and aim to find the most likely combination of error mechanisms that is compatible with the given syndrome, so as to correct the logical measurements. Examples include Union-Find~\cite{delfosse2017almost}, \gls{MWPM}~\cite{edmonds1965paths,higgott2025sparse}, \gls{BP}~\cite{poulin2008on}, and its variants BP+OSD~\cite{panteleev2019degenerate,roffe2020decoding} and Relay BP~\cite{muller2025improved}.

As the number of \gls{SE} rounds increases, decoding the full circuit can exceed the available time and memory. Windowed and parallel decoders partition this computation into smaller tasks~\cite{skoric2023parallel,tan2023scalable,bombin2023modular}. For dynamic circuits, the DEM used by each task must account for the operations executed within its scope.

\subsection{ML Decoding}

\Gls{ML} decoders learn the mapping from syndrome measurements to logical corrections directly from data, capturing correlated errors and non-ideal hardware noise that are hard to encode in a \gls{DEM}~\cite{varbanov2023neural}. After early demonstrations on small codes~\cite{torlai2017neural,baireuther2018machine}, convolutional~\cite{meinerz2022scalable}, graph-based~\cite{lange2025data}, and transformer-based~\cite{bausch2024learning,senior2025scalable} decoders have outperformed matching on both simulated and experimental data. Among them, Cascade~\cite{gu2026scalable} is a translation-equivariant convolutional decoder, which processes detection events with $3 \times 3 \times 3$ kernels over the $(t, x, y)$ lattice of the surface code and pools them over the support of each logical observable; trained at a single physical error rate, it generalizes across orders of magnitude in logical error rate, with a single-shot latency of $\sim$\qty{40}{\micro\second} per round on a \gls{GPU}.

The decoders above, however, are designed for and evaluated on quantum memories, where the same \gls{SE} round repeats and the space-time structure of detection events is therefore fixed. In a logical circuit, each transversal gate changes how consecutive stabilizer measurements are compared and propagates errors across patches (\Cref{subsec:transversal}), so that the decoder must be aware of the executed gates. We discuss neural decoders for logical circuits in Section~\ref{sec:related}.

Finally, our decoder relies on two general neural building blocks, which are not part of the decoders above. A \gls{ConvGRU} is a recurrent unit whose gates are convolutions, so that it maintains a spatially structured hidden state over time. A \gls{MoE} model combines several specialized sub-networks, called experts, and selects or weights them depending on the input. MoEs have recently been applied to memory decoding~\cite{nguyen2026mixture}.

\section{Methodology}\label{sec:methods}

\subsection{Dynamic DEM Generation}
\label{sec:dem}

\begin{figure}
 \centering
 \includegraphics[width=0.92\linewidth]{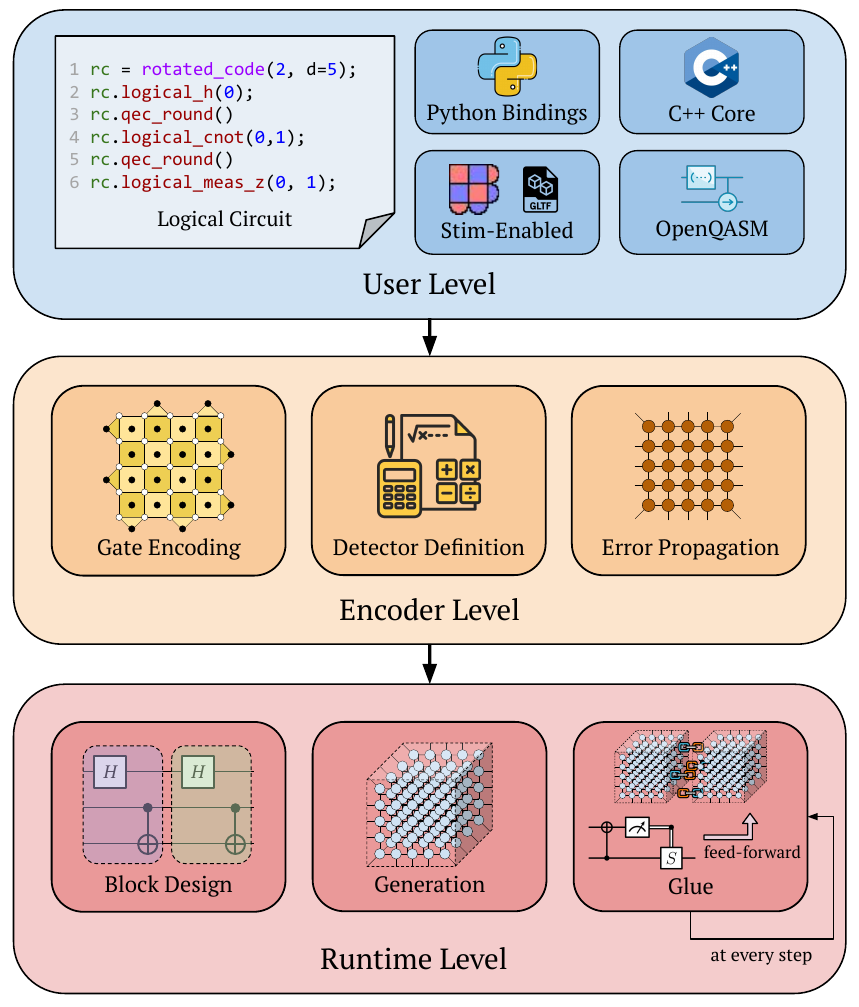}
 \caption{Architecture of our proposed real-time \gls{DEM} compiler. At the user level, we define the logical circuit with rotated surface codes, and provide related \gls{QEC} parameters. The compiler then encodes it and generates \gls{DEM} blocks. At runtime, DEM blocks are glued for feed-forward operations based on decoded measurement outcomes\upd{, at every step of the circuit}.}
 \label{ch7:fig:dem-compiler-architecture}
\end{figure}

Standard frameworks like Stim~\cite{gidney2021stim} build a \gls{DEM} by propagating Pauli sensitivities backward through a static circuit and merging the error mechanisms with identical symptoms. This procedure assumes that the entire circuit is known before decoding begins, which no longer holds under feed-forward. In rotation synthesis (\Cref{fig:solovay-kitaev}), for example, whether step $k$ applies an $S$ correction depends on the measurement outcome of step $k-1$, so the circuit and its DEM are revealed one step at a time during execution.

Neither online regeneration nor exhaustive offline pre-computation is viable in this setting. Rebuilding the full DEM with Stim after every decision takes time linear in the current circuit depth, and hence quadratic overall: on our distance-nine rotation-synthesis benchmark, a single regeneration at step 500 takes over half a minute. Pre-computing the DEM of every branch, in turn, grows exponentially with the number of steps. 

\paragraph{\textbf{Catalog-Based Real-Time Generation.}} To achieve real-time generation of \glspl{DEM} under mid-circuit measurements, we observe that a feed-forward program consists of a sequence of steps drawn from a small instruction set, allowing the local effect of each step to be computed once offline and replayed at runtime. In \Cref{fig:solovay-kitaev}, a step corresponds to a $T$ teleportation followed by either an $S$ correction or an idle round. Therefore, real-time generation can be performed using a catalog of $\mathcal{O}(1)$ \gls{DEM} blocks that remain independent of total circuit length. At runtime, based on actual measurement outcomes, our controller glues these precomputed blocks together to produce the final \gls{DEM} fed into the algorithmic decoder. 

To support this framework, we implement a layered compiler that translates logical circuits into rotated surface code executions and generates the corresponding \gls{DEM} blocks. As illustrated in \Cref{ch7:fig:dem-compiler-architecture}, our toolchain exposes a high-level API allowing users to define logical circuits and encode them as rotated surface patches. Logical gates are implemented transversally with automated detector generation, alongside support for $T$-state teleportation via patch growth. The toolchain has a C++ core with Python bindings, and integrates with OpenQASM, Stim and Crumble. While we focus here on DEM generation, the resulting object can also be further integrated with a dynamic algorithmic decoder.

\paragraph{\textbf{Differential Block Extraction.}} To generate the block of a conditioned gate $g$, we construct two auxiliary circuits: a canonical prefix $C_\text{ctx}$ representing the static structure, and the same prefix followed by $g$. The block is the multi-set difference between their fully merged models, $M_\text{before}$ and $M_\text{after}$: $R$ instructions to remove (appearing only in $M_\text{before}$), $A$ instructions to add (appearing only in $M_\text{after}$), and a trailing set of new detector declarations and coordinate shifts. Every detector target is indexed relative to $D_\text{before}$, the detector count of $M_\text{before}$, so that the block can be reused at any depth. Reuse also requires the live DEM to be indistinguishable from the canonical context at every step boundary, a property we enforce through careful boundary engineering.

At runtime, once the outcome of step $k-1$ is known, the controller selects the block for $g_k$ and glues it onto the live DEM: it shifts every relative target by the current number of detectors, deletes the $R$ removals through a hash index of active instructions, and appends the detector declarations and the $A$ additions. Gluing involves neither circuit simulation nor probability arithmetic, and its cost, $\Theta(R+A)$, does not depend on circuit depth. It is also exact. An error late in step $k-1$ may flip a detector of step $k$, and a mechanism of step $k$ may share its symptom set with an existing instruction, with which it must be merged. Since a block is the difference between two fully merged \glspl{DEM}, every such instruction appears among the removals with its old targets and probability, and among the additions with the updated ones, so the glued model contains exactly one instruction per symptom set, as Stim's does. The catalogs are small: rotation synthesis needs three blocks, one for the first step and one for each variant of the later steps, with an $S$ correction or with an idle round.

\paragraph{\textbf{Incremental Stim Error Analyzer.}}\label{sec:dem-incstim} As a stronger baseline than full regeneration, we also extend Stim's error analyzer to append circuit segments dynamically. Appending a segment never alters an existing detector, so an append only adds the error mechanisms of the new segment, and the symptoms of the new detectors to the old mechanisms in their backward light cone. We therefore run Stim's backward pass with only the new detectors and observables live, until resets and measurements absorb every live sensitivity, which for surface-code rounds happens about one round back. The analyzer saves the sensitivity sets of every noise location to update old mechanisms exactly, and recomputes with Stim's exact semantics the gauge detectors, which our rotation-synthesis circuits trigger at every step from $d=5$ upwards. Each append performs $U$ updates of merged instructions, one per Pauli component of each new noise location and two per component of each old location that the pass reaches. $U$ is bounded by the size of the step, so the cost is also independent of circuit depth.

\subsection{Neural Decoder Model}
\label{sec:method-model}

The dynamic DEM generation analysis shows that the decoding problem can be dynamically updated using a small number of building blocks that respect locality. We now adapt this philosophy to a neural decoder, in which we dynamically select local neural layers based on the logical measurement outcomes.

\begin{figure}[!tp]
  \centering
  \includegraphics[width=0.8\columnwidth]{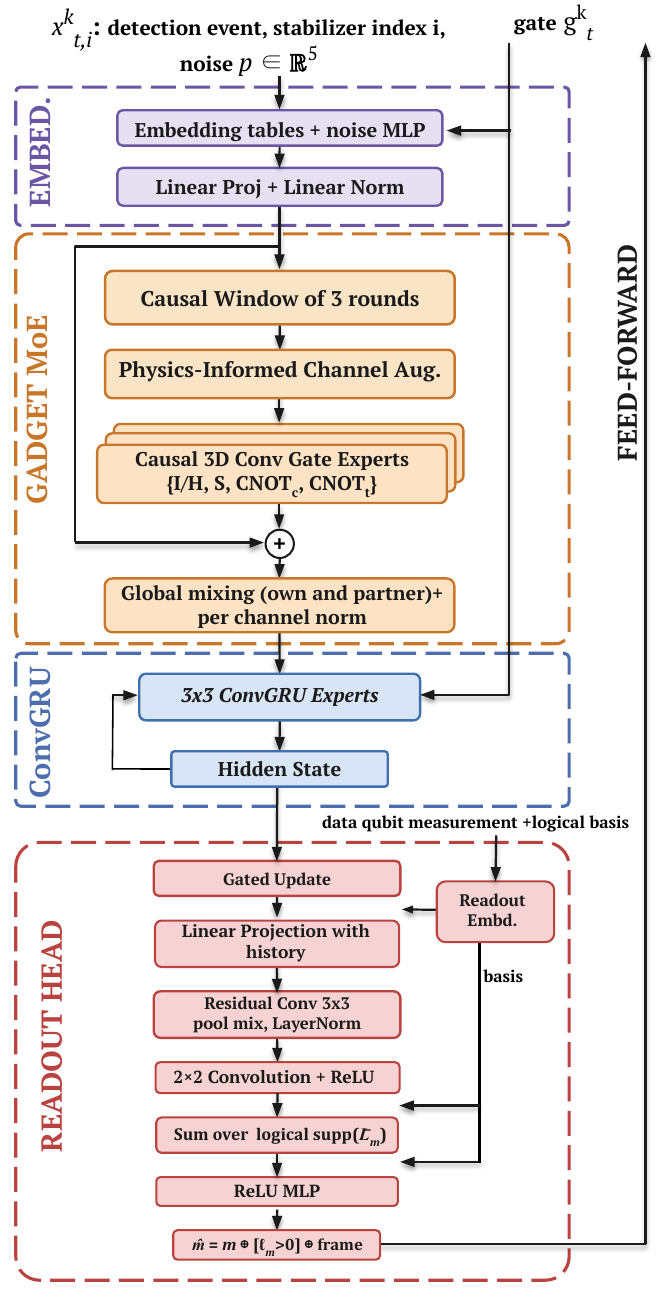}
  \caption{Architecture of the neural decoder for one patch $k$ in one round $t$. The weights of the encoder and of
    the ConvGRU are selected by the instruction of the round. At a measurement, the decoded outcome
    $\hat m = m \oplus [\ell_m > 0]$, with $m$ the raw parity, is fed forward to select later instructions.
    Auxiliary heads are used in training only.}
  \Description{Block diagram of the neural decoder for one patch and one round: input embedding, spatiotemporal encoder with physics-informed channel augmentation and gate-selected convolution experts, ConvGRU recurrent state with gate-selected experts, and the readout that produces the flip logit of a logical measurement, which is fed forward to select later instructions.}

  \label{fig:sw-model}
\end{figure}

We consider $K$ logical qubits, each encoded in a distance-$d$ rotated surface code patch. In every syndrome extraction
round $t$, patch $k$ executes one instruction
$g_t^{k} \in \{\mathit{I}, \mathit{H}, \mathit{S}, \mathit{CNOT}_{c}, \mathit{CNOT}_{t}, \mathit{R}, \mathit{M}\}$:
idle, swap-transversal Hadamard, fold-transversal phase gate, transversal $\mathit{CNOT}$ as control or target, reset, and logical
measurement. Since later instructions may be conditioned on earlier measurement outcomes, the decoder must be causal:
it processes the syndrome one round at a time and outputs, in the round of a logical measurement, the probability that
its outcome is flipped. We therefore adopt a recurrent \glsentryfull{MoE} architecture
(Fig.~\ref{fig:sw-model}), with convolutions informed by the structure of the logical gates. In the spirit of modular neural decoders for logical circuits~\cite{bonilla2025neural},
each patch keeps a hidden state, which is updated in every round by an encoder and a recurrent unit whose weights are
selected by the executed gate. A reset clears the state of the patch, and a measurement triggers the readout. The
model has two widths, $W_c$ for the encoder and $W$ for the recurrent state. The \emph{compact} model, which we
implement on the \gls{FPGA}, has $W_c = 8$, $W = 32$ and 339k parameters at both distances; the \emph{wide} model has
$W_c = 32$, $W = 48$, two stacked encoder blocks and 1.88M parameters, and is evaluated in software at $d = 5$.

\paragraph{\textbf{Input embedding.}}
In round $t$, each of the $d^2{-}1$ stabilizers of patch $k$ provides a detection event, or none if it has no
detector in that round. It is mapped to a feature vector in $\mathbb{R}^{W_c}$ that combines learned embeddings of the
detection event, of the stabilizer and of the instruction with an MLP of the noise rates of the circuit, which lets a
single model operate across noise strengths.

\paragraph{\textbf{Space-time encoder.}}
The embedded stabilizers are placed at their positions on a $(d{+}1)\times(d{+}1)$ grid, $\mathbf{X}_t^k$. Since the
detection events of one error can be spread over consecutive rounds, the encoder operates on a causal window of the
current and the two preceding rounds, concatenated along the channel dimension,
$\mathbf{Y}_t^k = [\mathbf{X}_t^k, \mathbf{X}_{t-1}^k, \mathbf{X}_{t-2}^k]$. A residual $3\times3$ convolution over
this window,
$\mathbf{U}_t^k = \mathbf{X}_t^k + \mathit{Conv}_{3\times3}^{\,\theta(g_t^k)}(\mathbf{Y}_t^k \,\Vert\, \mathbf{C}_t^k)$,
has a $3\times3\times3$ space-time receptive field; $\mathbf{C}_t^k$ holds the augmentation channels described
next. The weights $\theta(g_t^k)$ are drawn from four experts,
$\{\mathit{I/H}, \mathit{S}, \mathit{CNOT}_c, \mathit{CNOT}_t\}$. In contrast to conventional \gls{MoE}
models, the expert is selected deterministically by the executed instruction, so no gating network is learned. The
spatially averaged features of the previous round are added as global context, followed by a per-channel
normalization.

\paragraph{\textbf{Physics-informed channel augmentation.}}
The $3\times3$ convolution captures correlations among neighbouring stabilizers. Logical gates, however, correlate
stabilizers that are far apart on the grid or that belong to different patches. Since these correlations are
determined entirely by the code and the executed gate, we include the features of the correlated stabilizers directly
as additional input channels, through fixed, parameter-free maps derived from the detector definitions of the gate,
rather than enlarging the kernel or introducing global attention. A map that does not apply in a round contributes
zeros.
A \emph{transversal $\mathit{CNOT}$} propagates $X$ errors from control to target and $Z$ errors from target to control, so the $\mathit{CNOT}$
experts receive the windows of both patches, and the recurrent update also receives the hidden state of the partner.
The \emph{fold-transversal S} correlates $X$ and $Z$ stabilizers at mirrored positions across the fold axis: a map
$\pi_{\mathit{F1}}$ gives every stabilizer the features of its mirror image, in the $S$ round and in the following one,
while the window still contains rounds measured before the gate, and a map $\pi_{\mathit{F2}}$ gives every $Z$
stabilizer those of the $X$ stabilizer that the gate pairs it with, in the $S$ round only. When a $\mathit{CNOT}$ immediately follows
an S on the same patch, a third map $\pi_{\mathit{F3}}$ supplies the mirrored window of the partner. A
\emph{swap-transversal H} exchanges $X$ and $Z$ stabilizers and rotates the patch by $90^\circ$; rather than adding
channels, we apply this permutation to the rounds of the window measured before the $H$ and to the hidden state, so
that all features remain aligned with the physical stabilizers. The $I$/$H$, $S$ and $\mathit{CNOT}$ experts thus have $6W_c$, $9W_c$
and $12W_c$ input channels.

\paragraph{\textbf{Recurrent state.}}
Each patch maintains a hidden state $\mathbf{h}_t^k \in \mathbb{R}^{(d+1)\times(d+1)\times W}$, updated by a
\gls{ConvGRU} with $3\times3$ kernels from the encoder output, its previous state, the state of the partner in $\mathit{CNOT}$
rounds, and its own state permuted by $\pi_{\mathit{F1}}$ in an $S$ round and the round after it. The weights of the
unit are drawn from three experts, $\{\mathit{I/H}, \mathit{S}, \mathit{CNOT}\}$.

\paragraph{\textbf{Readout and loss.}}
When patch $k$ is measured, the final syndrome obtained from the data-qubit measurement is embedded like the input
and merged into the state, and a residual convolutional layer followed by a $2\times2$ convolution maps the
stabilizer grid onto the $d\times d$ data qubits, with features $\mathbf{v}_{q} \in \mathbb{R}^{W}$ for data qubit
$q$. The logit of a logical measurement $m$ is
$\ell_m = \mathit{MLP}([\,\sum_{q \in \mathcal{L}_m} \mathbf{v}_{q},\ \mathbf{b}_m])$, where $\mathcal{L}_m$ is the
support of the measured logical operator, i.e., the $d$ data qubits on the central line of the patch, and
$\mathbf{b}_m$ encodes the measurement basis; $p_m = \sigma(\ell_m)$ is the predicted probability that $m$ was
flipped. A logical observable $O$ is the parity of a set of measurements, so its predicted flip probability is
$p_O = \tfrac{1}{2}\bigl(1 - \prod_{m \in O}(1 - 2p_m)\bigr)$. The model is trained with the binary cross-entropy
between $p_O$ and the true flip of the observable, together with two auxiliary losses that predict the Pauli frame
and the syndrome from the hidden state; training is described in Section~\ref{sec:setup}.

\subsection{FPGA-based Accelerator}
\label{sec:method-fpga}

\begin{figure}[t]
  \centering
  \includegraphics[width=\columnwidth]{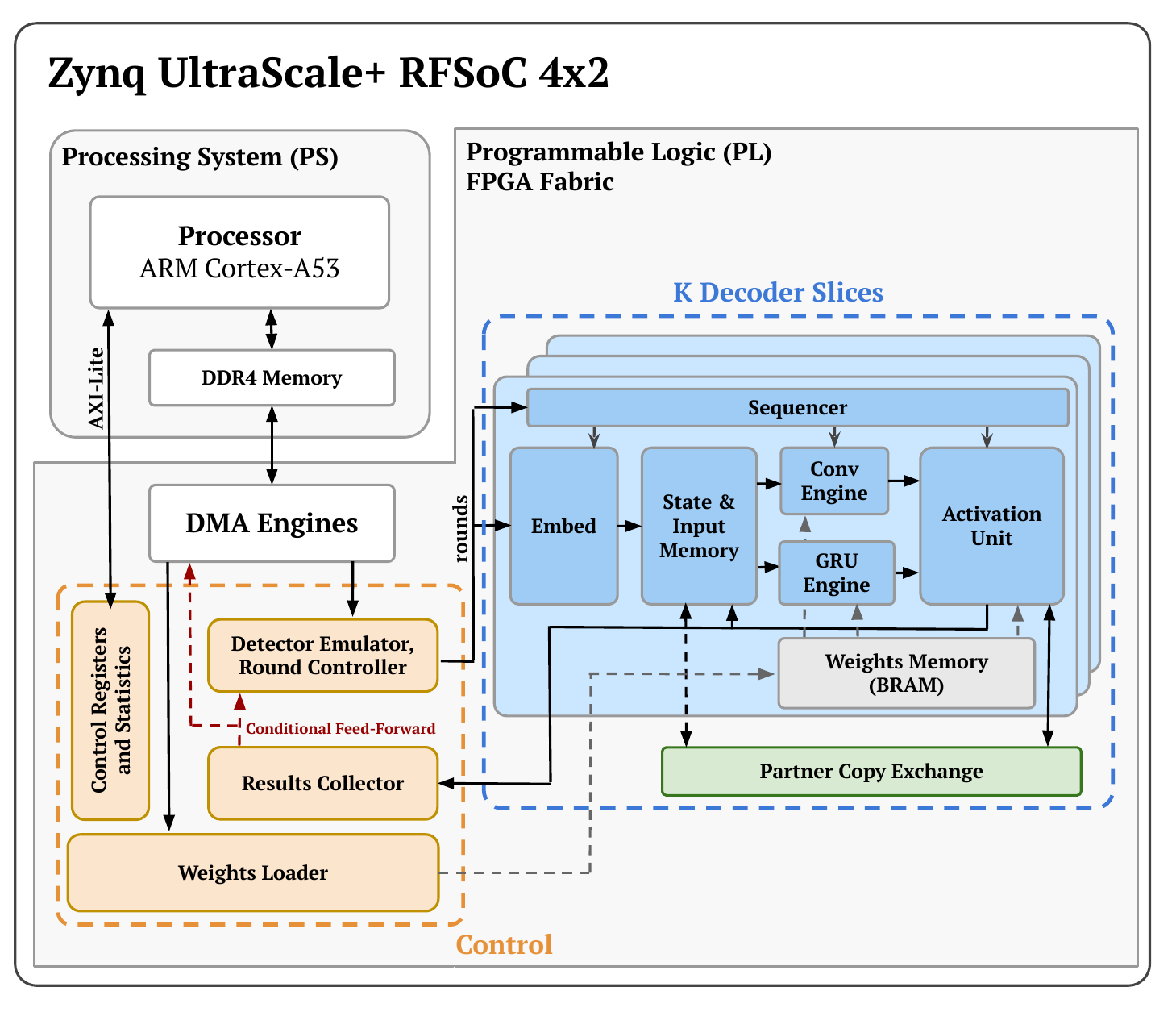}
  \caption{FPGA decoder on the RFSoC~4x2. The DMA engines stream the weights to on-chip memory once, then, every
  round, a detector beat and a control word per logical patch. Each of the $K$ slices decodes one patch, exchanging
  states with its $\mathit{CNOT}$ partner. The result collector returns decoded records and feeds each decoded
  outcome back to the round controller, which resolves conditional gates on chip.}
  \label{fig:hw-arch}
\end{figure}

\begin{figure*}[t]
  \centering
  \includegraphics[width=\textwidth]{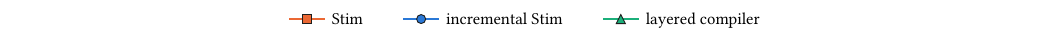}\\[2pt]
  \begin{subfigure}[t]{0.49\textwidth}
    \centering
    \includegraphics[width=0.9\linewidth]{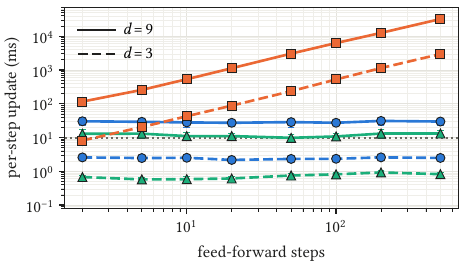}
    \caption{Rotation synthesis}
    \label{fig:dem-update-length}
  \end{subfigure}\hfill
  \begin{subfigure}[t]{0.49\textwidth}
    \centering
    \includegraphics[width=0.9\linewidth]{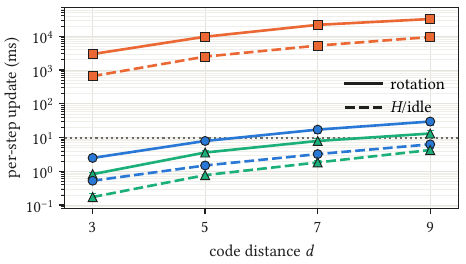}
    \caption{At step 500}
    \label{fig:dem-update-distance}
  \end{subfigure}
  \caption{Per-step DEM update time (a) versus steps for rotation synthesis at
  $d=3$ and 9, and (b) versus $d$ at step 500. In both panels the dotted line
  marks \SI{10}{\milli\second}, the upper end of the 1--\SI{10}{\milli\second}
  neutral-atom reaction-time budget.}
  \label{fig:dem-update}
\end{figure*}

Bypassing the need for a \gls{DEM}, our neural decoder relies on feed-forward decisions solely to select the appropriate expert for the next round of a conditioned patch. This makes a fully on-chip accelerator feasible, in which control decisions never leave the programmable logic. As shown in \Cref{fig:hw-arch}, in our implementation on the AMD RFSoC~4x2, the processing system (PS) prepares inputs and reads results, while the programmable logic (PL) embeds a control unit that streams rounds, records outputs, and resolves conditional gates on the fly, driving $K$ decoder slices, one per logical qubit.

\paragraph{\textbf{On-Chip Weight Storage and Data Streaming.}} To avoid off-chip memory accesses, a weight loader writes all expert parameters into on-chip block RAM before execution, so retrained models of the same architecture need no new bitstream. In each round, DMA engines stream two 64-bit words per patch: a detector beat encoding the detection events across its $d^2-1$ stabilizers, and a control word carrying the instruction $g_t^k$, its $\mathit{CNOT}$ partner, the target measurement basis, and conditional flags. A detector emulator replays recorded syndromes in place of the quantum processor.

A decoder slice executes the model of \Cref{fig:sw-model} for one logical patch. Its sequencer runs a fixed program per logical instruction ($I$, $H$, $S$, the round after $S$, $\mathit{CNOT}$, reset, measurement). The embedding unit writes the incoming beat into the slice's local memory, which also holds the window of earlier rounds, the hidden state and, in a $\mathit{CNOT}$ round, the partner's previous state. The encoder and ConvGRU are implemented using separate convolution engines, followed by an activation unit that performs lookup-table-based nonlinearities and normalization before writing the updated recurrent state back to memory.

\paragraph{\textbf{Parallel Compute and Multiplier Sharing.}} For each stabilizer, a $3\times3$ convolution accumulates contributions from its nine neighboring sites, each computed by multiplying the site's input features by a position-specific weight matrix. Both engines process input channels in groups of eight. In each cycle, a processing lane multiplies eight input channels from one neighboring site by their corresponding weights, accumulating the results across all output channels in parallel. Multiple lanes operate on different stabilizers simultaneously, exploiting parallelism across both output channels and stabilizer sites. Furthermore, gate-dependent parts of the model need no extra datapath: selecting an expert selects a weight region, while routing permutations ($\pi_{\mathit{F1}}$, $\pi_{\mathit{F2}}$, $\pi_{\mathit{F3}}$ and $H$) only change which stabilizer each lane reads, so every instruction runs on the same multipliers. Terms independent of incoming syndromes are precomputed between rounds, keeping only the syndrome-dependent part on the critical path.

Slices exchange data only for transversal $\mathit{CNOT}$s. When a slice commits its state, the partner copy exchange writes it into the partner's memory, and a patch reads its partner's state of the previous round only. All $K$ slices therefore decode the same round independently and in parallel.

\paragraph{\textbf{Feed-Forward Control.}} During measurement rounds, inactive patches compute readouts on the existing convolution engines instead of performing state updates. A result collector transforms logit $\ell_m$ into decoded flips, combines them into observables, and outputs measurement records via DMA while forwarding the decoded outcome $\hat{m} = m \oplus [\ell_m > 0]$ straight to the round controller. Conditional control words specify target measurements and alternative gates, allowing the controller to resolve branches and stall conditioned rounds until $\hat{m}$ is ready, with no processor in the loop. On-chip counters\upd{, read by the processor over AXI-Lite, measure round and readout latencies, from which the reaction time follows.}

\section{Experimental Analysis and Results}\label{ch7:sec:exp-res}

\subsection{Experimental Setup and Baselines}
\label{sec:setup}

\emph{\textbf{Dynamic DEM Generation.}}
The circuits use rotated surface-code patches under uniform circuit-level depolarizing noise of strength $p$, and are
built with Stim~1.16.0~\cite{gidney2021stim}. The \gls{DEM} compiler is written in C++ (GCC~11.4, \texttt{-O3}). We compare it with
regenerating the full DEM with Stim after every step and with incremental Stim
(Section~\ref{sec:dem-incstim}), on one core of an Intel Xeon Gold 6234 server. We report means of 30 runs, with
error bars of one standard deviation, and check every output against Stim's DEM of the full circuit.

\emph{\textbf{Neural Decoder Model.}}
We train in PyTorch on a continuously generated stream of random logical programs of up to 64 rounds, which mix
memory, $H$/$S$ and $\mathit{CNOT}$ programs on $K \in \{2,4\}$ patches at $d=3$ and $K \in \{2,4,8\}$ at $d=5$. Syndromes are
sampled with Stim~\cite{gidney2021stim} under circuit-level noise with two-qubit error rate $p$, drawn
log-uniformly for every program from $[2\times10^{-4}, 6\times10^{-3}]$ (up to $10^{-2}$ for part of the $d=5$
programs), and all other error rates set to $p/10$. We optimize with Muon for the weight matrices and AdamW for the
remaining parameters.
Quantization-aware training at 8 bits starts after a floating-point warm-up, and the lower-precision configurations
are fine-tuned from the 8-bit model. Training takes 12.3 GPU-hours for the compact model at $d=3$, 43.6 at $d=5$ (warm-started from $d=3$) and 59.1 for the wide model, mostly on NVIDIA RTX PRO 6000
Blackwell GPUs.

We test on random sequences of logical $H$, fold-transversal $S$ and transversal $\mathit{CNOT}$ gates under the noise
model used in training, in four families: memory and $H$/$S$ programs on one logical qubit, and programs with at least one $\mathit{CNOT}$ on $K=2$ and $K=4$ logical qubits, which we call Clifford programs (4, 8 and 16 programs per length for memory, $H$/$S$ and Clifford programs). All decoders decode
the same stored shots, 2,000,000 per 10-round point and at least 50,000 per point at other lengths. The baselines, all given
the \gls{DEM} of the whole circuit, are BP+OSD~\cite{panteleev2019degenerate,roffe2020decoding} (\texttt{ldpc}~2.4.1, min-sum with scaling 0.625, OSD-CS order 10),
correlated matching with lomatching~0.3.0~\cite{serra2025decoding}, and exact most-likely-error decoding as a
MIP with Gurobi~13.0.2 (MLE)~\cite{cain2024correlated}. BP+OSD runs until 1,000 failures or the end of the shots, and MLE on the first 100,000 ($d=3$) or 10,000
($d=5$; 100,000 for $p\ge10^{-3}$) shots. A shot fails if any logical observable is wrong, and we compare each decoder with BP+OSD on the shots
both decoded, with an exact McNemar test~\cite{McNemar1947} at $p<0.05$. Accuracies are those of the
quantization-aware model; the \gls{FPGA} runs its integer version, which it reproduces exactly.

\begin{figure*}[t]
  \centering
  \includegraphics{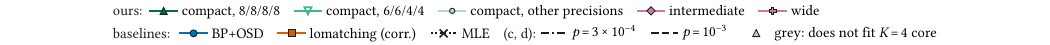}\\[1pt]
  \begin{subfigure}[t]{1.72in}
    \includegraphics{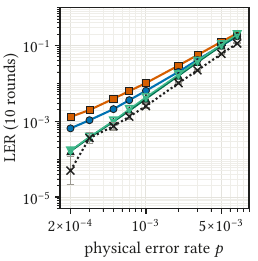}
    \caption{$d=3$}
    \label{fig:nn-ler-d3}
  \end{subfigure}\hfill
  \begin{subfigure}[t]{1.72in}
    \includegraphics{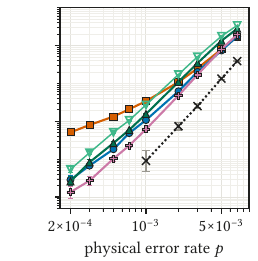}
    \caption{$d=5$}
    \label{fig:nn-ler-d5}
  \end{subfigure}\hfill
  \begin{subfigure}[t]{1.72in}
    \includegraphics{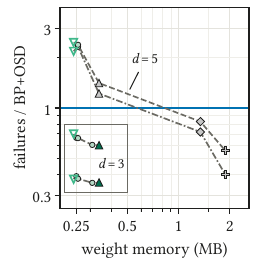}
    \caption{Precision and width}
    \label{fig:nn-memory}
  \end{subfigure}\hfill
  \begin{subfigure}[t]{1.72in}
    \includegraphics{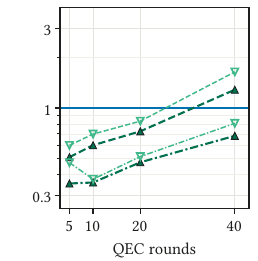}
    \caption{Circuit length, $d=3$}
    \label{fig:nn-rounds}
  \end{subfigure}
  \caption{Neural decoder on Clifford programs with $K=4$ logical qubits, all decoders on the same shots. (a, b)
  Logical error rate after 10 rounds, Wilson 95\% intervals, points with fewer than five failures omitted. (c)
  Relative failure rate $r$ (failures divided by those of BP+OSD) versus weight memory after 10 rounds. (d) $r$
  versus rounds at $d=3$. 8/8/8/8 and 6/6/4/4 are precision configurations of the compact model, whose curves overlap in (a); 6/6/4/4 is implemented on the FPGA.}
  \label{fig:nn}
\end{figure*}

\emph{\textbf{FPGA decoder.}}
The decoder is written in SystemVerilog, parameterized for the 6/6/4/4 configuration of the compact model
(Section~\ref{sec:res-nn}); a Python compiler generates its per-instruction programs and weight images. It is
verified cycle-accurately in Verilator against a bit-exact integer reference, implemented with Vivado~2025.1, and
deployed on an AMD RFSoC~4x2 board running PYNQ~4.0 with $K=4$ logical qubits, at \SI{360}{\mega\hertz} for $d=3$
and \SI{300}{\mega\hertz} for $d=5$ (\Cref{tab:fpga-board}). \upd{We use this board for the timing and accuracy evaluation; for the scalability evaluation to larger code distances, we port the same core to an AMD Alveo V80, which offers more multipliers and on-chip memory.} A scripted floorplan places each decoder slice in its own horizontal band, with two multiply-accumulates packed per DSP slice. On-chip cycle counters measure the latency from accepting a
round's syndromes to the decoded outcome of a measurement in that round, with rounds paced so that no queueing occurs.

Our evaluations target architectures with transversal gates, which are compatible with neutral atoms, trapped ions, and spin qubits. We consider circuit-level depolarizing noise, but we expect that this can be readily generalized to other noise channels such as atom loss, given the flexibility of neural decoders.

\subsection{Real-Time DEM Generation}
\label{sec:res-dem}

We evaluate the three methods on two feed-forward workloads with uniformly
random outcomes, under circuit-level depolarizing noise with $p=10^{-3}$ at
$d=3$, 5, 7 and 9. Rotation synthesis applies $HTHT\ldots$ to one logical
qubit, teleporting each $T$ from a second logical qubit, onto which it is injected at distance three and which is then grown to distance $d$, and
following it with an $S$ correction or an idle round depending on the outcome
(\Cref{fig:solovay-kitaev}); its DEM contains gauge detectors and is not
decomposed. The $H$/idle workload applies a random logical Hadamard or idle
operation per step, with two QEC rounds per step and graph-like decomposition.
We time the update after each step: for Stim, the conversion of the full
circuit into a DEM; for incremental Stim (Section~\ref{sec:dem-incstim}), the
\textit{append} of the new segment including parsing; for the layered compiler,
the glue alone.

\Cref{fig:dem-update-length} shows that regeneration with Stim grows linearly with
the number of steps, while both incremental methods stay flat from 2 to 500
steps. The speedup of the layered compiler over regeneration therefore keeps
widening with circuit depth, whereas its speedup over incremental Stim does not
depend on it. For rotation synthesis at step 500 (\Cref{fig:dem-update-distance}), an update takes
\SI{2.96}{\second} with Stim, \SI{2.49}{\milli\second} with incremental Stim and \SI{0.82}{\milli\second} with the
layered compiler at $d=3$, and \SI{32.3}{\second}, \SI{29.8}{\milli\second} and \SI{13.1}{\milli\second} at $d=9$: the layered compiler is $3600\times$ and $2455\times$ faster than regeneration, and $3.0\times$ and $2.3\times$ faster than incremental Stim. On the $H$/idle workload, its update takes from \SI{0.17}{\milli\second} at $d=3$ to
\SI{4.26}{\milli\second} at $d=9$. Across both workloads and all distances, the layered compiler is $2222\times$ to $3795\times$ faster than regeneration and $1.5\times$ to $3.0\times$ faster than incremental Stim, with the largest values at $d=3$ and the smallest
at $d=9$.

Both incremental methods do work proportional to the step, not to the circuit.
Incremental Stim derives the step's contribution at runtime and merges every
elementary mechanism into the DEM, which takes $U$ updates of merged
instructions per step, whereas a block stores the merged result, so that the
glue only removes $R$ instructions and adds $A$.
Incremental Stim, therefore, performs $U/(R+A)=3.2$ to $4.3$ times more operations
per step. This advantage in the number of operations is partly offset by their cost:
a glued instruction takes $1.2$ to $2.2$ times as long as an analyzer update,
since the glue builds a target list per instruction and maintains a hash index.
Combining the two effects yields the observed speedup of $1.5\times$ to
$3.0\times$ over incremental Stim.

\subsection{Neural Decoder Model}
\label{sec:res-nn}

\emph{\textbf{Accuracy against baselines.}}
Our neural decoder processes syndrome measurements sequentially, using a fixed window of recent rounds and a
recurrent state that carries information from earlier rounds. The algorithmic baselines instead decode using an
explicit \gls{DEM} and the syndrome history of the circuit. We therefore evaluate our neural decoders, trained on random programs, and examine whether they can achieve competitive logical error rates despite their recurrent structure. We consider a \emph{compact} model with 339k parameters, used at both distances,
and a \emph{wide} model with 1.88M parameters (convolution width 32, state 48, two blocks), used at $d=5$. Both have
8-bit weights and activations here. We measure accuracy with the relative failure rate $r$, that is, the failures
of a decoder divided by those of BP+OSD on the same shots: $r<1$ means more accurate than BP+OSD, and we call two
decoders equivalent when the test of Section~\ref{sec:setup} finds no significant difference. In short, the compact
model reaches $r=0.25$ at $d=3$ and the wide model $r=0.40$ at $d=5$, that is, 4 and 2.5 times fewer failures than
BP+OSD.

\Cref{fig:nn-ler-d3,fig:nn-ler-d5} show the logical error rate of Clifford programs on $K=4$ logical qubits after 10
rounds, for $p$ from $2\times10^{-4}$ to $7\times10^{-3}$. We use BP+OSD as
the reference baseline, since it handles the hyperedges of transversal circuits directly. Exact MLE decoding can further improve the logical error rates, at the cost of a longer runtime.

At $d=3$, the compact model recovers a large part of the performance, with $r=0.25$ to $0.60$ for $p\le10^{-3}$. The advantage is largest at low $p$, the expected operating regime for large-scale fault-tolerant systems, and narrows as $p$ grows: $r=0.89$ at $p=3\times10^{-3}$, and the two decoders are equivalent at $5\times10^{-3}$. The advantage persists across the other program families. On programs with only $H$ and fold-transversal $S$ gates on one logical qubit, $r=0.34$ to $0.93$
for $p\le3\times10^{-3}$, and on Clifford programs on $K=2$ logical qubits, $r=0.23$ to $0.86$; on memory, we observe comparable performance
$r=0.85$ to $0.99$.

At $d=5$, the margin grows (MLE has $r=0.09$ and $0.17$ at $p=10^{-3}$ and $3\times10^{-3}$), and the model's performance depends on its capacity (\Cref{fig:nn-ler-d5}). The compact model is equivalent to
BP+OSD for $p\le3\times10^{-4}$ and has $r=1.2$ to $1.8$ beyond. The wide model reaches
$r=0.40$ to $0.85$ for $p\le3\times10^{-3}$, $r=0.35$ to $0.90$ on $H$/$S$ programs for $p\ge3\times10^{-4}$, and
$r<1$ on every family from $p=5\times10^{-4}$ to $3\times10^{-3}$. Our decoder thus outperforms BP+OSD at both distances, provided that the model is large enough.

\begin{figure}[t]
  \centering
  \includegraphics{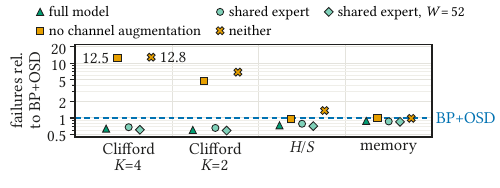}
  \caption{Ablation of the compact model, retrained at $d=3$ (100k steps, 8-bit, one seed): $r$ per program family,
  pooled over the 10-round points at $p=3\times10^{-4}$, $10^{-3}$ and $3\times10^{-3}$. Exact 95\% intervals are
  smaller than the markers.}
  \Description{Dot plot on a logarithmic axis of the failures relative to BP+OSD for five variants of the compact model in four program families. The full model and the two shared-expert variants are below BP+OSD in every family; the variants without channel augmentation are 5 to 13 times above BP+OSD on Clifford programs and close to or above it on H/S and memory.}
  \label{fig:nn-ablation}
\end{figure}

\emph{\textbf{Ablation.}}
We evaluate the contributions of two components of our decoder: the channel augmentation that encodes correlations introduced by logical gates, and the gate-specific experts. We retrain the compact model at $d=3$ with each component removed, using the same training procedure and budget with one random seed, and evaluate the resulting models on all four program families (\Cref{fig:nn-ablation}).

Removing the channel augmentation substantially reduces accuracy on circuits containing transversal $\mathit{CNOT}$ gates, with a failure rate 12.5 times that of BP+OSD for four logical qubits. This degradation is expected because the decoder no longer receives information from the other patch needed to resolve errors propagated by the gate. On single-qubit $H$/$S$ programs, removing the fold maps and Hadamard permutation has a smaller effect, increasing the failure rate relative to BP+OSD from 0.73 to 0.97.

To assess the gate-specific experts, we replace them with a shared encoder and ConvGRU while preserving the channel augmentation. At fixed width, this reduces the parameter count by a factor of 2.3 without changing the computation per round. Accuracy remains similar after 10 rounds, but degrades relative to the full model on longer circuits (not shown). Increasing the recurrent-state width to match the parameter count recovers accuracy, at the cost of a 1.5--1.6-fold increase in the round period predicted by our cycle-exact hardware model. Gate-specific experts therefore increase model capacity while keeping the computation per round fixed, since only the expert corresponding to the executed gate is evaluated.

\emph{\textbf{Memory--accuracy trade-off.}}
We now analyze the trade-off between accuracy and the amount of on-chip memory required to store the model weights, which is determined by the number of parameters times their bit width. For the compact model, we train five precision configurations, written as the bit widths of activations /
recurrent and embedding weights / convolution weights / readout weights, from 8/8/8/8 (\SI{0.34}{\mega\byte}) to
6/6/4/4 (\SI{0.24}{\mega\byte}). At $d=5$, we add the wide model (\SI{1.9}{\mega\byte}) and an intermediate one with $W_c=W=32$ (\SI{1.3}{\mega\byte}). \Cref{fig:nn-memory} shows how the relative accuracy $r$ changes as we increase the total weight memory.

At $d=3$, accuracy depends only weakly on memory: across the five
configurations, $r=0.36$ to $0.39$ at $p=3\times10^{-4}$ and $0.60$ to $0.70$ at $p=10^{-3}$. At $d=5$, instead, accuracy
follows memory, from $r=2.2$ to $2.5$ at \SI{0.24}{\mega\byte} to $r=0.40$ to $0.56$ at \SI{1.9}{\mega\byte}, and
it crosses $r=1$ between 0.34 and \SI{1.3}{\mega\byte}. Here precision is no longer free: reducing all widths from 8 to 6 bits raises $r$ by $1.7$ to $1.9\times$, whereas 4-bit convolution and readout weights add at most $4\%$.

We next evaluate how decoding accuracy changes with circuit length (\Cref{fig:nn-rounds}). At $d=3$ and $p=3\times10^{-4}$, all precision configurations remain at least as accurate as BP+OSD through 40 rounds, although their advantage decreases with circuit length. At $p=10^{-3}$, the neural decoder outperforms BP+OSD through 20 rounds but has a higher failure rate at 40 rounds. This degradation appears earlier at $d=5$, where even the wide model is comparable to BP+OSD at 20 rounds and less accurate at 40 rounds.

The degradation may partly arise from quantization errors that accumulate as the recurrent state is updated. Model capacity also appears to play a role: for 40-round logical circuits at $d=5$ and $p=10^{-3}$, increasing the weight memory from \SI{1.3}{\mega\byte} to \SI{1.9}{\mega\byte} lowers the failure rate relative to BP+OSD from 4.8 to 2.9. The effect also depends on the operations being decoded, since the compact model remains at least as accurate as BP+OSD on memory programs through 64 rounds at $d=5$ and $p\le10^{-3}$. Further improvements to the model and training procedure may help sustain accuracy over longer logical circuits.

\begin{table}[t]
  \centering
  \caption{FPGA decoder on the RFSoC~4x2 with $K=4$: closed-loop board runs of the conditional-$S$ gadget, and
  post-route resources (\% of the device used). Times in \si{\micro\second}. Failures: shots with a wrong logical
  observable or feed-forward decision, on the same shots for all decoders. Current: core supply rail (nominal \SI{0.85}{\volt}).}
  \label{tab:fpga-board}
  \small
  \begin{tabular*}{\linewidth}{@{\extracolsep{\fill}}lrr@{}}
    \toprule
    & $d=3$ & $d=5$ \\
    \midrule
    Clock (\si{\mega\hertz}) & 360 & 300 \\
    Round period & 1.00 & 4.20 \\
    Round latency, mean / max & 0.67 / 0.94 & 1.75 / 2.35 \\
    \upd{Readout latency, source} & \upd{0.82} & 1.24 \\
    \upd{Reaction time $T_r$} & \upd{0.84} & \upd{1.26} \\
    Current while decoding (\si{\ampere}) & 15.4--16.2 & 16.4--17.8 \\
    \midrule
    \multicolumn{3}{@{}l}{\emph{Failures: ours / BP+OSD}} \\
    $p=10^{-3}$ & 204 / 272 & 130 / 92 \\
    $p=3\times10^{-3}$ & 1,719 / 1,962 & 365 / 204 \\
    Shots at $10^{-3}$ / $3\times10^{-3}$ & 65,536 / 65,536 & 524,288 / 65,536 \\
    \midrule
    CLB LUTs & 237,976 (56.0\%) & 264,475 (62.2\%) \\
    CLB registers & 354,562 (41.7\%) & 392,369 (46.1\%) \\
    
    Block RAM tiles & 581 (53.8\%) & 847 (78.4\%) \\
    
    DSP slices & 3,020 (70.7\%) & 3,020 (70.7\%) \\
    \bottomrule
  \end{tabular*}
\end{table}

These results determine the configurations that we implement on the \gls{FPGA}. At $d=3$, we choose 6/6/4/4, since it comes within $10\%$ of 8/8/8/8 with $29\%$ less memory. At $d=5$, the models with $r<1$ need more than
\SI{1}{\mega\byte} of weights, and even the 8/8/8/8 configuration of the compact model exceeds the block RAM
available to the $K=4$ core, where each slice holds its own copy of the weights (\Cref{tab:fpga-board}). We therefore
deploy 6/6/4/4 at $d=5$ as well, limited by available on-chip memory. We observe that after 10 rounds, it remains more accurate than correlated lomatching on Clifford programs for $p\le10^{-3}$. 

\subsection{FPGA Decoder}
\label{sec:res-fpga}

We evaluate the decoder on the board in closed loop, on a conditional-$S$ gadget,
which reproduces the feed-forward pattern of \Cref{fig:t-telep-circuit} on two logical qubits: the second qubit is
measured, its decoded outcome selects either a fold-transversal $S$ gate or an idle round on the first qubit, and
the first qubit is then measured. The \gls{FPGA} decodes the first measurement, resolves the conditional gate on
chip, and decodes the final readout, see \Cref{tab:fpga-board}.

\emph{\textbf{Decoding time.}}
On the board, a round of the gadget at $d=3$ is decoded in \SI{0.67}{\micro\second} on average and in at most \SI{0.94}{\micro\second}, so the
decoder sustains one round per microsecond, the cycle time of superconducting processors, without a backlog; the
\upd{outcome of the source measurement is available \SI{0.82}{\micro\second} after its last syndromes, and that of any logical measurement at most \SI{0.97}{\micro\second} after on programs without conditional gates.}
\begin{figure}[t]
  \centering
  \includegraphics{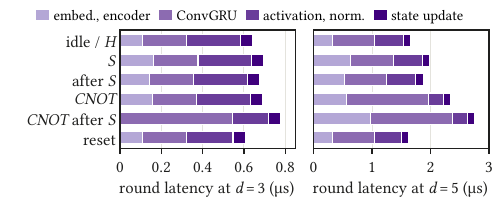}
  \caption{Latency of one decoding round on the deployed cores for $K=4$ logical qubits, from syndromes to updated state, by
  operation type and stage, from the cycle-exact model of the bitstreams. Segments: critical-path time of each stage.}
  \Description{Horizontal stacked bars of the latency of one decoding round for idle or H, S, after S, CNOT, CNOT after S and reset rounds, split into embedding and encoder, ConvGRU, activation and state update, at distance 3 and 5. The CNOT after S is the longest round, 0.78 microseconds at distance 3 and 2.78 at distance 5.}
  \label{fig:fpga-rounds}
\end{figure}
\Cref{fig:fpga-rounds} resolves the round by type and by stage in the cycle-exact model. The executed gate mainly changes the encoder, which reads more channels for $S$ and
$\mathit{CNOT}$ rounds than for idle or $H$ rounds, so that these rounds take 0.64 to \SI{0.70}{\micro\second} at
$d=3$. The longest unconditioned round is a $\mathit{CNOT}$ right after an $S$ (\SI{0.78}{\micro\second} at $d=3$, \SI{2.78}{\micro\second} at $d=5$). Per program family, the mean round latency thus ranges from 0.64 to \SI{0.67}{\micro\second} at $d=3$, and from
\SI{1.66}{\micro\second} on memory to \SI{2.07}{\micro\second} on Clifford programs with $K=4$ at $d=5$. The round period, defined as the interval between the start of successive decoding rounds, determines the syndrome processing rate. At $d=5$, the round period of \SI{4.20}{\micro\second} is longer than the latency of any individual round: the ConvGRU passes over the previous state can
start only once it is committed, on the same engine, so an $S$ followed by a $\mathit{CNOT}$ fills two periods. More multiplier lanes shorten this chain: a $K=2$ bitstream reaches \SI{1.55}{\micro\second} at \SI{370}{\mega\hertz}. 

\begin{updblock}
\emph{\textbf{Reaction time.}}
Following the definition of Section~\ref{sec:bg-dynamic}~\cite{gidney2021how}, we obtain the decoder's part of the reaction time from on-chip cycle counters, on the conditional-$S$ gadget. The interval $T_r=T_2-T_1$ starts when the core accepts the last syndromes of the logical measurement on which the conditional gate depends ($T_1$), and ends when the core has resolved that gate to $S$ or to idle ($T_2$). The physical measurement and the transfer of the syndromes are not included. $T_r$ therefore consists of the readout decoding latency of the measurement and a fixed six clock cycles (about \qty{20}{\nano\second}) to select the gate, and does not depend on the branch taken. The resolved gate is then applied at the start of the next round, so $T_r$ is set by the readout and is not limited by the round period, which reflects the throughput of the full rounds. With the conditional gate in the round right after the source measurement, as in \Cref{tab:fpga-board}, we obtain $T_r=\qty{0.84}{\micro\second}$ at $d=3$ and \qty{1.26}{\micro\second} at $d=5$, identical on every shot and well below the \qty{10}{\micro\second} reaction time assumed in resource estimates for superconducting processors~\cite{gidney2021how,gidney2025how}. The two-logical-qubit implementation at $d=5$, with a round period of \qty{1.55}{\micro\second}, reaches $T_r=\qty{1.08}{\micro\second}$.
\end{updblock}

\begin{table}[t]
  \caption{Hardware decoders with reported timing. Values are those reported by the authors, on different devices,
  codes and noise models, and are thus not directly comparable; times in \si{\micro\second}. UF: Union-Find; CC:
  Collision Clustering; NN: neural network. \upd{/round: time per decoding round (round period or per-round latency, as reported; round period for ours).} $^\dagger$\upd{Reaction time,} full feedback loop or response time.}
  \label{tab:fpga-prior}
  \small
  \setlength{\tabcolsep}{2.5pt}
  \begin{tabular*}{\linewidth}{@{\extracolsep{\fill}}lllrl@{}}
    \toprule
    Work & Decoder & Workload & $d$ & \upd{Time (\si{\micro\second})} \\
    \midrule
    Helios~\cite{liyanage2023scalable} & UF & memory & 21 & 0.012 / round \\
    CC~\cite{barber2025real} & CC & memory & 21 & 0.81 / round \\
    Micro Blossom~\cite{Wu2025} & MWPM & memory & 13 & 0.8 (mean) \\
    Caune et al.~\cite{caune2024demonstrating} & CC & feedback, 9 rounds & -- & 9.6$^\dagger$ \\
    Yang et al.~\cite{yang2026realtimesurfacecodeerrorcorrection} & NN & one qubit, feedback & 3 & 0.12; 0.55$^\dagger$ \\
    \upd{Rapids~\cite{jin2026scaling}} & \upd{NN} & \upd{memory} & \upd{19} & \upd{0.94 / round; 20.4$^\dagger$} \\
    PRISM~\cite{barter2026machine} & NN & fusion-based block & 8 & 6.59 / block \\
    DecoNet~\cite{liyanage2025deconet} & UF & lattice surgery & 5 & 2.40; 0.84 / round \\
    \midrule
    Ours, RFSoC & NN & transversal gates, & 3 & 1.00 / round; \upd{0.84}$^\dagger$ \\
         &    & feed-forward       & 5 & 4.20 / round; \upd{1.26}$^\dagger$ \\
    \upd{Ours, V80} & \upd{NN} & \upd{same as RFSoC} & \upd{3} & \upd{1.06 / round; 1.00$^\dagger$} \\
    \bottomrule
  \end{tabular*}
\end{table}

\emph{\textbf{Comparison with other hardware decoders.}}
\Cref{tab:fpga-prior} compares our results against other hardware decoders. It is worth noting that the hardware resources differ, so some of the numbers cannot be directly compared. Our decoder is the only one that directly handles dynamic decoding problems for fast transversal gates, at a comparable time per round at $d=3$.

\emph{\textbf{Accuracy in closed loop.}}
The records of the decoder are bit-exact against the integer reference on every run, including every
feed-forward decision, so the failures in \Cref{tab:fpga-board} are those of the chip. At $d=3$, it fails $25\%$
and $12\%$ less often than BP+OSD at $p=10^{-3}$ and $3\times10^{-3}$ (McNemar $p=1.2\times10^{-5}$ and
$1.7\times10^{-9}$): the advantage measured in software carries over to the hardware. At $d=5$, the deployed 6/6/4/4 configuration fails $1.4$ and $1.8$ times as often
as BP+OSD, as expected from Section~\ref{sec:res-nn}.

\emph{\textbf{Resources and power.}}
The decoder core has one slice per logical qubit, so its resources grow linearly with $K$. Both distances use $71\%$ of the
DSP slices, which bound the number of multiplier lanes and hence the round period, while $d=5$ raises block RAM from
$54\%$ to $78\%$, which makes memory the limiting resource at this distance (Section~\ref{sec:res-nn}). On the
core supply rail, the board draws \SI{6.8}{\ampere} without the design, \SI{15.9}{\ampere} with the $d=5$ design
loaded and idle, and 16.4 to \SI{17.8}{\ampere} while decoding, i.e., about \SI{9}{\watt} for the design.

\label{sec:res-scaling}

\begin{updblock}

\emph{\textbf{Scaling to larger code distances.}}
We also explore how the decoding time and hardware resources scale with the code distance, by porting the core to an AMD Alveo V80. While each code distance may need, in principle, a tailored model configuration to optimize the memory--accuracy trade-off, here we fix the configuration to 6/6/4/4 and provide a qualitative analysis: from $d=5$ on, the card runs the same network with untrained weights, and we defer model training and accuracy optimization to future work. Since the network is convolutional, its number of weights does not depend on $d$: the kernels of every expert keep their size and are applied over a larger $(d{+}1)\times(d{+}1)$ grid, and only the stabilizer embedding table grows, with its $d^2{-}1$ entries. What grows with $d$ is the computation per round, together with the hidden state and the window of earlier rounds that each slice stores, all proportional to the number of stabilizers, $d^2{-}1$. At $d=3$, the card runs the trained model of Section~\ref{sec:res-nn}, with a round period of \qty{0.88}{\micro\second} (\qty{1.06}{\micro\second} with the conditional gate in the round right after its source measurement) and a reaction time of \qty{1.00}{\micro\second}, longer than on the RFSoC because of the lower clock (\qty{300}{\mega\hertz} instead of \qty{360}{\mega\hertz}). Two logical qubits, as needed by the conditional-$S$ gadget, fit on the card up to $d=15$, where the round period is \qty{21.7}{\micro\second}, well below the millisecond-scale cycle times of neutral-atom architectures~\cite{bluvstein2024logical}, and the reaction time is \qty{6.43}{\micro\second}, below the \qty{10}{\micro\second} assumed in resource estimates~\cite{gidney2021how}. With four logical qubits, the block RAM usage grows with the area of the code, from 26\% of the card's user region at $d=3$ to 35\% at $d=5$ and 76\% at $d=11$; at $d=15$, two logical qubits use 64\%. Block RAM is therefore the resource that limits the number of logical qubits per card, while the LUT usage stays between 23\% and 53\%, and the DSP usage between 49\% and 84\%. The clock decreases from \qty{300}{\mega\hertz} at $d=3$ to \qty{200}{\mega\hertz} at $d=15$, and the whole card draws 51 to \qty{58}{\watt} while decoding.
\end{updblock}

\section{Related Work}\label{sec:related}

\emph{\textbf{DEM Construction and Composition.}}
\gls{DEM} construction usually analyzes the whole circuit offline~\cite{gidney2021stim,derks2024designing}, which is incompatible with feed-forward. Compositional frameworks address this limitation: Microsoft's deq~\cite{microsoft_qdkec} restores the locality of gadgets by inserting virtual stabilizer measurements at their boundaries, within a just-in-time runtime; \glspl{EDEM}~\cite{kliuchnikov2026composing} formalize composition in sequence and in parallel, and are integrated in the CUDA-Q Logical compiler~\cite{mccaskey2026cudaqlogicalretargetablecompilation}; GreenPeas~\cite{ziad2026greenpeas} compiles the decoding hypergraphs of adaptive circuits just-in-time on GPUs. Ye~et~al.~\cite{ye2026realtimedecodermegaquopquantum} decode the logical operations of a trapped-ion architecture based on quantum low-density parity-check codes in real time on a CPU, where cat-based logical measurements only change the prior error probabilities. Closest to our setting, PACE~\cite{ikari2026do} stitches precompiled \gls{DEM} fragments just-in-time for transversal $\mathit{CNOT}$ gates on surface-code patches. Our compiler shares this compositional principle, but specializes it to the full set of transversal Clifford gates on the rotated surface code, including the fold-transversal $S$: since each gate only modifies the detectors of the following round, the \gls{DEM} is assembled from $\mathcal{O}(1)$ precomputed components, at a cost per update that does not grow with the depth of the circuit.

\emph{\textbf{Decoding Logical Circuits.}}
Correlated decoding of transversal circuits enables $\mathcal{O}(1)$ \gls{SE} rounds per gate~\cite{cain2024correlated,zhou2025low}, and was later made fast enough for matching decoders~\cite{cain2025fast}, also across sequences of transversal gates on the unrotated surface code~\cite{serra2025decoding}. Other protocols restore locality by decoding each logical qubit separately and exchanging information across transversal gates~\cite{wan2024iterative,turner2025scalable,webber2026high}. For quantum memories, Google's AlphaQubit uses a recurrent transformer to achieve high decoding accuracy~\cite{bausch2024learning}, while AlphaQubit~2 extends neural decoding to real-time processing of surface and color codes~\cite{senior2025scalable}. Cascade, developed by Gu~et~al.~\cite{gu2026scalable}, uses convolutions adapted to the code geometry to achieve accurate and efficient decoding of surface and bivariate bicycle codes. Among neural approaches to transversal algorithms, Bonilla Ataides~et~al.~\cite{bonilla2025neural} proposed a modular, attention-based decoder trained on random transversal Clifford circuits, and \gls{MCCD}~\cite{zhou2025learning} assigns a recurrent hidden state to each logical qubit and a processing core to each logical gate. Both works dedicate a module to each logical gate, but neither covers the $S$ gate on the surface code, nor has been implemented in hardware. A soft \gls{MoE} has also been used to increase the capacity of memory decoders~\cite{nguyen2026mixture}. We also adopt gate-specific modules, selected deterministically by the executed instruction; in contrast to prior work, our experts cover all transversal Clifford gates on the rotated surface code, including the fold-transversal $S$~\cite{chen2026transversal}, encode the detector structure of each gate through fixed maps rather than leaving it to be learned, and are designed for a hardware implementation.

\emph{\textbf{FPGA Decoders.}}
\glspl{FPGA} are widely used for real-time algorithmic decoders~\cite{battistel2023real,branchini2023hitchhiker}, alongside CPU- and GPU-based solutions (\Cref{tab:fpga-prior}). Lookup tables reach the lowest latency at small distances~\cite{das2022lilliput}; Union-Find and clustering decoders scale to large distances on parallel hardware~\cite{liyanage2023scalable,heer2023novel,valentino2024accurate}, up to a sign-off-ready \gls{ASIC} design~\cite{barber2025real} and runtime adaptation to leakage~\cite{ziad2025local}; matching decoders trade higher complexity for accuracy~\cite{vittal2023astrea,venere2024towards,venere2025rock,Wu2025}; recent works have also implemented message-passing decoders for the gross code memory~\cite{maurer2025real}, and demonstrated an \gls{FPGA} decoder with real-time feedback on a superconducting processor~\cite{caune2024demonstrating}. For neural networks, hls4ml~\cite{Duarte2018,Aarrestad2021} and FINN~\cite{Umuroglu2017} map quantized models onto fully on-chip pipelines, and TAPA~\cite{Guo2023} and Stream-HLS~\cite{Basalama2025} automate the design of dataflow accelerators. Neural \gls{QEC} decoders followed a similar path, from studies of the trade-off between accuracy and hardware cost~\cite{overwater2022neural} to sub-microsecond \gls{FPGA} decoders at $d=5$~\cite{zhang2023scalablefastprogrammableneural}, \gls{GNN} accelerators for memory within \qty{1}{\micro\second} up to $d=7$~\cite{cicero2026lowlatencygnnaccelerator}, real-time feedback-corrected \gls{QEC} at $d=3$~\cite{yang2026realtimesurfacecodeerrorcorrection}, binarized networks on \gls{SFQ} logic~\cite{ueno2022neo}, and a transformer decoder for fusion-based architectures~\cite{barter2026machine}. \upd{Concurrently with this work, Rapids~\cite{jin2026scaling} co-designs a streaming neural decoder with the \gls{FPGA}: in a routed design for a single \gls{FPGA}, it decodes $d=19$ surface code memory experiments with a microsecond-scale round period and a decision latency of about \qty{20}{\micro\second}. Our work is complementary: we target logical circuits with transversal gates and feed-forward.}

None of these hardware decoders handle transversal gates between logical qubits. Decoding problems that change at runtime have been addressed in hardware only for lattice surgery~\cite{wu2024lego,liyanage2025deconet}. Extending hardware decoders to the dynamically changing decoding graphs of logical gates is regarded as an important next step~\cite{fpgaqldpc2025tailored}. To the best of our knowledge, ours is the first dynamic hardware decoder for logical circuits with transversal gates, reaching microsecond-scale per-round latency on board.

\section{Conclusions}\label{sec:concl}

In this work, we developed methods for real-time dynamic decoding of transversal surface code architectures. For algorithmic decoders, we exploit the locality of the decoding problem to assemble detector error models from precomputed components at runtime, allowing constant-time updates at fixed code distance. We then develop \upd{TRAQ (Transversal, Real-time, Adaptive Quantum decoder),} a neural decoder inspired by mixture-of-experts architectures, which selects the appropriate expert layers as logical gates are executed. We implement \upd{TRAQ} on an AMD RFSoC~4x2, demonstrating decoding of a $d=3$ round in less than \qty{1}{\micro\second} and resolving feed-forward decisions on chip, \upd{with reaction times of \qty{0.84}{\micro\second} at $d=3$ and \qty{1.26}{\micro\second} at $d=5$. On an AMD Alveo V80, the same core runs four logical qubits at $d=3$ with a round period of \qty{0.88}{\micro\second}, and two up to $d=15$ (with untrained weights beyond $d=3$).}

These results provide a proof of principle for real-time dynamic decoding, but further work is needed to extend them to regimes relevant to large-scale fault-tolerant computation. \upd{Our evaluation of accuracy focuses on small surface codes. Our scalability analysis shows that a single FPGA card can run the same core up to $d=15$, so an important next step is to train accurate models at these distances; larger computations will also require methods for coordinating decoding across multiple FPGA boards.} It will also be interesting to extend \upd{these methods} to quantum low-density parity-check codes, which are expected to play a central role in future architectures but may introduce additional challenges for dynamic decoding. Finally, the accuracy of our quantized neural decoder currently gradually degrades over long logical circuits, motivating further optimization of the training procedure and model architecture.

\begin{acks}
We acknowledge helpful discussions with S.~Maurya and C.~Zhao. This work was supported by DARPA MeasQuIT (grant numbers HR0011-26-3-E122), QuEra Computing, the NSF Quantum Leap Challenge Institute for Fault Tolerant Quantum Systems, Architectures and Applications (NSF FTQSAA), and the U.S. Department of Energy C2QA program (DE-SC0012704). MV acknowledges financial support from the Progetto Roberto Rocca Doctoral Fellowship.
The authors used generative AI tools while preparing this work.
The research questions, the proposed methods, and the design of the experiments originate from the authors.
The AI coding assistants Codex and Claude Code, running several underlying models, supported the implementation of the software and hardware artifacts, the execution and analysis of simulations, the generation of figures, and the drafting and editing of the manuscript.
The authors have checked all AI-assisted material and take full responsibility for the content and results of the paper.
\end{acks}

\bibliographystyle{ACM-Reference-Format}
\bibliography{biblio}

@article{fauseweh2024quantum,
  title={Quantum many-body simulations on digital quantum computers: State-of-the-art and future challenges},
  author={Fauseweh, Benedikt},
  journal={Nature Communications},
  volume={15},
  number={1},
  pages={2123},
  year={2024},
  publisher={Nature Publishing Group UK, London}
}

@article{bluvstein2024logical,
  title = {Logical quantum processor based on reconfigurable atom arrays},
  volume = {626},
  ISSN = {1476-4687},
  url = {http://dx.doi.org/10.1038/s41586-023-06927-3},
  DOI = {10.1038/s41586-023-06927-3},
  number = {7997},
  journal = {Nature},
  publisher = {Springer Science and Business Media LLC},
  author = {Bluvstein,  Dolev and Evered,  Simon J. and Geim,  Alexandra A. and Li,  Sophie H. and Zhou,  Hengyun and Manovitz,  Tom and Ebadi,  Sepehr and Cain,  Madelyn and Kalinowski,  Marcin and Hangleiter,  Dominik and Bonilla Ataides,  J. Pablo and Maskara,  Nishad and Cong,  Iris and Gao,  Xun and Sales Rodriguez,  Pedro and Karolyshyn,  Thomas and Semeghini,  Giulia and Gullans,  Michael J. and Greiner,  Markus and Vuletić,  Vladan and Lukin,  Mikhail D.},
  year = {2023},
  month = Dec,
  pages = {58-65}
}

@inproceedings{shor1996fault,
  title={Fault-tolerant quantum computation},
  author={Shor, Peter W},
  booktitle={Proceedings of 37th conference on foundations of computer science},
  pages={56--65},
  year={1996},
  organization={IEEE}
}

@article{bauer2020quantum,
  title={Quantum algorithms for quantum chemistry and quantum materials science},
  author={Bauer, Bela and Bravyi, Sergey and Motta, Mario and Chan, Garnet Kin-Lic},
  journal={Chemical reviews},
  volume={120},
  number={22},
  pages={12685--12717},
  year={2020},
  publisher={ACS Publications}
}

@book{nielsen2010quantum,
  title={Quantum computation and quantum information},
  author={Nielsen, Michael A and Chuang, Isaac L},
  year={2010},
  publisher={Cambridge university press}
}

@article{dawson2005solovay,
  title={The solovay-kitaev algorithm},
  author={Dawson, Christopher M and Nielsen, Michael A},
  journal={arXiv preprint quant-ph/0505030},
  year={2005}
}

@inproceedings{branchini2023hitchhiker,
  title={The Hitchhiker's Guide to FPGA-Accelerated Quantum Error Correction},
  author={Branchini, Beatrice and Conficconi, Davide and Sciuto, Donatella and Santambrogio, Marco D},
  booktitle={2023 IEEE International Conference on Quantum Computing and Engineering (QCE)},
  volume={2},
  pages={338--339},
  year={2023},
address={Bellevue, WA, USA},
publisher={IEEE}
}

@article{fowler2012surface,
  title={Surface codes: Towards practical large-scale quantum computation},
  author={Fowler, Austin G and Mariantoni, Matteo and Martinis, John M and Cleland, Andrew N},
  journal={Physical Review A},
  volume={86},
  number={3},
  pages={032324},
  year={2012},
  publisher={APS}
}

@inproceedings{das2022lilliput,
 author = {Das, Poulami and Locharla, Aditya and Jones, Cody},
title = {LILLIPUT: a lightweight low-latency lookup-table decoder for near-term Quantum error correction},
year = {2022},
isbn = {9781450392051},
publisher = {Association for Computing Machinery},
address = {New York, NY, USA},
url = {https://doi.org/10.1145/3503222.3507707},
doi = {10.1145/3503222.3507707},
booktitle = {Proceedings of the 27th ACM International Conference on Architectural Support for Programming Languages and Operating Systems},
pages = {541-553},
numpages = {13},
location = {Lausanne, Switzerland},
series = {ASPLOS '22}
}

@misc{higgott2025sparse,
      title={Sparse Blossom: correcting a million errors per core second with minimum-weight matching}, 
      author={Oscar Higgott and Craig Gidney},
      year={2023},
      eprint={2303.15933},
      archivePrefix={arXiv},
      primaryClass={quant-ph}
}

@article{edmonds1965paths,
  title={Paths, trees, and flowers},
  author={Edmonds, Jack},
  journal={Canadian Journal of mathematics},
  volume={17},
  pages={449--467},
  year={1965},
  publisher={Cambridge University Press}
}

@article{battistel2023real,
  title={Real-Time Decoding for Fault-Tolerant Quantum Computing: Progress, Challenges and Outlook},
  author={Battistel, Francesco and Chamberland, Christopher and Johar, Kauser and Overwater, Ramon WJ and Sebastiano, Fabio and Skoric, Luka and Ueno, Yosuke and Usman, Muhammad},
  journal={arXiv preprint arXiv:2303.00054},
  year={2023}
}

@inproceedings{vittal2023astrea,
  author = {Vittal, Suhas and Das, Poulami and Qureshi, Moinuddin},
title = {Astrea: Accurate Quantum Error-Decoding via Practical Minimum-Weight Perfect-Matching},
year = {2023},
isbn = {9798400700958},
publisher = {Association for Computing Machinery},
address = {New York, NY, USA},
url = {https://doi.org/10.1145/3579371.3589037},
doi = {10.1145/3579371.3589037},
booktitle = {Proceedings of the 50th Annual International Symposium on Computer Architecture},
articleno = {2},
numpages = {16},
location = {Orlando, FL, USA},
series = {ISCA '23}
}

@inproceedings{liyanage2023scalable,
  title           = "Scalable Quantum Error Correction for Surface Codes Using
                     {FPGA}",
  booktitle       = "2023 {IEEE} International Conference on Quantum Computing
                     and Engineering ({QCE})",
  author          = "Liyanage, Namitha and Wu, Yue and Deters, Alexander and
                     Zhong, Lin",
  publisher       = "IEEE",
  month           =  sep,
  year            =  2023,
  volume={01},
  number={},
  pages={916-927},
  conference      = "2023 IEEE International Conference on Quantum Computing
                     and Engineering (QCE)",
  address        = "Bellevue, WA, USA"
}

@article{overwater2022neural,
  title={Neural-network decoders for quantum error correction using surface codes: A space exploration of the hardware cost-performance tradeoffs},
  author={Overwater, Ramon WJ and Babaie, Masoud and Sebastiano, Fabio},
  journal={IEEE Transactions on Quantum Engineering},
  volume={3},
  pages={1--19},
  year={2022},
  publisher={IEEE}
}

@article{dennis2002topological,
  title={Topological quantum memory},
  author={Dennis, Eric and Kitaev, Alexei and Landahl, Andrew and Preskill, John},
  journal={Journal of Mathematical Physics},
  volume={43},
  number={9},
  pages={4452--4505},
  year={2002},
  publisher={American Institute of Physics}
}

@article{acharya2024quantum,
	title = {Quantum error correction below the surface code threshold},
	volume = {638},
	issn = {0028-0836, 1476-4687},
	url = {https://www.nature.com/articles/s41586-024-08449-y},
	doi = {10.1038/s41586-024-08449-y},
	language = {en},
	number = {8052},
	urldate = {2025-12-05},
	journal = {Nature},
	author = {{Google Quantum AI and Collaborators} and Acharya, Rajeev and Abanin, Dmitry A. and Aghababaie-Beni, Laleh and Aleiner, Igor and Andersen, Trond I. and Ansmann, Markus and Arute, Frank and Arya, Kunal and Asfaw, Abraham and Astrakhantsev, Nikita and Atalaya, Juan and Babbush, Ryan and Bacon, Dave and Ballard, Brian and Bardin, Joseph C. and Bausch, Johannes and Bengtsson, Andreas and Bilmes, Alexander and Blackwell, Sam and Boixo, Sergio and Bortoli, Gina and Bourassa, Alexandre and Bovaird, Jenna and Brill, Leon and Broughton, Michael and Browne, David A. and Buchea, Brett and Buckley, Bob B. and Buell, David A. and Burger, Tim and Burkett, Brian and Bushnell, Nicholas and Cabrera, Anthony and Campero, Juan and Chang, Hung-Shen and Chen, Yu and Chen, Zijun and Chiaro, Ben and Chik, Desmond and Chou, Charina and Claes, Jahan and Cleland, Agnetta Y. and Cogan, Josh and Collins, Roberto and Conner, Paul and Courtney, William and Crook, Alexander L. and Curtin, Ben and Das, Sayan and Davies, Alex and De Lorenzo, Laura and Debroy, Dripto M. and Demura, Sean and Devoret, Michel and Di Paolo, Agustin and Donohoe, Paul and Drozdov, Ilya and Dunsworth, Andrew and Earle, Clint and Edlich, Thomas and Eickbusch, Alec and Elbag, Aviv Moshe and Elzouka, Mahmoud and Erickson, Catherine and Faoro, Lara and Farhi, Edward and Ferreira, Vinicius S. and Burgos, Leslie Flores and Forati, Ebrahim and Fowler, Austin G. and Foxen, Brooks and Ganjam, Suhas and Garcia, Gonzalo and Gasca, Robert and Genois, \`{E}lie and Giang, William and Gidney, Craig and Gilboa, Dar and Gosula, Raja and Dau, Alejandro Grajales and Graumann, Dietrich and Greene, Alex and Gross, Jonathan A. and Habegger, Steve and Hall, John and Hamilton, Michael C. and Hansen, Monica and Harrigan, Matthew P. and Harrington, Sean D. and Heras, Francisco J. H. and Heslin, Stephen and Heu, Paula and Higgott, Oscar and Hill, Gordon and Hilton, Jeremy and Holland, George and Hong, Sabrina and Huang, Hsin-Yuan and Huff, Ashley and Huggins, William J. and Ioffe, Lev B. and Isakov, Sergei V. and Iveland, Justin and Jeffrey, Evan and Jiang, Zhang and Jones, Cody and Jordan, Stephen and Joshi, Chaitali and Juhas, Pavol and Kafri, Dvir and Kang, Hui and Karamlou, Amir H. and Kechedzhi, Kostyantyn and Kelly, Julian and Khaire, Trupti and Khattar, Tanuj and Khezri, Mostafa and Kim, Seon and Klimov, Paul V. and Klots, Andrey R. and Kobrin, Bryce and Kohli, Pushmeet and Korotkov, Alexander N. and Kostritsa, Fedor and Kothari, Robin and Kozlovskii, Borislav and Kreikebaum, John Mark and Kurilovich, Vladislav D. and Lacroix, Nathan and Landhuis, David and Lange-Dei, Tiano and Langley, Brandon W. and Laptev, Pavel and Lau, Kim-Ming and Le Guevel, Loïck and Ledford, Justin and Lee, Joonho and Lee, Kenny and Lensky, Yuri D. and Leon, Shannon and Lester, Brian J. and Li, Wing Yan and Li, Yin and Lill, Alexander T. and Liu, Wayne and Livingston, William P. and Locharla, Aditya and Lucero, Erik and Lundahl, Daniel and Lunt, Aaron and Madhuk, Sid and Malone, Fionn D. and Maloney, Ashley and Mandr\'{a}, Salvatore and Manyika, James and Martin, Leigh S. and Martin, Orion and Martin, Steven and Maxfield, Cameron and McClean, Jarrod R. and McEwen, Matt and Meeks, Seneca and Megrant, Anthony and Mi, Xiao and Miao, Kevin C. and Mieszala, Amanda and Molavi, Reza and Molina, Sebastian and Montazeri, Shirin and Morvan, Alexis and Movassagh, Ramis and Mruczkiewicz, Wojciech and Naaman, Ofer and Neeley, Matthew and Neill, Charles and Nersisyan, Ani and Neven, Hartmut and Newman, Michael and Ng, Jiun How and Nguyen, Anthony and Nguyen, Murray and Ni, Chia-Hung and Niu, Murphy Yuezhen and O'Brien, Thomas E. and Oliver, William D. and Opremcak, Alex and Ottosson, Kristoffer and Petukhov, Andre and Pizzuto, Alex and Platt, John and Potter, Rebecca and Pritchard, Orion and Pryadko, Leonid P. and Quintana, Chris and Ramachandran, Ganesh and Reagor, Matthew J. and Redding, John and Rhodes, David M. and Roberts, Gabrielle and Rosenberg, Eliott and Rosenfeld, Emma and Roushan, Pedram and Rubin, Nicholas C. and Saei, Negar and Sank, Daniel and Sankaragomathi, Kannan and Satzinger, Kevin J. and Schurkus, Henry F. and Schuster, Christopher and Senior, Andrew W. and Shearn, Michael J. and Shorter, Aaron and Shutty, Noah and Shvarts, Vladimir and Singh, Shraddha and Sivak, Volodymyr and Skruzny, Jindra and Small, Spencer and Smelyanskiy, Vadim and Smith, W. Clarke and Somma, Rolando D. and Springer, Sofia and Sterling, George and Strain, Doug and Suchard, Jordan and Szasz, Aaron and Sztein, Alex and Thor, Douglas and Torres, Alfredo and Torunbalci, M. Mert and Vaishnav, Abeer and Vargas, Justin and Vdovichev, Sergey and Vidal, Guifre and Villalonga, Benjamin and Heidweiller, Catherine Vollgraff and Waltman, Steven and Wang, Shannon X. and Ware, Brayden and Weber, Kate and Weidel, Travis and White, Theodore and Wong, Kristi and Woo, Bryan W. K. and Xing, Cheng and Yao, Z. Jamie and Yeh, Ping and Ying, Bicheng and Yoo, Juhwan and Yosri, Noureldin and Young, Grayson and Zalcman, Adam and Zhang, Yaxing and Zhu, Ningfeng and Zobrist, Nicholas},
	month = feb,
	year = {2025},
	pages = {920--926}
}

@article{terhal2015quantum,
  title={Quantum error correction for quantum memories},
  author={Terhal, Barbara M},
  journal={Reviews of Modern Physics},
  volume={87},
  number={2},
  pages={307},
  year={2015},
  publisher={APS}
}

@inproceedings{heer2023novel,
  title={Novel Union-Find-based Decoders for Scalable Quantum Error Correction on Systolic Arrays},
  author={Heer, Maximilian Jakob and Del Sozzo, Emanuele and Fujii, Keisuke and Sano, Kentaro},
  booktitle={2023 IEEE International Parallel and Distributed Processing Symposium Workshops (IPDPSW)},
  pages={524--533},
  year={2023},
publisher={IEEE},
address={St. Petersburg, FL, USA}
}

@article{delfosse2017almost,
  title={Almost-linear time decoding algorithm for topological codes},
  author={Delfosse, Nicolas and Nickerson, Naomi H},
  journal={Quantum},
  volume={5},
  pages={595},
  year={2021},
  publisher={Verein zur F{\"o}rderung des Open Access Publizierens in den Quantenwissenschaften}
}

@misc{fowler2018low,
	title = {Low overhead quantum computation using lattice surgery},
	url = {http://arxiv.org/abs/1808.06709},
	doi = {10.48550/arXiv.1808.06709},
	language = {en},
	urldate = {2026-06-11},
	publisher = {arXiv},
	author = {Fowler, Austin G. and Gidney, Craig},
	month = aug,
	year = {2019},
	note = {arXiv:1808.06709 [quant-ph]},
}

@article{kitaev2003fault,
  title={Fault-tolerant quantum computation by anyons},
  author={Kitaev, A Yu},
  journal={Annals of physics},
  volume={303},
  number={1},
  pages={2--30},
  year={2003},
  publisher={Elsevier}
}

@article{meinerz2022scalable,
  title={Scalable neural decoder for topological surface codes},
  author={Meinerz, Kai and Park, Chae-Yeun and Trebst, Simon},
  journal={Physical Review Letters},
  volume={128},
  number={8},
  pages={080505},
  year={2022},
  publisher={APS}
}

@inproceedings{venere2024towards,
  title={Towards the Acceleration of the Sparse Blossom Algorithm for Quantum Error Correction},
  author={Venere, Marco and Guerrini, Valentino and Branchini, Beatrice and Conficconi, Davide and Sciuto, Donatella and Santambrogio, Marco D},
  booktitle={2024 IEEE International Parallel and Distributed Processing Symposium Workshops (IPDPSW)},
  pages={106--110},
  year={2024},
publisher={IEEE},
address={San Francisco, CA, USA}
}

@inproceedings{valentino2024accurate,
  title={An Accurate Union Find Decoder for Quantum Error Correction on the Toric Code},
  author={Valentino, Federico and Branchini, Beatrice and Conficconi, Davide and Sciuto, Donatella and Santambrogio, Marco D},
  booktitle={2024 IEEE International Parallel and Distributed Processing Symposium Workshops (IPDPSW)},
  pages={99--105},
  year={2024},
publisher={IEEE},
address={San Francisco, CA, USA}

}

@article{venere2025rock,
  title={Rock the QASBA: Quantum error correction acceleration via the sparse blossom algorithm on FPGAs},
  author={Venere, Marco and Branchini, Beatrice and Conficconi, Davide and Sciuto, Donatella and Santambrogio, Marco D},
  journal={ACM Transactions on Reconfigurable Technology and Systems},
  volume={18},
  number={3},
  pages={1--24},
  year={2025},
  publisher={ACM New York, NY}
}

@article{gidney2025how,
  title={How to factor 2048 bit RSA integers with less than a million noisy qubits},
  author={Gidney, Craig},
  journal={arXiv preprint arXiv:2505.15917},
  year={2025}
}

@inproceedings{shor1994algorithms,
  title        = {Algorithms for quantum computation: discrete logarithms and factoring},
  author       = {Shor, Peter W},
  booktitle    = {Proceedings 35th annual symposium on foundations of computer science},
  pages        = {124--134},
  year         = {1994},
  organization = {Ieee}
}

@article{ikari2026do,
  title={Do Not Let CNOTs Overwhelm the Decoder: Scheduling Transversal Gates for Fast FTQC},
  author={Ikari, Shota and Hirai, Yuga and Suzuki, Yasunari and Nakamura, Hiroshi and Ueno, Yosuke},
  journal={arXiv preprint arXiv:2608.11719},
  year={2026}
}

@misc{ye2026realtimedecodermegaquopquantum,
      title={Real-time decoder for a MegaQuOp quantum computer using a single CPU}, 
      author={Min Ye and Andrii Maksymov and Nicolas Delfosse},
      year={2026},
      eprint={2608.25027},
      archivePrefix={arXiv},
      primaryClass={quant-ph},
      url={https://arxiv.org/abs/2608.25027}, 
}

@article{breuckmann2024fold,
	title = {Fold-{Transversal} {Clifford} {Gates} for {Quantum} {Codes}},
	volume = {8},
	issn = {2521-327X},
	url = {https://quantum-journal.org/papers/q-2024-06-13-1372/},
	doi = {10.22331/q-2024-06-13-1372},
	language = {en},
	urldate = {2026-06-06},
	journal = {Quantum},
	author = {Breuckmann, Nikolas P. and Burton, Simon},
	month = jun,
	year = {2024},
	pages = {1372},
}

@article{zhou2025low,
	title = {Low-overhead transversal fault tolerance for universal quantum computation},
	volume = {646},
	issn = {0028-0836, 1476-4687},
	url = {https://www.nature.com/articles/s41586-025-09543-5},
	doi = {10.1038/s41586-025-09543-5},
	language = {en},
	number = {8084},
	urldate = {2026-04-20},
	journal = {Nature},
	author = {Zhou, Hengyun and Zhao, Chen and Cain, Madelyn and Bluvstein, Dolev and Maskara, Nishad and Duckering, Casey and Hu, Hong-Ye and Wang, Sheng-Tao and Kubica, Aleksander and Lukin, Mikhail D.},
	month = oct,
	year = {2025},
	pages = {303--308},
}

@misc{zheng2026magic,
	title = {Magic {Gate} {Teleportation}: {Structure}, {Useful} {Resource} {States}, and {Simpler} {Feedforward}},
	shorttitle = {Magic {Gate} {Teleportation}},
	url = {http://arxiv.org/abs/2607.08508},
	doi = {10.48550/arXiv.2607.08508},
	language = {en},
	urldate = {2026-08-20},
	publisher = {arXiv},
	author = {Zheng, Yunzhe and Zang, Allen and Kubica, Aleksander},
	month = jul,
	year = {2026},
	note = {arXiv:2607.08508 [quant-ph]},
}

@misc{cain2025fast,
	title = {Fast correlated decoding of transversal logical algorithms},
	url = {http://arxiv.org/abs/2505.13587},
	doi = {10.48550/arXiv.2505.13587},
	language = {en},
	urldate = {2025-10-20},
	publisher = {arXiv},
	author = {Cain, Madelyn and Bluvstein, Dolev and Zhao, Chen and Gu, Shouzhen and Maskara, Nishad and Kalinowski, Marcin and Geim, Alexandra A. and Kubica, Aleksander and Lukin, Mikhail D. and Zhou, Hengyun},
	month = jun,
	year = {2025},
	note = {arXiv:2505.13587 [quant-ph]},
}

@article{gidney2021stim,
	title = {Stim: a fast stabilizer circuit simulator},
	volume = {5},
	issn = {2521-327X},
	shorttitle = {Stim},
	url = {http://arxiv.org/abs/2103.02202},
	doi = {10.22331/q-2021-07-06-497},
	language = {en},
	urldate = {2025-10-10},
	journal = {Quantum},
	author = {Gidney, Craig},
	month = jul,
	year = {2021},
	note = {arXiv:2103.02202 [quant-ph]},
	pages = {497},
}

@article{bonilla2025neural,
  title={Neural decoders for universal quantum algorithms},
  author={Bonilla Ataides, J Pablo and Gu, Andi and Yelin, Susanne F and Lukin, Mikhail D},
  journal={PRX Intelligence},
  volume={1},
  number={1},
  pages={013008},
  year={2026},
  publisher={APS}
}

@inproceedings{zhou2025resource,
  title={Resource analysis of low-overhead transversal architectures for reconfigurable atom arrays},
  author={Zhou, Hengyun and Duckering, Casey and Zhao, Chen and Bluvstein, Dolev and Cain, Madelyn and Kubica, Aleksander and Wang, Sheng-Tao and Lukin, Mikhail D},
  booktitle={Proceedings of the 52nd Annual International Symposium on Computer Architecture},
  pages={1432--1448},
  year={2025}
}

@article{chen2026transversal,
  title={Transversal logical Clifford gates on the rotated surface code with reconfigurable neutral atom arrays},
  author={Chen, Zi-Han and Chen, Ming-Cheng and Lu, Chao-Yang and Pan, Jian-Wei},
  journal={Physical Review Letters},
  volume={136},
  number={13},
  pages={130601},
  year={2026},
  publisher={APS}
}

@article{gidney2024magic,
  title={Magic state cultivation: growing T states as cheap as CNOT gates},
  author={Gidney, Craig and Shutty, Noah and Jones, Cody},
  journal={arXiv preprint arXiv:2409.17595},
  year={2024}
}

@inproceedings{gottesman2010introduction,
  title={An introduction to quantum error correction and fault-tolerant quantum computation},
  author={Gottesman, Daniel},
  booktitle={Quantum information science and its contributions to mathematics, Proceedings of Symposia in Applied Mathematics},
  volume={68},
  pages={13--58},
  year={2010}
}

@article{aliferis2005quantum,
  title={Quantum accuracy threshold for concatenated distance-3 codes},
  author={Aliferis, Panos and Gottesman, Daniel and Preskill, John},
  journal={arXiv preprint quant-ph/0504218},
  year={2005}
}

@book{Gottesman1997stabilizer,
  title={Stabilizer codes and quantum error correction},
  author={Gottesman, Daniel},
  year={1997},
  publisher={California Institute of Technology}
}

@inproceedings{aharonov1997fault,
  title={Fault-tolerant quantum computation with constant error},
  author={Aharonov, Dorit and Ben-Or, Michael},
  booktitle={Proceedings of the twenty-ninth annual ACM symposium on Theory of computing},
  pages={176--188},
  year={1997}
}

@article{bombin2007optimal,
  title={Optimal resources for topological two-dimensional stabilizer codes: Comparative study},
  author={Bomb{\'\i}n, H{\'e}ctor and Martin-Delgado, Miguel A},
  journal={Physical Review A—Atomic, Molecular, and Optical Physics},
  volume={76},
  number={1},
  pages={012305},
  year={2007},
  publisher={APS}
}

@article{tomita2014low,
  title={Low-distance surface codes under realistic quantum noise},
  author={Tomita, Yu and Svore, Krysta M},
  journal={Physical Review A},
  volume={90},
  number={6},
  pages={062320},
  year={2014},
  publisher={APS}
}

@article{bombin2009quantum,
  title={Quantum measurements and gates by code deformation},
  author={Bomb{\'\i}n, H{\'e}ctor and Martin-Delgado, Miguel Angel},
  journal={Journal of Physics A: Mathematical and Theoretical},
  volume={42},
  number={9},
  pages={095302},
  year={2009}
}

@article{cain2024correlated,
  title={Correlated decoding of logical algorithms with transversal gates},
  author={Cain, Madelyn and Zhao, Chen and Zhou, Hengyun and Meister, Nadine and Ataides, J Pablo Bonilla and Jaffe, Arthur and Bluvstein, Dolev and Lukin, Mikhail D},
  journal={Physical Review Letters},
  volume={133},
  number={24},
  pages={240602},
  year={2024},
  publisher={APS}
}

@article{derks2024designing,
  title={Designing fault-tolerant circuits using detector error models},
  author={Derks, Peter-Jan HS and Townsend-Teague, Alex and Burchards, Ansgar G and Eisert, Jens},
  journal={Quantum},
  volume={9},
  pages={1905},
  year={2025},
  publisher={Verein zur F{\"o}rderung des Open Access Publizierens in den Quantenwissenschaften}
}

@article{poulin2008on,
  title={On the iterative decoding of sparse quantum codes},
  author={Poulin, David and Chung, Yeojin},
  journal={arXiv preprint arXiv:0801.1241},
  year={2008}
}

@article{panteleev2019degenerate,
  title={Degenerate quantum LDPC codes with good finite length performance},
  author={Panteleev, Pavel and Kalachev, Gleb},
  journal={Quantum},
  volume={5},
  pages={585},
  year={2021},
  publisher={Verein zur F{\"o}rderung des Open Access Publizierens in den Quantenwissenschaften}
}

@article{roffe2020decoding,
  title={Decoding across the quantum low-density parity-check code landscape},
  author={Roffe, Joschka and White, David R and Burton, Simon and Campbell, Earl},
  journal={Physical Review Research},
  volume={2},
  number={4},
  pages={043423},
  year={2020},
  publisher={APS}
}

@article{muller2025improved,
  title={Improved belief propagation is sufficient for real-time decoding of quantum memory},
  author={M{\"u}ller, Tristan and Alexander, Thomas and Beverland, Michael E and B{\"u}hler, Markus and Johnson, Blake R and Maurer, Thilo and Vandeth, Drew},
  journal={arXiv preprint arXiv:2506.01779},
  year={2025}
}

@article{skoric2023parallel,
  title={Parallel window decoding enables scalable fault tolerant quantum computation},
  author={Skoric, Luka and Browne, Dan E and Barnes, Kenton M and Gillespie, Neil I and Campbell, Earl T},
  journal={Nature Communications},
  volume={14},
  number={1},
  pages={7040},
  year={2023},
  publisher={Nature Publishing Group UK, London}
}

@article{tan2023scalable,
  title={Scalable surface-code decoders with parallelization in time},
  author={Tan, Xinyu and Zhang, Fang and Chao, Rui and Shi, Yaoyun and Chen, Jianxin},
  journal={PRX Quantum},
  volume={4},
  number={4},
  pages={040344},
  year={2023},
  publisher={APS}
}

@article{bombin2023modular,
  title={Modular decoding: parallelizable real-time decoding for quantum computers},
  author={Bomb{\'\i}n, H{\'e}ctor and Dawson, Chris and Liu, Ye-Hua and Nickerson, Naomi and Pastawski, Fernando and Roberts, Sam},
  journal={arXiv preprint arXiv:2303.04846},
  year={2023}
}

@article{knill2005quantum,
  title={Quantum computing with realistically noisy devices},
  author={Knill, Emanuel},
  journal={Nature},
  volume={434},
  number={7029},
  pages={39--44},
  year={2005},
  publisher={Nature Publishing Group UK, London}
}

@inproceedings{riesebos2017pauli,
  title={Pauli frames for quantum computer architectures},
  author={Riesebos, Leon and Fu, Xiang and Varsamopoulos, Savvas and Almudever, Carmen G and Bertels, Koen},
  booktitle={Proceedings of the 54th Annual Design Automation Conference 2017},
  pages={1--6},
  year={2017}
}

@article{bravyi2005universal,
  title={Universal quantum computation with ideal Clifford gates and noisy ancillas},
  author={Bravyi, Sergey and Kitaev, Alexei},
  journal={Physical Review A—Atomic, Molecular, and Optical Physics},
  volume={71},
  number={2},
  pages={022316},
  year={2005},
  publisher={APS}
}

@article{beverland2022assessing,
  title={Assessing requirements to scale to practical quantum advantage},
  author={Beverland, Michael E and Murali, Prakash and Troyer, Matthias and Svore, Krysta M and Hoefler, Torsten and Kliuchnikov, Vadym and Low, Guang Hao and Soeken, Mathias and Sundaram, Aarthi and Vaschillo, Alexander},
  journal={arXiv preprint arXiv:2211.07629},
  year={2022}
}

@article{horsman2012surface,
  title={Surface code quantum computing by lattice surgery},
  author={Horsman, Dominic and Fowler, Austin G and Devitt, Simon and Meter, Rodney Van},
  journal={New Journal of Physics},
  volume={14},
  number={12},
  pages={123011},
  year={2012},
  publisher={IOP Publishing}
}

@article{ueno2022neo,
  title={NEO-QEC: Neural network enhanced online superconducting decoder for surface codes},
  author={Ueno, Yosuke and Kondo, Masaaki and Tanaka, Masamitsu and Suzuki, Yasunari and Tabuchi, Yutaka},
  journal={arXiv preprint arXiv:2208.05758},
  year={2022}
}

@article{zhou2025learning,
  title={Learning to decode logical circuits},
  author={Zhou, Yiqing and Wan, Chao and Xu, Yichen and Zhou, Jin Peng and Weinberger, Kilian Q and Kim, Eun-Ah},
  journal={Nature Computational Science},
  volume={5},
  number={12},
  pages={1158--1167},
  year={2025},
  publisher={Nature Publishing Group US, New York}
}

@misc{wan2024iterative,
      title={An iterative transversal CNOT decoder}, 
      author={Kwok Ho Wan and Mark Webber and Austin G. Fowler and Winfried K. Hensinger},
      year={2025},
      eprint={2407.20976},
      archivePrefix={arXiv},
      primaryClass={quant-ph},
      url={https://arxiv.org/abs/2407.20976}, 
}

@misc{webber2026high,
      title={High-Accuracy Propagation-Assisted Local Decoding for Fast Transversal Clifford Circuits}, 
      author={Mark Webber and Simanraj Sadana and Matthew A. Lane and Lucy Jade Robson and Anthony O'Rourke},
      year={2026},
      eprint={2610.26784},
      archivePrefix={arXiv},
      primaryClass={quant-ph},
      url={https://arxiv.org/abs/2610.26784}, 
}

@misc{fpgaqldpc2025tailored,
      title={FPGA-tailored algorithms for real-time decoding of quantum LDPC codes}, 
      author={Satvik Maurya and Thilo Maurer and Markus B{\"u}hler and Drew Vandeth and Michael E. Beverland},
      year={2026},
      eprint={2511.21660},
      archivePrefix={arXiv},
      primaryClass={quant-ph},
      url={https://arxiv.org/abs/2511.21660}, 
}

@misc{ziad2026greenpeas,
      title={GreenPeas: Unlocking adaptive quantum error correction with just-in-time decoding hypergraphs}, 
      author={Abbas B. Ziad and Jubo Xu and Hongxiang Fan},
      year={2026},
      eprint={2604.16613},
      archivePrefix={arXiv},
      primaryClass={quant-ph},
      url={https://arxiv.org/abs/2604.16613}, 
}

@misc{maurer2025real,
      title={Real-time decoding of the gross code memory with FPGAs}, 
      author={Thilo Maurer and Markus Bühler and Michael Kröner and Frank Haverkamp and Tristan Müller and Drew Vandeth and Blake R. Johnson},
      year={2025},
      eprint={2510.21600},
      archivePrefix={arXiv},
      primaryClass={quant-ph},
      url={https://arxiv.org/abs/2510.21600}, 
}

@article{ziad2025local,
  title = {Local clustering decoder as a fast and adaptive hardware decoder for the surface code},
  volume = {16},
  ISSN = {2041-1723},
  url = {http://dx.doi.org/10.1038/s41467-025-66773-x},
  DOI = {10.1038/s41467-025-66773-x},
  number = {1},
  journal = {Nature Communications},
  publisher = {Springer Science and Business Media LLC},
  author = {Ziad,  Abbas B. and Zalawadiya,  Ankit and Topal,  Canberk and Camps,  Joan and Gehér,  Gy\"{o}rgy P. and Stafford,  Matthew P. and Turner,  Mark L.},
  year = {2025},
  month = Dec 
}

@misc{wu2024lego,
      title={LEGO: QEC Decoding System Architecture for Dynamic Circuits}, 
      author={Yue Wu and Namitha Liyanage and Lin Zhong},
      year={2024},
      eprint={2410.03073},
      archivePrefix={arXiv},
      primaryClass={quant-ph},
      url={https://arxiv.org/abs/2410.03073}, 
}

@inproceedings{liyanage2025deconet,
  title = {Network-Integrated Decoding System for Real-Time Quantum Error Correction with Lattice Surgery},
  url = {http://dx.doi.org/10.1109/QCE65121.2025.00129},
  DOI = {10.1109/qce65121.2025.00129},
  booktitle = {2025 IEEE International Conference on Quantum Computing and Engineering (QCE)},
  publisher = {IEEE},
  author = {Liyanage,  Namitha and Wu,  Yue and Houghton,  Emmet and Zhong,  Lin},
  year = {2025},
  month = Aug,
  pages = {1148–1159}
}

@article{caune2024demonstrating,
  title = {Demonstrating real-time and low-latency quantum error correction with superconducting qubits},
  volume = {17},
  ISSN = {2041-1723},
  url = {http://dx.doi.org/10.1038/s41467-026-73331-6},
  DOI = {10.1038/s41467-026-73331-6},
  number = {1},
  journal = {Nature Communications},
  publisher = {Springer Science and Business Media LLC},
  author = {Caune,  Laura and Skoric,  Luka and Blunt,  Nick S. and Ruban,  Archibald and McDaniel,  Jimmy and Valery,  Joseph A. and Patterson,  Andrew D. and Gramolin,  Alexander V. and Majaniemi,  Joonas and Barnes,  Kenton M. and Bialas,  Tomasz and Bu{\u{g}}dayc{\i},  Okan and Crawford,  Ophelia and Geh{\'e}r,  Gy\"{o}rgy P. and Krovi,  Hari and Matekole,  Elisha and Topal,  Canberk and Poletto,  Stefano and Bryant,  Michael and Snyder,  Kalan and Gillespie,  Neil I. and Jones,  Glenn and Johar,  Kauser and Campbell,  Earl T. and Hill,  Alexander D.},
  year = {2026},
  month = jun 
}

@article{serra2025decoding,
  title = {Decoding across Transversal Clifford Gates in the Surface Code},
  volume = {7},
  ISSN = {2691-3399},
  url = {http://dx.doi.org/10.1103/sk5y-25b1},
  DOI = {10.1103/sk5y-25b1},
  number = {1},
  journal = {PRX Quantum},
  publisher = {American Physical Society (APS)},
  author = {Serra-Peralta,  Marc and Shaw,  Mackenzie H. and Terhal,  Barbara M.},
  year = {2026},
  month = Feb 
}

@article{turner2025scalable,
  title = {Scalable Decoding Protocols for Fast Transversal Logic in the Surface Code},
  volume = {7},
  ISSN = {2691-3399},
  url = {http://dx.doi.org/10.1103/nx6p-hjqy},
  DOI = {10.1103/nx6p-hjqy},
  number = {1},
  journal = {PRX Quantum},
  publisher = {American Physical Society (APS)},
  author = {Turner,  Mark L. and Campbell,  Earl T. and Crawford,  Ophelia and Gillespie,  Neil I. and Camps,  Joan},
  year = {2026},
  month = Jan 
}

@misc{barter2026machine,
      title={Machine-learning decoders for fusion-based quantum computing in real time}, 
      author={Daniel Barter and Jacob C. Bridgeman and Chris Dawson and Terry Farrelly and Shane Fleming and Mercedes Gimeno-Segovia and Paul Hartke and Timothy Hein and Sean Howell and Gregory Hyegang Jun and Siddhartha Kamalakara and Yehua Liu and Jose M. Monsalve Diaz and Eddie Richter and Sam Roberts},
      year={2026},
      eprint={2611.13630},
      archivePrefix={arXiv},
      primaryClass={quant-ph},
      url={https://arxiv.org/abs/2611.13630}, 
}

@article{gu2026scalable,
  title={Scalable neural decoders for practical fault-tolerant quantum computation},
  author={Gu, Andi and Bonilla Ataides, J. Pablo and Lukin, Mikhail D and Yelin, Susanne F},
  journal={arXiv preprint arXiv:2604.08358},
  year={2026}
}

@article{varbanov2023neural,
  title = {Neural network decoder for near-term surface-code experiments},
  author = {Varbanov, Boris M. and Serra-Peralta, Marc and Byfield, David and Terhal, Barbara M.},
  journal = {Phys. Rev. Res.},
  volume = {7},
  issue = {1},
  pages = {013029},
  numpages = {14},
  year = {2025},
  month = {Jan},
  publisher = {American Physical Society},
  doi = {10.1103/PhysRevResearch.7.013029},
  url = {https://link.aps.org/doi/10.1103/PhysRevResearch.7.013029}
}

@article{torlai2017neural,
  title={Neural decoder for topological codes},
  author={Torlai, Giacomo and Melko, Roger G},
  journal={Physical review letters},
  volume={119},
  number={3},
  pages={030501},
  year={2017},
  publisher={APS}
}

@article{baireuther2018machine,
  title={Machine-learning-assisted correction of correlated qubit errors in a topological code},
  author={Baireuther, Paul and O'Brien, Thomas E and Tarasinski, Brian and Beenakker, Carlo WJ},
  journal={Quantum},
  volume={2},
  pages={48},
  year={2018},
  publisher={Verein zur F{\"o}rderung des Open Access Publizierens in den Quantenwissenschaften}
}

@article{lange2025data,
  title = {Data-driven decoding of quantum error correcting codes using graph neural networks},
  author = {Lange, Moritz and Havstr{\"o}m, Pontus and Srivastava, Basudha and Bengtsson, Isak and Bergentall, Valdemar and Hammar, Karl and Heuts, Olivia and van Nieuwenburg, Evert and Granath, Mats},
  journal = {Phys. Rev. Res.},
  volume = {7},
  issue = {2},
  pages = {023181},
  numpages = {14},
  year = {2025},
  month = {May},
  publisher = {American Physical Society},
  doi = {10.1103/PhysRevResearch.7.023181},
  url = {https://link.aps.org/doi/10.1103/PhysRevResearch.7.023181}
}

@article{bausch2024learning,
  title = {Learning high-accuracy error decoding for quantum processors},
  volume = {635},
  ISSN = {1476-4687},
  url = {http://dx.doi.org/10.1038/s41586-024-08148-8},
  DOI = {10.1038/s41586-024-08148-8},
  number = {8040},
  journal = {Nature},
  publisher = {Springer Science and Business Media LLC},
  author = {Bausch,  Johannes and Senior,  Andrew W. and Heras,  Francisco J. H. and Edlich,  Thomas and Davies,  Alex and Newman,  Michael and Jones,  Cody and Satzinger,  Kevin and Niu,  Murphy Yuezhen and Blackwell,  Sam and Holland,  George and Kafri,  Dvir and Atalaya,  Juan and Gidney,  Craig and Hassabis,  Demis and Boixo,  Sergio and Neven,  Hartmut and Kohli,  Pushmeet},
  year = {2024},
  month = Nov,
  pages = {834–840}
}

@misc{senior2025scalable,
      title={A scalable and real-time neural decoder for topological quantum codes}, 
      author={Andrew W. Senior and Thomas Edlich and Francisco J. H. Heras and Lei M. Zhang and Oscar Higgott and James S. Spencer and Taylor Applebaum and Sam Blackwell and Justin Ledford and Akvilė Žemgulytė and Augustin Žídek and Noah Shutty and Andrew Cowie and Yin Li and George Holland and Peter Brooks and Charlie Beattie and Michael Newman and Alex Davies and Cody Jones and Sergio Boixo and Hartmut Neven and Pushmeet Kohli and Johannes Bausch},
      year={2026},
      eprint={2512.07737},
      archivePrefix={arXiv},
      primaryClass={quant-ph},
      url={https://arxiv.org/abs/2512.07737}, 
}

@article{nguyen2026mixture,
  title={A Mixture of Experts Vision Transformer for High-Fidelity Surface Code Decoding},
  author={Nguyen, Hoang Viet and Nguyen, Manh Hung and Ta, Hoang and Vu, Van Khu and Chee, Yeow Meng},
  journal={arXiv preprint arXiv:2601.12483},
  year={2026}
}

@software{microsoft_qdkec,
  author  = {{Microsoft}},
  license = {MIT},
  title   = {{Quantum Development Kit for Error Correction}},
  url     = {https://github.com/microsoft/qdk-ec}
}

@article{kliuchnikov2026composing,
  title={Composing detector error models},
  author={Kliuchnikov, Vadym and Lietz, Justin and Pastawski, Fernando},
  journal={arXiv preprint arXiv:2609.13087},
  year={2026}
}

@misc{mccaskey2026cudaqlogicalretargetablecompilation,
      title={CUDA-Q Logical: Retargetable Compilation for Fault-Tolerant Quantum Computing}, 
      author={Alexander McCaskey and Justin Lietz and Adam Holmes and Kohei Nakaji and Vadym Kliuchnikov and Yifan Hong and Amalee Wilson and Andres Paz and Bettina Heim and Bruno Schmitt and Krysta M. Svore},
      year={2026},
      eprint={2609.13388},
      archivePrefix={arXiv},
      primaryClass={quant-ph},
      url={https://arxiv.org/abs/2609.13388}, 
}

@article{Duarte2018,
   title={Fast inference of deep neural networks in FPGAs for particle physics},
   volume={13},
   ISSN={1748-0221},
   url={http://dx.doi.org/10.1088/1748-0221/13/07/P07027},
   DOI={10.1088/1748-0221/13/07/p07027},
   number={07},
   journal={Journal of Instrumentation},
   publisher={IOP Publishing},
   author={Duarte, J. and Han, S. and Harris, P. and Jindariani, S. and Kreinar, E. and Kreis, B. and Ngadiuba, J. and Pierini, M. and Rivera, R. and Tran, N. and Wu, Z.},
   year={2018},
   month=July, pages={P07027–P07027} }

@article{Aarrestad2021,
   title={Fast convolutional neural networks on FPGAs with hls4ml},
   volume={2},
   ISSN={2632-2153},
   url={http://dx.doi.org/10.1088/2632-2153/ac0ea1},
   DOI={10.1088/2632-2153/ac0ea1},
   number={4},
   journal={Machine Learning: Science and Technology},
   publisher={IOP Publishing},
   author={Aarrestad, Thea and Loncar, Vladimir and Ghielmetti, Nicolò and Pierini, Maurizio and Summers, Sioni and Ngadiuba, Jennifer and Petersson, Christoffer and Linander, Hampus and Iiyama, Yutaro and Di Guglielmo, Giuseppe and Duarte, Javier and Harris, Philip and Rankin, Dylan and Jindariani, Sergo and Pedro, Kevin and Tran, Nhan and Liu, Mia and Kreinar, Edward and Wu, Zhenbin and Hoang, Duc},
   year={2021},
   month=July, pages={045015} }

@inproceedings{Umuroglu2017,
  series = {FPGA ’17},
  title = {FINN: A Framework for Fast,  Scalable Binarized Neural Network Inference},
  url = {http://dx.doi.org/10.1145/3020078.3021744},
  DOI = {10.1145/3020078.3021744},
  booktitle = {Proceedings of the 2017 ACM/SIGDA International Symposium on Field-Programmable Gate Arrays},
  publisher = {ACM},
  author = {Umuroglu,  Yaman and Fraser,  Nicholas J. and Gambardella,  Giulio and Blott,  Michaela and Leong,  Philip and Jahre,  Magnus and Vissers,  Kees},
  year = {2017},
  month = Feb,
  pages = {65–74},
  collection = {FPGA ’17}
}

@misc{zhang2023scalablefastprogrammableneural,
      title={A Scalable, Fast and Programmable Neural Decoder for Fault-Tolerant Quantum Computation Using Surface Codes}, 
      author={Mengyu Zhang and Xiangyu Ren and Guanglei Xi and Zhenxing Zhang and Qiaonian Yu and Fuming Liu and Hualiang Zhang and Shengyu Zhang and Yi-Cong Zheng},
      year={2023},
      eprint={2305.15767},
      archivePrefix={arXiv},
      primaryClass={quant-ph},
      url={https://arxiv.org/abs/2305.15767}, 
}

@misc{cicero2026lowlatencygnnaccelerator,
      title={Low Latency GNN Accelerator for Quantum Error Correction}, 
      author={Alessio Cicero and Luigi Altamura and Moritz Lange and Mats Granath and Pedro Trancoso},
      year={2026},
      eprint={2603.22149},
      archivePrefix={arXiv},
      primaryClass={quant-ph},
      url={https://arxiv.org/abs/2603.22149}, 
}

@misc{yang2026realtimesurfacecodeerrorcorrection,
      title={Real-time Surface-Code Error Correction Using an FPGA-based Neural-Network Decoder}, 
      author={Xiaohan Yang and Xuandong Sun and Zhiyi Wu and Jiawei Zhang and Ji Jiang and Xiayu Linpeng and Yuxuan Zhou and Ji Chu and Jingjing Niu and Youpeng Zhong and Song Liu and Dapeng Yu},
      year={2026},
      eprint={2605.04892},
      archivePrefix={arXiv},
      primaryClass={quant-ph},
      url={https://arxiv.org/abs/2605.04892}, 
}

@article{Guo2023,
  title = {TAPA: A Scalable Task-parallel Dataflow Programming Framework for Modern FPGAs with Co-optimization of HLS and Physical Design},
  volume = {16},
  ISSN = {1936-7414},
  url = {http://dx.doi.org/10.1145/3609335},
  DOI = {10.1145/3609335},
  number = {4},
  journal = {ACM Transactions on Reconfigurable Technology and Systems},
  publisher = {Association for Computing Machinery (ACM)},
  author = {Guo,  Licheng and Chi,  Yuze and Lau,  Jason and Song,  Linghao and Tian,  Xingyu and Khatti,  Moazin and Qiao,  Weikang and Wang,  Jie and Ustun,  Ecenur and Fang,  Zhenman and Zhang,  Zhiru and Cong,  Jason},
  year = {2023},
  month = Dec,
  pages = {1–31}
}

@inproceedings{Basalama2025,
  series = {FPGA ’25},
  title = {Stream-HLS: Towards Automatic Dataflow Acceleration},
  url = {http://dx.doi.org/10.1145/3706628.3708878},
  DOI = {10.1145/3706628.3708878},
  booktitle = {Proceedings of the 2025 ACM/SIGDA International Symposium on Field Programmable Gate Arrays},
  publisher = {ACM},
  author = {Basalama,  Suhail and Cong,  Jason},
  year = {2025},
  month = Feb,
  pages = {103–114},
  collection = {FPGA ’25}
}

@article{barber2025real,
  title = {A real-time,  scalable,  fast and resource-efficient decoder for a quantum computer},
  volume = {8},
  ISSN = {2520-1131},
  url = {http://dx.doi.org/10.1038/s41928-024-01319-5},
  DOI = {10.1038/s41928-024-01319-5},
  number = {1},
  journal = {Nature Electronics},
  publisher = {Springer Science and Business Media LLC},
  author = {Barber,  Ben and Barnes,  Kenton M. and Bialas,  Tomasz and Buğdaycı,  Okan and Campbell,  Earl T. and Gillespie,  Neil I. and Johar,  Kauser and Rajan,  Ram and Richardson,  Adam W. and Skoric,  Luka and Topal,  Canberk and Turner,  Mark L. and Ziad,  Abbas B.},
  year = {2025},
  month = Jan,
  pages = {84–91}
}

@inproceedings{Wu2025,
  series = {ASPLOS ’25},
  title = {Micro Blossom: Accelerated Minimum-Weight Perfect Matching Decoding for Quantum Error Correction},
  url = {http://dx.doi.org/10.1145/3676641.3716005},
  DOI = {10.1145/3676641.3716005},
  booktitle = {Proceedings of the 30th ACM International Conference on Architectural Support for Programming Languages and Operating Systems,  Volume 2},
  publisher = {ACM},
  author = {Wu,  Yue and Liyanage,  Namitha and Zhong,  Lin},
  year = {2025},
  month = Mar,
  pages = {639–654},
  collection = {ASPLOS ’25}
}

@article{McNemar1947,
  title = {Note on the Sampling Error of the Difference Between Correlated Proportions or Percentages},
  volume = {12},
  ISSN = {1860-0980},
  url = {http://dx.doi.org/10.1007/BF02295996},
  DOI = {10.1007/bf02295996},
  number = {2},
  journal = {Psychometrika},
  publisher = {Cambridge University Press (CUP)},
  author = {McNemar,  Quinn},
  year = {1947},
  month = June,
  pages = {153–157}
}

@article{cowtan2025fast,archivePrefix = {arXiv},arxivId = {2510.14895},author = {Cowtan, Alexander and He, Zhiyang and Williamson, Dominic J. and Yoder, Theodore J.},title = {{Fast and fault-tolerant logical measurements: Auxiliary hypergraphs and transversal surgery}},url = {https://arxiv.org/pdf/2510.14895},year = {2025},journal = {arXiv preprint arXiv:2510.14895}}

@article{gidney2021how,
  title={How to factor 2048 bit RSA integers in 8 hours using 20 million noisy qubits},
  author={Gidney, Craig and Eker{\aa}, Martin},
  journal={Quantum},
  volume={5},
  pages={433},
  year={2021},
  publisher={Verein zur F{\"o}rderung des Open Access Publizierens in den Quantenwissenschaften}
}

@article{jin2026scaling,
  title={Scaling classical hardware for accurate real-time quantum error correction},
  author={Jin, Chenyang and Yelin, Susanne F and Gu, Andi},
  journal={arXiv preprint arXiv:2611.26447},
  year={2026}
}

\end{document}